\documentclass[aps,prc,10pt,superscriptaddress,twocolumn,nofootinbib]{revtex4-2}
\usepackage{amsmath,amssymb,bm,graphicx,booktabs,xcolor}
\usepackage[normalem]{ulem}

\usepackage[colorlinks=true,citecolor=blue,linkcolor=blue,urlcolor=blue]{hyperref}
\newcommand{\Tc}{T_{\mathrm c}}
\newcommand{\Tcb}[1]{T_{\mathrm{c},#1}}

\newcommand{\MeV}{\,\mathrm{MeV}}
\newcommand{\fm}{\,\mathrm{fm}}
\providecommand{\apj}{Astrophys. J.}
\providecommand{\apjs}{Astrophys. J. Suppl.}

\newcommand{\aap}{Astron. Astrophys.}
\providecommand{\mnras}{Mon. Not. R. Astron. Soc.}
\providecommand{\nphysa}{Nucl. Phys. A}
\providecommand{\ptep}{Prog. Theor. Exp. Phys.}
\providecommand{\ptp}{Prog. Theor. Phys.}
\providecommand{\araa}{Annu. Rev. Astron. Astrophys.}
\providecommand{\physrep}{Phys. Rep.}
\begin{document}
\title{Baryon superfluidity in hyperon-mixed kaon-condensed matter}
\author{Akira Dohi}
\email{akira.dohi@riken.jp}
\affiliation{Interdisciplinary Theoretical and Mathematical Sciences Program (iTHEMS), RIKEN, Wako, Saitama 351-0198, Japan}
\author{Takumi Muto}
\affiliation{Department of Physics, Chiba Institute of Technology, 2-1-1 Shibazono, Narashino, Chiba 275-0023, Japan}
\author{Yuuki Sugiyama}
\affiliation{Institute for Solid State Physics, The University of Tokyo, Kashiwa, Chiba 277-8581, Japan}
\date{October 25, 2026}


\begin{abstract}
We investigate $^1S_0$ baryon superfluidity in hyperon-mixed $s$-wave kaon-condensed ($Y$+$K$) matter with a relativistic mean-field meson-exchange interaction self-consistently. Once kaon condensation appears, the proton fraction generally increases, and thereby proton superfluidity may be enhanced, as previously reported under pure nucleonic matter. We show that this $Y_p$-enhancement mechanism is not seen in $Y$+$K$ matter, because the proton gap vanishes below the onset of kaon condensation. The conjecture of strong proton superfluidity under the $Y$+$K$ phase, which was proposed to make kaon condensation visible in cold neutron stars, is therefore not realized in the $^1S_0$ channel. Regarding hyperon superfluidity, we observe the absence of $\Xi^-$ superfluidity owing to the strong repulsion mediated by the $\phi$ meson. However, once a larger $\sigma^*$--$\Xi^-$ coupling is considered ($g_{\sigma^*\Xi}\gtrsim9$), $\Xi^-$ superfluidity is realized, which may affect the efficiency of the kaon-induced Urca process with $\Xi^-$ hyperons. Hence, future experimental information on hypernuclei is demanded to constrain $g_{\sigma^*\Xi}$, which cannot be determined from nuclear saturation properties. We also show that hyperon superfluidity is weakened by kaon condensation.  In particular, if the $\Xi^-$ hyperons appear at a lower density than the onset of kaon condensation, the corresponding critical temperature as a function of density has two peaks. This reflects the non-monotonic density dependence of the $\Xi^-$ fraction that may be a unique feature in $Y$+$K$ matter.
\end{abstract}
\maketitle

\section{Introduction}

Neutron stars (NSs) provide one of the most extreme environments in the Universe, and what is realized inside them has long been a standing issue in nuclear astrophysics, particle physics, and condensed-matter physics. High-density matter may contain exotic particles such as hyperons and quarks, meson condensates, and quantum states such as baryon and quark superfluidity. These properties can be constrained through astronomical observations. For example, the discovery of $2M_\odot$ stars excludes many soft equations of state (EOSs)~\cite{2010Natur.467.1081D,Antoniadis2013}, while gravitational-wave observations of the NS--NS merger GW170817 constrain the stellar radii and tidal deformability~\cite{Abbott2018}. Such observations enable us to probe the stiffness of high-density matter, but do not directly specify the particles and quantum states inside NSs. To investigate the matter more concretely, one needs to consider other observations, such as the evolution of temperature, rotation, and magnetic fields.

One of the most important ingredients relevant to NS evolution is nucleon superfluidity (SF) \footnote{Hereafter, we refer to both baryon superfluidity and proton superconductivity as superfluidity (SF).}, i.e., baryon--baryon Cooper pairing induced by an attractive interaction near the Fermi surface. The properties of superfluidity, such as the density dependence of the gap $\Delta_b$ or the critical temperature $\Tcb{b}$, are uncertain because they depend on the baryon interaction and many-body effects, especially at supra-saturation densities. Neutrons are expected to make$^1S_0$ pairs in the inner crust and $^3P_2$ pairs in the core~\cite{1970PThPh..44..905T,Takatsuka1972}, while protons and hyperons may make$^1S_0$ pairs in the core~\cite{2004PThPh.112...37T,2006PThPh.115..355T}. Since the early gap calculations, many SF models have been developed to investigate their effects on various observable NS phenomena (for reviews, see \cite{Lombardo2001,Sedrakian2019,Link2026})
.

In the context of temperature observations of isolated or quiescent NSs, baryon SF plays two different roles in the cooling curves. In relatively light NSs where fast Urca processes are forbidden, pair breaking and formation (PBF) enhance neutrino emission as the temperature falls below $\Tcb{b}$. Together with the slow cooling processes, such as modified Urca and baryon bremsstrahlung, this minimal cooling scenario accounts for many temperature observations~\cite{Page2004}. In more massive NSs, on the other hand, nucleon direct Urca ($np$DU) or fast processes involving exotic particles may operate. These processes can cool NSs rapidly, whereas SF suppresses the reactions involving paired baryons when the temperature is well below $\Tcb{b}$~\cite{2004ARA&A..42..169Y,2004PThPh.112...37T}. Thus, to interpret cold NSs such as PSR J0205$+$6449 and PSR B2334$+$61~\cite{2024NatAs...8.1020M}, both the available fast cooling processes and their suppression by SF need to be considered.

There are various candidates for exotic matter in NS cores that induce fast neutrino cooling. In particular, kaon condensation (KC), the Bose-Einstein condensation of the lightest Nambu-Goldstone boson with strangeness, has been investigated extensively from the perspective of interdisciplinary fields of hadron physics, astrophysics, and condensed-matter physics~\cite{1986PhLB..175...57K,mtt1993,mttt1993,chlee1996,Prakash1997,Glendenning2000,Mishra2010,Tolos2020,Thapa2020,Malik2021,2021PhLB..82036587M,2025PhRvC.111d5802M}. In this study, we consider the coexistence of hyperons and $s$-wave KC, hereafter called the $Y$+$K$ phase, as a possible form of dense matter with strangeness. Recently, one of our authors (T.M.)~\cite{2025PhRvC.111d5802M} constructed a Y+K EOS by combining chiral kaon interactions with a minimal relativistic mean-field (RMF) model and three-baryon forces. The repulsion at high densities makes the EOS sufficiently stiff to support $2M_\odot$ NSs even with hyperons and KC~\cite{2021PhLB..82036587M}. Since hyperons and kaons compete in carrying strangeness and negative charge, KC changes the baryon fractions and effective masses, and hence may affect baryon SF.

Using the sophisticated Y+K EOS, we recently performed cooling calculations of NSs with the $Y$+$K$ phase~\cite{2026PhRvC.114d5805B}. Then, we found that strong proton SF extending to high densities suppresses both $np$DU and the $\Lambda$ direct Urca ($\Lambda p$DU) process, allowing the kaon-induced Urca (KU) processes without protons ($nn$KU, $\Lambda\Lambda$KU, and $\Xi^-\Xi^-$KU) to dominate. In this case, cold NS observations may provide information on KC directly. However, the proton SF models in those calculations were introduced phenomenologically, which left an issue of whether such strong proton SF is realized in high-density regions with $Y$+$K$ matter.


Numerous calculations of baryon SF have been performed with different interactions and many-body approaches. For nucleons, Zhou et al.~\cite{Zhou2004} investigated the effects of three-body forces and hyperon mixing on the gaps, while relativistic calculations have also been applied to nucleon and $\Lambda$ SF~\cite{2001NuPhA.683..406M,Tanigawa2003,2004PhRvC..70f5801T}. Takatsuka et al.~\cite{2006PThPh.115..355T} examined $\Lambda$ and $\Sigma^-$ SF and its effects on hyperon cooling. More recent studies include $\Xi$ SF~\cite{2018MNRAS.475.4347R,2022PhRvC.106b5806T}, whose strength remains uncertain because the hyperon--hyperon interaction is poorly known.

The effects of KC on nucleon SF have also been investigated. Takatsuka and Tamagaki (1995)~\cite{1995PThPh..94..457T} studied $^3P_2$ pairing of neutrons and protons in kaon-condensed matter and found that its realization depends strongly on the effective nucleon mass. In particular, they suggest that neutron and proton SFs are absent under KC, at least not enough to suppress rapid cooling in NSs. For $^1S_0$ pairing, Xu et al. (2018)~\cite{2018MNRAS.474.3576X} found that $K^-$ condensation suppresses neutron SF but enhances proton SF with no hyperon mixing. The latter result may favor the strong proton SF required in our previous cooling study~\cite{2026PhRvC.114d5805B} (see also \cite{Dohi2026_JSPC}). However, the EOS and pairing interaction they used for gap calculation are inconsistent with each other. Moreover, since hyperon mixing changes the onset density of KC and the baryon fractions, the effects of KC on SF need to be examined in $Y$+$K$ matter.

In this paper, we calculate the $^1S_0$ gaps of $n,p,\Lambda$, and $\Xi^-$ with the effects of KC. There are mainly two motivations for this calculation: One is to judge whether proton SF is enhanced by KC, as reported by previous work \cite{2018MNRAS.474.3576X}. If this holds for $Y+K$ matter, KU cooling can be the dominant cooling source, and KC can therefore be probed through cold NS observations, as conjectured by~\cite{2026PhRvC.114d5805B}. The other one is to reveal, for the first time, how hyperon SF appears in $Y$+$K$ phase. Particular attention is paid to the impacts of the poorly constrained $\sigma^*$ (strangeness-carrying scalar meson)--$\Xi^-$ coupling on $\Xi^-$ SF.


This paper is organized as follows. In Sec.~\ref{sec:method}, we describe the EOS, baryon interaction, and gap equation. In Sec.~\ref{sec:results}, we present the gaps of each baryon and examine their dependence on KC, the effective masses, the three-body forces, and $g_{\sigma^*\Xi}$. Section~\ref{sec:discussion} is devoted to the discussion of NS cooling, the hyperon--hyperon interaction, and the possibility of enhancing proton SFs. We give our conclusions in Sec.~\ref{sec:conclusions}. The estimation of the $\sigma^\ast$-hyperon coupling constants while comparing with hypernuclear experiments is given in Appendix~\ref{app:sigma-ast-Y}. The numerical convergence and the fitting of the critical temperature are given in Appendices~\ref{app:convergence} and \ref{app:fits}, respectively.

\section{Formulation}
\label{sec:method}
In this section, after briefly describing our $Y$+$K$ EOS, we explain the basis for calculating singlet baryon SFs with a two-body potential. 

\subsection{Composition and effective masses}

To extract information on baryon fractions and effective masses, we adopt the $Y$+$K$ EOS obtained in Ref.~\cite{2025PhRvC.111d5802M} with the slope parameter $L=65$ MeV, under zero-temperature $\beta$ equilibrium. Our $Y$+$K$ EOS considers $e^-$ and $\mu^-$ as leptons, and $n,p,\Lambda,\Sigma^-$ and $\Xi^-$ as baryons. However, $\Sigma^-$ hyperons do not appear since the $\Sigma^-$ potential in nuclear matter is taken to be strongly repulsive according to the analyses of $(\pi^-,K^+)$ spectra \cite{Noumi2002,Saha2004,Harada2005}.
In our EOS, the s-wave kaon--baryon scalar and vector interactions relevant to KC are embodied in the effective chiral Lagrangian~\cite{1986PhLB..175...57K}, which has a parameter $\Sigma_{Kn}$ representing the strength of KC. Based on our previous work, we choose $\Sigma_{Kn}=$300 and 400 MeV. For comparison, we also use the EOS of hyperonic matter without KC, denoted by ``no K.''. In this EOS, two baryon-baryon forces are incorporated in a minimal RMF framework, in which only linear coupling terms with scalar mesons $\sigma,\sigma^*$ and vector mesons $\omega,\rho,\phi$ are included. No vector-meson exchange terms (Fock terms) are included (i.e., Hartree approximation).

With only two-body forces, however, the maximum mass of NSs can reach at most $1.85~M_\odot$ with both hyperons and KC, which is not compatible with observed $2~M_\odot$-mass NSs. To solve this hyperon(kaon) puzzle, three-body forces are also introduced phenomenologically. Finally, the Y+K EOS accounts for nuclear saturation properties as well as astrophysical observables. For more details of EOS construction and astrophysical constraints, please refer to our previous work \cite{2022PTEP.2022i3D03M,2025PhRvC.111d5802M}.

For a fermion species $i$, the Fermi-wave number is given by
\begin{equation}
 k_{F,i}=(3\pi^2 n_B Y_i)^{1/3},\qquad Y_i=n_i/n_B
\end{equation}
with the baryon density $n_B$. The quantity $n_{i}$ is the number density with respect to the fermion species $i$. The Dirac effective mass of baryon $b$ is~\cite{Muto2009}
\begin{equation}
 M_b^*\simeq M_b-(g_{\sigma b}\sigma+g_{\sigma^* b}\sigma^*)-\Sigma_{Kb}(1-\cos\theta),
 \label{eq:mass}
\end{equation}
where $M_b$ is the empirical baryon mass, i.e., $M_n=M_p=939.57$~MeV, $M_\Lambda=1115.68$~MeV, and $M_{\Xi^-}=1321.71$ MeV, $\theta$ is the chiral angle, and $\Sigma_{Kb}$ denotes the kaon-baryon sigma terms that satisfy following relations:
\begin{eqnarray}
    \Sigma_{Kp} = \Sigma_{K\Xi^-}&=&\Sigma_{Kn}+68.88~{\rm MeV} \\
    \Sigma_{K\Lambda} &=& \Sigma_{Kn} + 80.36~{\rm MeV} \\
    \Sigma_{K\Sigma^-} &=& \Sigma_{Kn}
\end{eqnarray}
In Eq. (\ref{eq:mass}), the second term is due to the scalar mean fields $\sigma$ and $\sigma^*$, and the third term is due to KC. We note that the $\Lambda(1405)$-pole term on protons is negligible (less than 4 MeV; $\sim$0.4\% of $M_p$).

\begin{figure*}[tp]
\includegraphics[width=\textwidth]{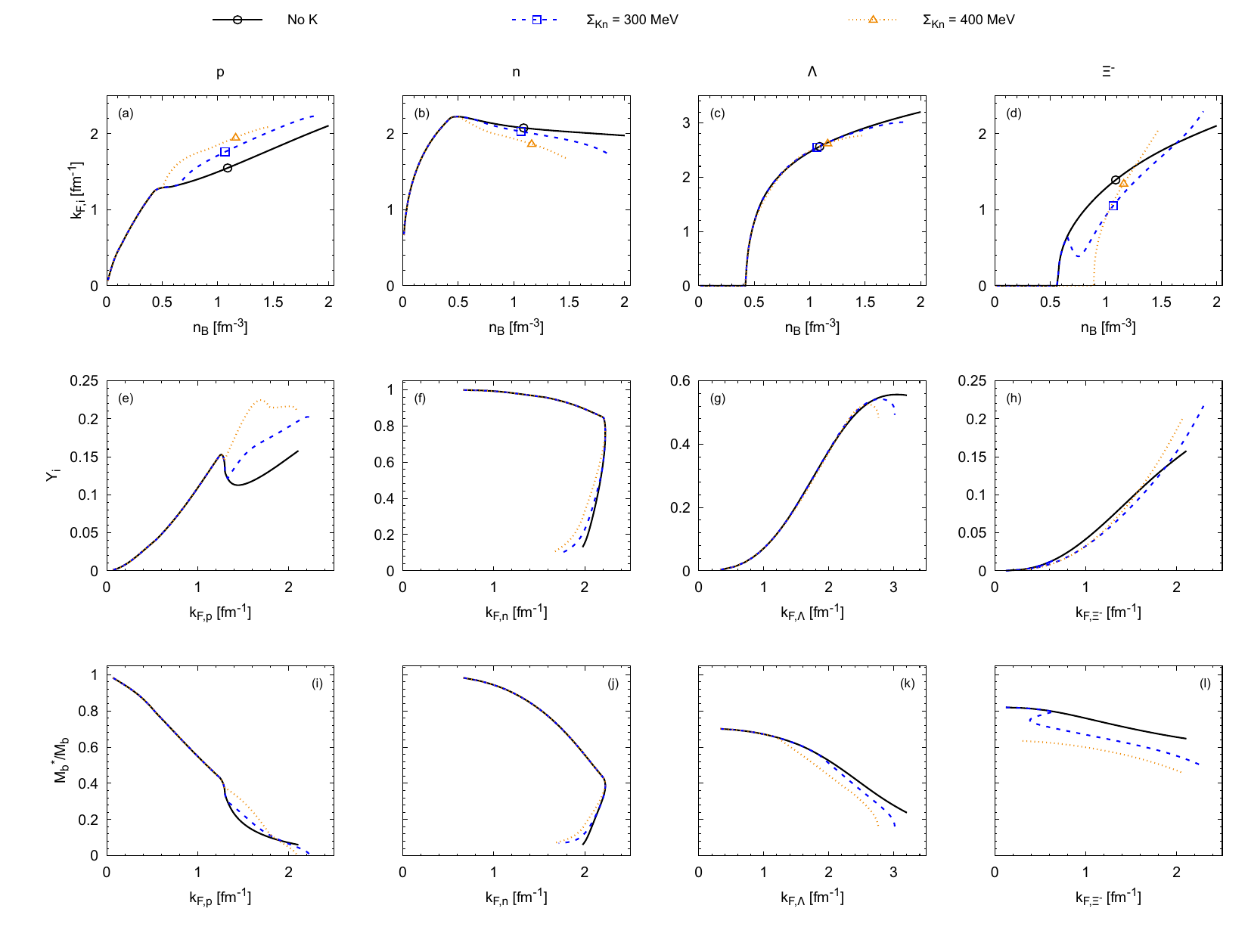}

\caption{Fermi-wave numbers $k_{F,i}$ as functions of baryon density $n_B$ (upper panels), and baryon fractions $Y_i$ (middle panels) and effective-mass ratios $M_b^*/M_b$ (lower panels) as functions of $k_{F,i}$. Columns correspond to $p,n,\Lambda$, and $\Xi^-$. Black solid, blue dashed, and orange dotted curves denote hyperonic matter without KC (``no K''), $\Sigma_{Kn}=300$ MeV, and 400 MeV, respectively. Open circles, squares, and triangles in (a)--(d) indicate the centers of the corresponding maximum-mass stars, $n_{B,c}\simeq1.090$, 1.066, and $1.162\fm^{-3}$~\cite{2026PhRvC.114d5805B}.}

\label{fig:background}
\end{figure*}

FIG.~\ref{fig:background} shows the EOS profiles involved with the gap equation ($k_{F,i}$, $Y_i$, and $M_b^*/M_b$), for different $\Sigma_{Kn}$ terms. Above the onset of KC, the proton fraction increases because the $K^-$ condensate carries negative charge in place of leptons (Figures \ref{fig:background}(a) and \ref{fig:background}(e)). A given $k_{F,p}$ is then reached at a lower $n_B$, so that $M_p^*$ at the same $k_{F,p}$ is larger for larger $\Sigma_{Kn}$ (FIG.~\ref{fig:background}(i)). Since a larger effective mass favors pairing, proton SF is expected to be enhanced by KC, as reported in Ref.~\cite{2018MNRAS.474.3576X}. For hyperons, in contrast, $M_b^*$ at a given $k_{F,b}$ is smaller in the KC phase (Figures \ref{fig:background}(k) and \ref{fig:background}(l)). This would lead to the suppression of hyperon SF by KC, as shown in Sec.~\ref{sec:hyperonKC}.

The onset densities of hyperons and KC are listed in Table~\ref{tab:onsets}. For $\Sigma_{Kn}=300$ MeV, $\Xi^-$ hyperons appear before the onset of KC. Above the onset, the $\Xi^-$ fraction decreases once and increases again at higher densities, because KC and $\Xi^-$ hyperons compete with each other as carriers of negative charge~\cite{2025PhRvC.111d5802M}. This non-monotonic behavior is seen as the dip of $k_{F,\Xi}$ in FIG.~\ref{fig:background}(d) and as the turning back of the curves in Figures \ref{fig:background}(h) and \ref{fig:background}(l). For $\Sigma_{Kn}=$400 MeV, KC appears first, and the onset of $\Xi^-$ is shifted to a much higher density.


\begin{table}[t]
\caption{Onset densities of $\Lambda$ and $\Xi^-$ hyperons and of KC in units of $\mathrm{fm}^{-3}$ for $L=65$ MeV~\cite{2025PhRvC.111d5802M}.}
\label{tab:onsets}
\begin{ruledtabular}
\begin{tabular}{lccc}
 & $\Lambda$ & $\Xi^-$ & $K^-$\\
No K & 0.43 & 0.57 & ---\\
$\Sigma_{Kn}=300$ MeV & 0.43 & 0.57 & 0.65\\
$\Sigma_{Kn}=400$ MeV & 0.43 & 0.89 & 0.50
\end{tabular}
\end{ruledtabular}
\end{table}


\subsection{Baryon--baryon interaction}
\label{sec:interaction}

In our Y+K EOS, baryon--baryon interaction is mediated by $\sigma,\sigma^*,\omega,\rho$ and $\phi$ mesons in the minimal RMF framework. The meson-nucleon coupling constants $g_{m N}$ ($m$=$\sigma, \omega, \rho$), and the parameters $\gamma_a$, $\eta_a$ in the expression of the three nucleon attraction (TNA), are determined to reproduce the saturation properties of the symmetric nuclear matter (SNM) at $n_{\rm B}=n_0  (= 0.16~{\rm fm}^{-3})$: the binding energy $E_{\rm B} = 16.3$~MeV, incompressibility $K_0= 240$~MeV, and the symmetry energy $S_0= 31.5$~MeV. In particular, with the slope $L$ being fixed, the $g_{mN}$ and parameters in the TNA were adjusted so that the saturation curve and density dependence with our considered interactions should qualitatively reproduce those of the conventional variational nuclear matter calculation~\cite{lp1981}.

The vector-meson-$Y$ coupling constants are related to each other in the SU(6) symmetry scheme\cite{sdg1994}. The scalar $\sigma$-meson-$Y$ couplings are determined from the phenomenological analyses of recent hypernuclear experiments. Following the recent theoretical and experimental analyses on hypernuclear experiments~\cite{ghm2016}, hyperon potentials in SNM are taken to be $V_\Lambda^N=-27$ MeV, $V_{\Sigma^-}^N$ = 23.5 MeV, and $V_{\Xi^-}^N$ = $-14$ MeV~\cite{2021PhLB..82036587M,2025PhRvC.111d5802M}.

For the scalar $\sigma^\ast$-$Y$ couplings, which are relevant to $Y$-$Y$ pairing interaction, the coupling constants, $g_{\sigma^\ast \Lambda}$ and $g_{\sigma^\ast \Xi^-}$, are estimated from the separation energy of double $\Lambda$ hypernuclei and $\Xi^-$ hypernuclei, respectively, by the use of the RMF model extended to finite nuclei in the local density approximation~\cite{Muto2009}. 
We simply set $g_{\sigma^\ast\Sigma^-}$=0 due to poor experimental information on $\Sigma$ hypernuclei. The details for the estimation of $g_{\sigma^\ast \Lambda}$ and $g_{\sigma^\ast \Xi^-}$ are addressed in Appendix.

\begin{table}[t]
\caption{Meson--baryon couplings of the parameter sets with M22 and M25. Vector hyperon couplings obey the SU(6) relations, with the isospin convention specified in the text.}
\label{tab:couplings}
\begin{ruledtabular}
\setlength{\tabcolsep}{3pt}
\begin{tabular}{llrrrrr}
Set & $b$ & $g_{\sigma b}$ & $g_{\sigma^* b}$ & $g_{\omega b}$ & $g_{\rho b}$ & $g_{\phi b}$\\
M22 & $n,p$ & 6.39 & 0 & 8.72 & 4.27 & 0\\
 & $\Lambda$ & 3.84 & 7.20 & 5.813 & 0 & $-4.111$\\
 & $\Xi^-$ & 1.94 & 4.00 & 2.907 & 4.27 & $-8.221$\\
M25 & $n,p$ & 5.71 & 0 & 9.07 & 3.35 & 0\\
 & $\Lambda$ & 3.54 & 7.20 & 6.047 & 0 & $-4.276$\\
 & $\Xi^-$ & 1.93 & 4.00 & 3.023 & 3.35 & $-8.551$
\end{tabular}
\end{ruledtabular}
\end{table}

The values of meson--baryon couplings are listed in Table~\ref{tab:couplings}. We refer to the parameter sets of RMF interactions of Ref.~\cite{2022PTEP.2022i3D03M} and Ref.~\cite{2025PhRvC.111d5802M} as M22 and M25, respectively: M25 includes the effect of universal three-baryon repulsion and three-nucleon attraction in $g_{mb}$, which are fitted to nuclear saturation properties in each model. This leads to smaller(larger) $\sigma$($\omega$) coupling constants than those with M22. Note that no explicit three-baryon term is added to the pairing interaction.



In the RMF description, the pairing matrix element to describe the meson-exchange interaction is given by~\cite{Kucharek1991,2001NuPhA.683..406M,Tanigawa2003}
\begin{widetext}
\begin{equation}
V_b(k,k')
=-\sum_{m=\sigma,\sigma^*}
\frac{g_{mb}^2}{2E^*(k)E^*(k')}
\biggl[
1+\frac{2[E^*(k)E^*(k')+M_b^{*2}]
-k^2-k'^2-m_m^2}{4kk'}L_m
\biggr]
+\sum_{m=\omega,\rho,\phi}
\frac{g_{mb}^2[2E^*(k)E^*(k')-M_b^{*2}]}
{2E^*(k)E^*(k')kk'}L_m,
\label{eq:kernel}
\end{equation}
\end{widetext}
where $E^*(k)\equiv\sqrt{k^2+M_b^{*2}}$ and
\begin{equation}
L_m=\ln\frac{(k+k')^2+m_m^2}{(k-k')^2+m_m^2}.
\end{equation}
The meson masses are set to $m_\sigma=400$ MeV, $m_{\sigma^*}=975$ MeV, $m_\omega=783$ MeV, $m_\rho=769$ MeV, and $m_\phi=1020$ MeV~\cite{2025PhRvC.111d5802M}.


\subsection{Gap equation}
At temperatures sufficiently low compared with the Fermi energy, the chemical potential can be regarded as the Fermi energy. Then, the singlet gap equation is expressed as
\begin{equation}
 \Delta_b(k)=-\frac{1}{8\pi^2}\int_0^{k_{\max}}dk'\,k'^2
 \frac{V_b(k,k')\Delta_b(k')}{\sqrt{\xi_b(k')^2+\Delta_b(k')^2}},
 \label{eq:gap}
\end{equation}
where $k_{\rm max}$ is the momentum cutoff, and $\xi_b$ is the single-particle energy measured from the Fermi surface
\begin{equation}
 \xi_b(k)=E^*(k)-E^*(k_{F,b})~\label{eq:kine}
\end{equation}
which is independent of vector meson-induced momentum due to the Hartree approximation.
Thus, the vector mesons affect the gaps only through the pairing interaction of Eq.~\eqref{eq:kernel}.

We solve Eq.~\eqref{eq:gap} using the established iterative method~\cite{1996NuPhA.598..390K} (so-called Khodel method). Hereafter, the gap denotes its value at the Fermi surface, $\Delta_{F,b}=\Delta_b(k_{F,b})$. We use $k_{\max}=50\fm^{-1}$ and refine the momentum integration near $k_{F,b}$. The iteration, initial-value, mesh, and cutoff dependence are examined in Appendix~\ref{app:convergence}, which ensures the validity of our numerical results.

The critical temperature is estimated from the so-called BCS relation~\cite{Bardeen1957,Dean2003}:
\begin{equation}
 k_B\Tc=\frac{e^\gamma}{\pi}\Delta_{F,b}\simeq0.567\Delta_{F,b},
 \label{eq:Tc}
\end{equation}
where $\gamma$ is Euler's constant. 

Before moving to the results, let us show the analytical solution with dependence on particle fractions $Y_b$, which is approximately given as
\begin{eqnarray}
    \Delta_{F,b}&\simeq&
    2\sqrt{\xi_b(k_{\rm max})|\xi_b(0)}|e^{-1/g} \nonumber \\ 
    &\propto&
    \begin{cases}
        Y_b^{1/3} & \mathrm{if~}k_{F,b}\gg M_b^* \\
        Y_b^{2/3}\exp\left(-CY_b^{-1/3}\right) & \mathrm{if~}k_{F,b}\ll M_b^*  \label{eq:weaky} 
    \end{cases}
\end{eqnarray}
with dimensionless effective attractive coupling strength 
$g\equiv |V_{F,b}|k_{F,b}E^{*}(k_{F,b})/4\pi^2$ and the $Y_p$-independent coefficient $C$\footnote{
The relativistic effect is dominated by $g$: The inclusion of $k_F^2$ terms in $E^{*}(k_{F,b})$ weakens the exponential suppression in Eq. (\ref{eq:weaky}), resulting in a larger gap in the relativistic formalism than in the non-relativistic one as already known~\cite{Ohsaku2002}.
}. Here, we approximated the pairing interaction by its values at the Fermi surface
$V_b(k,k') \approx V_b(k_{F,b},k_{F,b})$.
With this approximation, the right-hand side of Eq.~\eqref{eq:gap} becomes independent of $k$, yielding a momentum-independent gap function:
$\Delta_b (k)= \Delta_{F,b}$.
We further assume that the gap function is sufficiently small compared with the two energy scales
$\Delta_{F,b} \ll |\xi_{b}(0)|$
and
$\Delta_{F,b} \ll \xi_{b}(k_{\rm max})$.
These treatments are similar to those employed in conventional BCS theory (or the weak-coupling limit). The energy scale
$\sqrt{\xi_b(k_{\rm max})|\xi_b(0)|}$ 
plays a role analogous to that of the Debye energy in BCS theory, although it is determined here by the baryon dispersion and the momentum cutoff rather than by the phonon spectrum.

From Eq. (\ref{eq:weaky}), the larger $Y_b$ shows a large SF gap, which is therefore affected by KC: While the hyperon fraction decreases once KC appears, as in the panel (g,h) of FIG.~\ref{fig:background}, the proton fraction increases, as in the panel (e). Hence, once the corresponding density regions are above the onset density of KC, KC should weaken neutron and hyperon SFs, whereas it should enhance the proton SF. We call the proton SF enhancement due to the increase of $Y_p$ as \textit{$Y_p$-enhancement mechanism}, as in the latter case.

\section{Results}
\label{sec:results}
\subsection{Nucleon superfluidity and $Y_p$-enhancement mechanism}
\label{sec:nucleon}

\begin{figure*}[tp]
\includegraphics[width=\textwidth]{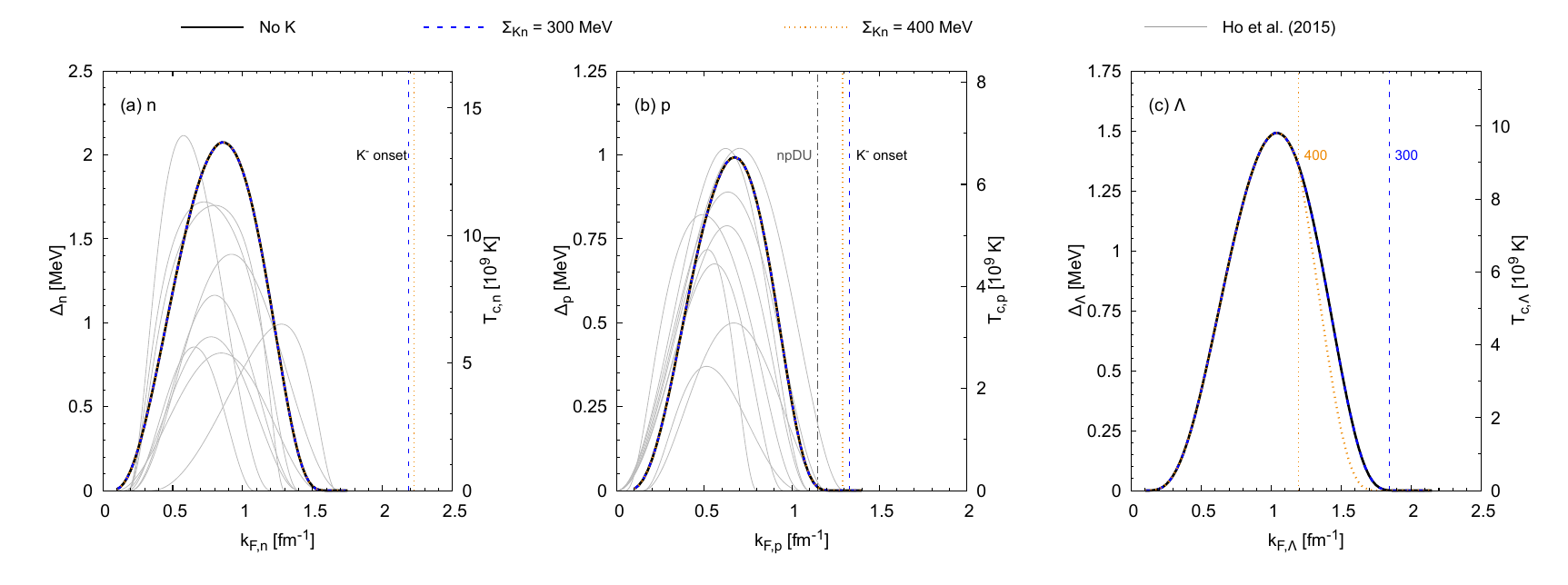}
\caption{
$^1S_0$ gaps of (a) neutrons, (b) protons, and (c) $\Lambda$ hyperons as functions of $k_{F,n}$, $k_{F,p}$, and $k_{F,\Lambda}$, respectively, are calculated with the M25 couplings. The right axes give the critical temperatures of Eq.~\eqref{eq:Tc}. Black solid, blue dashed, and orange dotted curves denote hyperonic matter without KC (``no K''), $\Sigma_{Kn}=300$ MeV, and 400 MeV, respectively; the three curves coincide in (a) and (b). Vertical blue dashed and orange dotted lines indicate the onset of KC for $\Sigma_{Kn}=300$ and 400 MeV, respectively. The gray dash-dotted line in (b) indicates the threshold of $np$DU. Thin gray curves in (a) and (b) are the gap models compiled in Ref.~\cite{2015PhRvC..91a5806H}.}
\label{fig:gaps}
\end{figure*}

FIG.~\ref{fig:gaps} shows the $^1S_0$ gaps of $n$, $p$, and $\Lambda$ obtained with the M25 couplings. The neutron and proton gaps reach $2.07$ and $0.99\MeV$ at $k_{F,n}\simeq0.85$ and $k_{F,p}\simeq0.68\fm^{-1}$, corresponding to $\Tc\simeq1.4\times10^{10}$ and $6.5\times10^{9}$~K, respectively. These gaps are relatively large, but still within the range of the representative models compiled by Ho et al.~\cite{2015PhRvC..91a5806H}. The $\Lambda$ gap, whose peak is $1.49\MeV$ at $k_{F,\Lambda}\simeq1.05\fm^{-1}$, is discussed in Sec.~\ref{sec:hyperonKC}.

We found that nucleon gaps are not affected by KC. In Figures \ref{fig:gaps}(a) and \ref{fig:gaps}(b), the three curves with $\Sigma_{Kn}=$0, 300, and 400 MeV coincide over the whole SF region, because both gaps vanish before KC sets in. The proton critical temperature falls below $10^8$~K at $k_{F,p}=1.14\fm^{-1}$ ($n_B=0.37\fm^{-3}$), and the gap vanishes at $k_{F,p}\simeq1.25\fm^{-1}$ ($n_B\simeq0.43\fm^{-3}$). The onset of KC, on the other hand, is located at $k_{F,p}=1.29\fm^{-1}$ ($n_B=0.50\fm^{-3}$) for $\Sigma_{Kn}=400$ MeV and at $1.33\fm^{-1}$ ($0.65\fm^{-3}$) for $\Sigma_{Kn}=300$ MeV. The neutron gap vanishes at a much lower density, $n_B\simeq0.13\fm^{-3}$.

This result is different from that of Xu et al.~\cite{2018MNRAS.474.3576X}, who studied baryon SF under kaon-condensed pure-nucleon matter using the GM1 parameter set~\cite{Glendenning1991} and the Reid soft-core potential~\cite{Reid1968,Sprung1971}. They reported that KC enhances the peak of the proton gap by about 20\%, which seems to be due to the $Y_p$-enhancement mechanism
\footnote{In Ref.~\cite{2018MNRAS.474.3576X}, the gaps with and without KC differ even below the onset density of KC. This behavior is not reproduced by our calculation, where the composition and the effective masses below the onset are identical. 
}. Even with our EOS, this is also expected \ref{fig:background}(e), as described in Section \ref{sec:method}, although not observed. In principle, the $Y_p$-enhancement mechanism works only if proton SF survives up to the onset of KC. In Ref.~\cite{2018MNRAS.474.3576X}, the proton SF region extends up to $n_B=0.65\fm^{-3}$, and $K^-$ condensation sets in at $n_B=0.44$--$0.60\fm^{-3}$ for $K^-$ optical potentials
of $-130$ to $-80$ MeV. In their framework, the relation between the EOS and the pairing interaction differs
between the two calculations. Namely, these two ingredients were not derived from a common effective
interaction. In the present calculation, the pairing matrix
elements are constructed from the meson--baryon couplings used
in the adopted $Y$+$K$ EOS. With this prescription, the proton
gap vanishes before KC sets in, and the $Y_p$-enhancement mechanism is not observed. We emphasize that a controlled comparison is needed to separate the effects of the EOS and the pairing interaction on the different proton SF regions, although most studies separately treat them.

The absence of the proton enhancement has an important consequence for the cooling scenario proposed in our previous work~\cite{2026PhRvC.114d5805B}. There, we conjectured that the signature of KC becomes visible in cold NSs if proton SF is strong up to high densities, because both $np$DU and $\Lambda p$DU are then suppressed (the strong proton SF conjecture). According to the present calculation, this conjecture does not hold for $^1S_0$ protons: the proton SF region ends near the threshold density of $np$DU, $n_B=0.38\fm^{-3}$, and does not reach the KC phase. The implication for NS cooling is discussed in Sec.~\ref{sec:cooling}.

\subsection{Effects of effective masses and three-body forces}
\label{sec:comparison}

\begin{figure*}[tp]
\includegraphics[width=\textwidth]{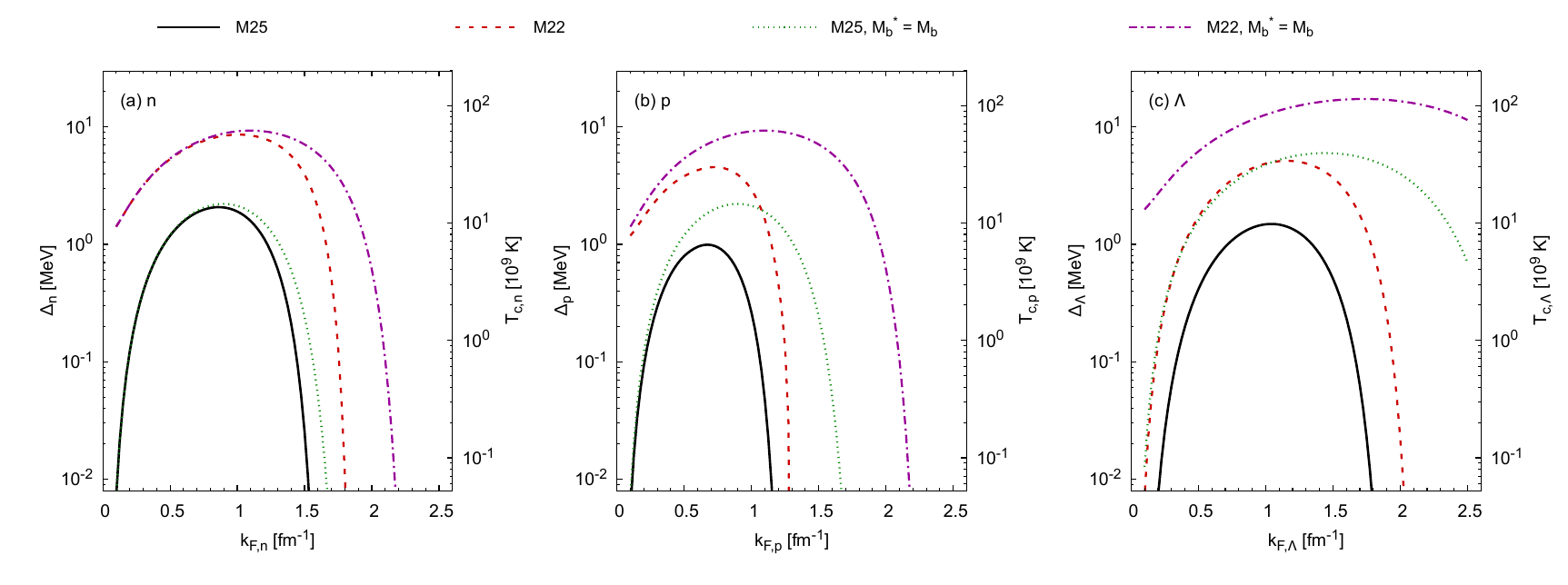}
\caption{$^1S_0$ gaps of (a) neutrons, (b) protons, and (c) $\Lambda$ hyperons for different coupling sets and effective masses, in hyperonic matter without KC. Black solid and red dashed curves are obtained with the M25 and M22 couplings, respectively, on the composition and effective masses of M25. Green dotted and purple dash-dotted curves are the corresponding results with $M_b^*=M_b$, calculated up to $k_{F,b}=2.5\fm^{-1}$. The right axes give the critical temperatures.}
\label{fig:comparison}
\end{figure*}

To examine the model dependence of the gaps, we compare in FIG.~\ref{fig:comparison} the results with the M22 and M25 couplings, and those with the bare masses. The M22 couplings are employed on the same composition and effective masses as M25, so that the two results differ only in the pairing interaction. In the calculations with the bare masses, $M_b^*$ is replaced by $M_b$ in both the single-particle energy [Eq.~\eqref{eq:kine}] and the pairing matrix element [Eq.~\eqref{eq:kernel}].

A realistic effective mass reduces the gaps, as is widely known. With the M25 couplings and $M_b^*=M_b$, the peak gap is $2.21\MeV$ for both nucleons and $5.99\MeV$ for $\Lambda$, and SF survives up to $k_F\simeq1.7\fm^{-1}$ for nucleons and beyond $2.5\fm^{-1}$ for $\Lambda$. Once the density dependence of $M_b^*$ is included, the proton and $\Lambda$ peaks decrease by factors of 2.2 and 4.0, respectively, and the SF regions shrink to $k_{F,p}\lesssim1.2$ and $k_{F,\Lambda}\lesssim1.8\fm^{-1}$. The neutron peak, in contrast, changes only from 2.21 to $2.07\MeV$, because the neutron SF appears at low densities where $M_n^*$ is close to $M_n$, which actually corresponds to the inner crust. A strong correlation between the proton gap and the effective mass was also found in the relativistic Hartree--Bogoliubov calculation~\cite{2004PhRvC..70f5801T}.

The three-body forces reduce the gaps as well. The peak gaps with M22 are 8.59, 4.54, and $5.14\MeV$ for $n$, $p$, and $\Lambda$, respectively, larger than those with M25 by factors of 3.5--4.6. In M25, the three-body forces are introduced, and the two-body couplings are refitted to the saturation properties (Sec.~\ref{sec:method}). As a result, $g_{\sigma N}$ decreases from 6.39 to 5.71 and $g_{\omega N}$ increases from 8.72 to 9.07, i.e., the pairing interaction of Eq.~\eqref{eq:kernel} is shifted toward weaker attraction and stronger repulsion. The suppression of the proton gap by three-body forces is consistent with previous studies~\cite{Zuo2004,Zhou2004,Lim2021}. For neutrons, those studies found only a small effect on the $^1S_0$ gap~\cite{Zuo2004,Drischler2017}, whereas the gap decreases by a factor of 4. This is because the three-body forces are involved with our pairing interaction only through the refitted two-body couplings, which modify the interaction at all densities, and no explicit three-body term is included in Eq.~\eqref{eq:kernel}.

The gaps with M22 seem too large, since the nucleon peaks are about four times as high as those of the models in FIG.~\ref{fig:gaps}. We thus regard M25 as the fiducial coupling set. The M22 result is still useful to check the $Y_p$-enhancement mechanism, because the proton gap marginally survives up to the onset of KC for $\Sigma_{Kn}=400$ MeV. The gap at $k_{F,p}=1.30\fm^{-1}$ is then $1.1\times10^{-3}\MeV$, three orders of magnitude larger than that without KC ($1.0\times10^{-6}\MeV$). The mechanism thus operates once proton SF overlaps with the KC phase, although such a small gap has no practical importance in astrophysical observables.

\subsection{On the \texorpdfstring{$\Xi^-$}{Xi-} superfluidity}
\label{sec:xi}

As with the previous subsection, we calculated the SF gap of $\Xi^-$ hyperons, which was found to be absent with the original Y+K EOS profiles. The maximum gap is confirmed to be below $10^{-6}\MeV$ over the whole density range for both M25 and M22, even with $M_b^*=M_b$.

\begin{figure*}[tp]
\includegraphics[width=\textwidth]{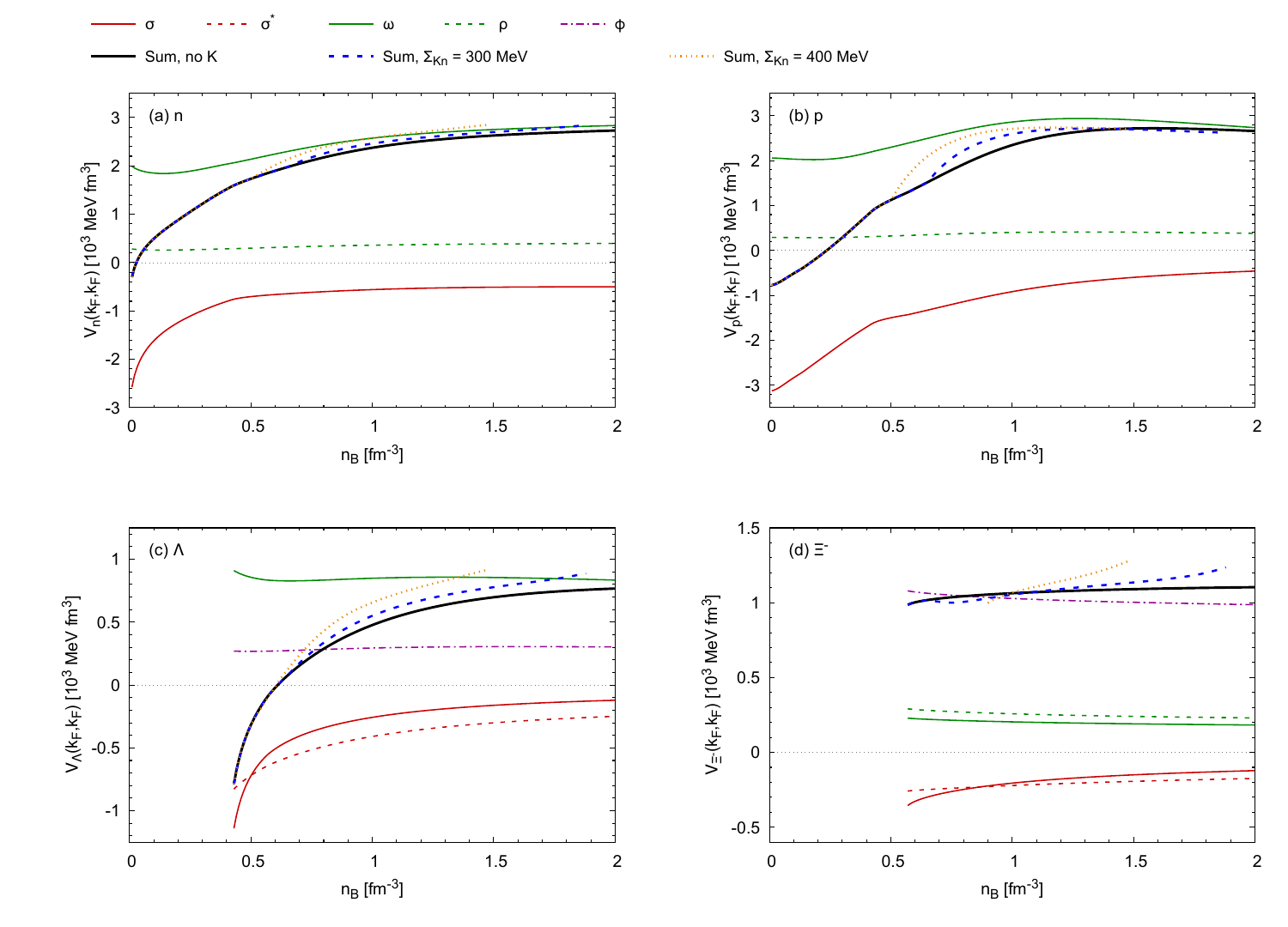}
\caption{Meson contributions to the diagonal matrix element $V_{F,b}$ of Eq.~\eqref{eq:kernel} with the M25 couplings for (a) neutrons, (b) protons, (c) $\Lambda$, and (d) $\Xi^-$ hyperons, as functions of $n_B$. Thin curves show the contributions of $\sigma$ (red solid), $\sigma^*$ (red dashed), $\omega$ (green solid), $\rho$ (green dashed), and $\phi$ (purple dash-dotted) without KC. Thick black solid, blue dashed, and orange dotted curves show their sums for no K, $\Sigma_{Kn}=300$ MeV, and 400 MeV, respectively. The curves for hyperons start at their onset densities.}
\label{fig:potentials}
\end{figure*}

FIG.~\ref{fig:potentials} shows the diagonal matrix element $V_{F,b}$ and its meson components. For $n$, $p$, and $\Lambda$, the total potential is attractive at low densities owing to the $\sigma$ and $\sigma^*$ exchanges, while it becomes repulsive for higher densities due to the $\omega$ component. Meanwhile, $\Xi^-$ potential shows strong repulsive at all densities, $V_\Xi(k_F,k_F)\simeq(1.0$--$1.1)\times10^3\MeV\fm^3$, which leads to the absence of $\Xi^-$ SF. We recognize that most of the repulsion comes from the strong $\phi$ exchange. This is because the $|g_{\phi\Xi}|=8.55$, given by the SU(6) relation $g_{\phi\Xi}=-2\sqrt2g_{\omega N}/3$, is more than twice as large as the other couplings of $\Xi^-$ (Table~\ref{tab:couplings}). The repulsion among hyperons due to the $\phi$ meson, which is the strongest for $\Xi$, was pointed out by Tu and Zhou~\cite{2022ApJ...925...16T} for the EOS of hyperonic matter, but not for the hyperon SF gaps (but see also \cite{2023arXiv231001922T}).

A positive $V_{F,b}$ alone does not exclude pairing, since the gap equation contains the off-diagonal matrix elements and $\Delta_b(k)$ can change its sign with $k$. The nucleon gaps, in fact, remain finite at densities where $V_{F,b}>0$ (see also similar result~\cite{1996NuPhA.598..390K} for neutron SFs). For $\Xi^-$, the full calculation gives a gap below
$10^{-6}\MeV$ with the original meson--baryon couplings
($g_{\sigma^*\Xi}=4$). By contrast, sizable $\Xi$ gaps
were obtained in
Refs.~\cite{2022PhRvC.106b5806T,2023arXiv231001922T},
where an attractive separable pairing force with the
same strength as that for nucleons is adopted for $\Xi$.
These contrasting results highlight the importance of
constraining the $\Xi\Xi$ pairing interaction for
reliable predictions of $\Xi^-$ SF.

Among the RMF coupling constants, $g_{\sigma^*\Xi}$ is the most uncertain. Normally, the RMF couplings of nucleons are calibrated to the saturation properties of nuclear matter, but the $\sigma^*$ meson does not couple to nucleons (see also TABLE \ref{tab:couplings}). The couplings $g_{\sigma^*Y}$ can therefore be determined only from the hyperon--hyperon interaction, and no experimental information is available, in particular, for the $\Xi\Xi$ interaction. In the $Y+K$ EOS, the value of $g_{\sigma^\ast \Xi}$ was taken so as to be consistent with the theoretical estimation of the binding (separation) energies of $^{15}_{\Xi^-}$C and $^{12}_{\Xi^-}$Be in the ground states of $\Xi^-$ hypernuclei in the RMF model calculation~\cite{sh2016}, which is based on the ``Kiso'' event, $\Xi^-$ + $^{14}$N $\rightarrow$ $^{15}_{\ \Xi}$C $\rightarrow$ $^{10}_{\ \Lambda}$Be + $^5_\Lambda$He at the KEK~E373 experiment\cite{nakazawa2015}, on the assumption that $^{15}_{\ \Xi}$C is an excited state with the $\Xi^-$ being in the 1$p$ state. This interpretation concerning the energy-level structure and the binding energy of the $\Xi^-$-$^{14}$N system is confirmed by the observation of the twin-$\Lambda$ hypernuclei (the ``IBUKI'' event) at the J-PARC E07 experiment\cite{hayakawa2021,yoshimoto2021}. In our $B$-$B$ interaction model, $g_{\sigma^\ast\Xi^-}$ is taken to be 4.0. In this case, one obtains $B^{\rm th}_{\Xi}(^{ \ \ 15}_{\ \Xi(s)}$C) = 8.1 MeV, which is consistent with the KINKA event [$B^{\rm exp}_{\Xi}(^{\ \ 15}_{\ \Xi(s)}$C) = (8.00$\pm$0.77 MeV)], while being larger than the IRRAWADDY event (6.27$\pm$0.27MeV)~\cite{yoshimoto2021}. \footnote{Throughout the paper, ``th'' (``exp'') denotes the theoretical value (experimental value).} In fact, $B_{\Xi}(^{ \ \ 15}_{\ \Xi(s)}$C) should be sensitive to the value of $g_{\sigma \Xi^-}$ rather than $g_{\sigma^\ast \Xi^-}$, and the dependence of $B_{\Xi}(^{ \ \ 15}_{\ \Xi(s)}$C) on $g_{\sigma^\ast\Xi^-}$ 
may be weak, as one can see from FIG.~\ref{fig:ap1} in Appendix A. Therefore, the optimal value of $g_{\sigma^\ast\Xi^-}$ should be determined by relaxing the restriction for both $g_{\sigma \Xi^-}$ and $g_{\sigma^\ast \Xi^-}$.
According to other RMF EOSs with hyperons compatible with astrophysical observations~\cite{Schaffner1996,Miyatsu2013}, we vary $g_{\sigma^*\Xi}$ from 4 to 12 in the pairing matrix elements, keeping the composition and effective masses of M25.

\begin{figure*}[tp]
\includegraphics[width=\textwidth]{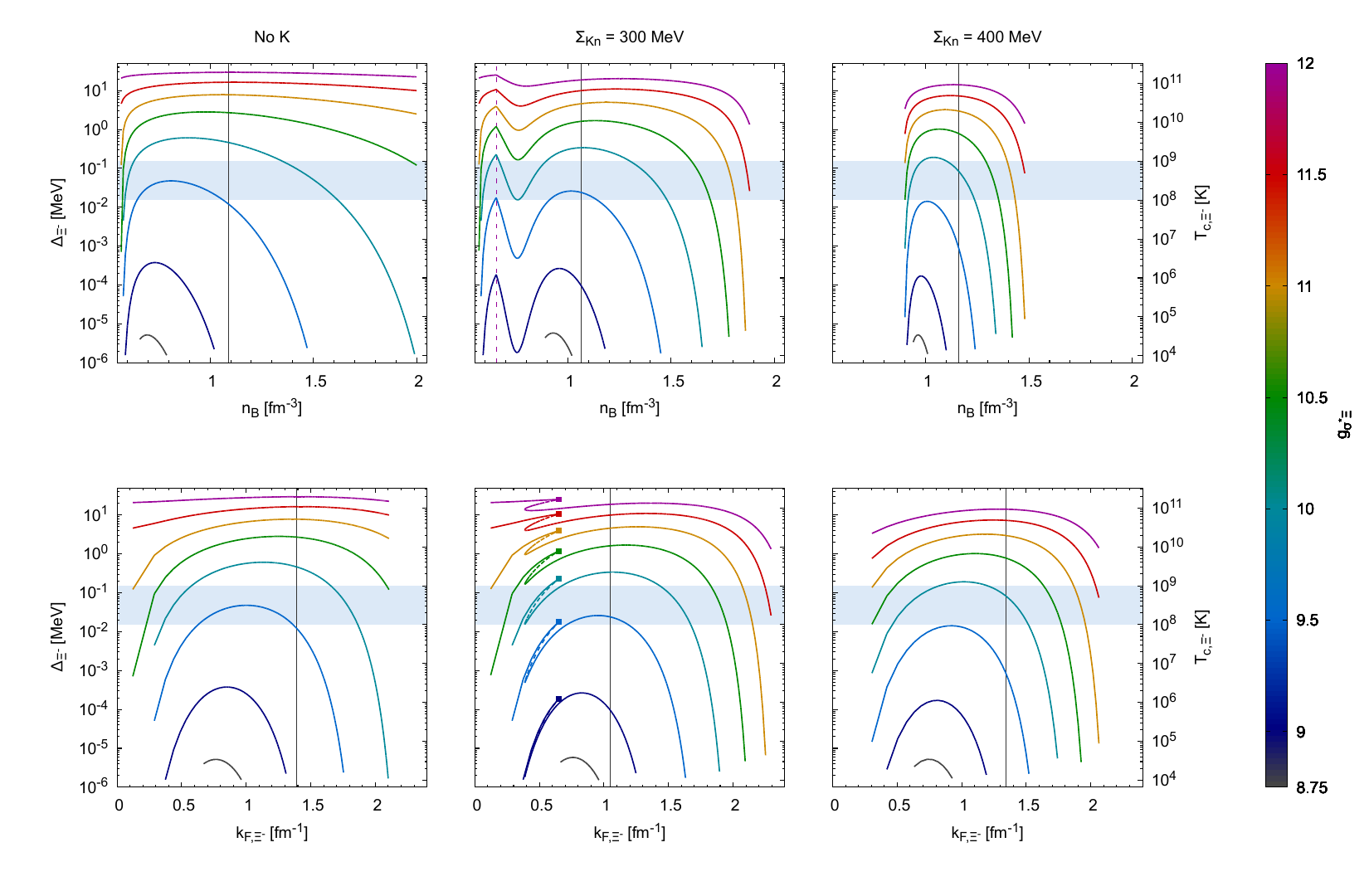}
\caption{Gaps (left axes) and critical temperatures (right axes) of $\Xi^-$ for $g_{\sigma^*\Xi}=8.75$--12 (colors) as functions of $n_B$ (upper panels) and $k_{F,\Xi}$ (lower panels) for no K (left), $\Sigma_{Kn}=300$ MeV (middle), and 400 MeV (right). The results with $\Tc<10^4$~K are not shown. The blue bands indicate $\Tc=10^8$--$10^9$~K, typical internal temperatures of NSs, and the thin solid vertical lines indicate the center of the maximum-mass star~\cite{2026PhRvC.114d5805B}. The magenta dashed line in the upper middle panel marks the onset of KC. In the lower middle panel, the dashed portions correspond to the densities where $k_{F,\Xi}$ decreases with $n_B$, and the filled squares to the onset of KC.}
\label{fig:ximap}
\end{figure*}

FIG.~\ref{fig:ximap} shows $g_{\sigma^*\Xi}$ dependence of SF gaps of $\Xi^-$ hyperons. We found that $\Xi^-$ SF appears for $g_{\sigma^*\Xi}\gtrsim8.75$, and the gap increases rapidly with $g_{\sigma^*\Xi}$: without KC, the peak $\Tc$ is $2.5\times10^6$, $4.0\times10^9$, and $5.2\times10^{10}$~K for $g_{\sigma^*\Xi}=9$, 10, and 11, respectively. The threshold for the appearance of the SF gap is understood from FIG.~\ref{fig:potentials}(d). Since the $\sigma^*$ term is proportional to $g_{\sigma^*\Xi}^2$, $V_\Xi(k_F,k_F)$ \textit{can be} negative for $g_{\sigma^*\Xi}\gtrsim9$, i.e., when the $\sigma^*$ attraction is about five times as strong as the original one. Compared with typical internal temperatures of NSs ($T\sim10^8$--$10^9$~K), $\Xi^-$ hyperons become in superfluid for $g_{\sigma^*\Xi}\gtrsim10$. Thus, we point out that the realization of $\Xi^-$ SF strongly depends on $g_{\sigma^*\Xi}$, which cannot be determined from the EOS, unlike other coupling constants.

Two limitations of this comparison should be kept in mind. First, the EOS is not recalculated for each $g_{\sigma^*\Xi}$, whose uncertainties may affect the $Y$+$K$ EOS profiles themselves~\cite{SchaffnerBielich2002}. However, the repulsive $\phi$ mean field opposes an increase in the $\Xi^-$ fraction~\cite{2022ApJ...925...16T} and would moderate
the response to the additional scalar attraction. Moreover, in our Y+K EOS, $\Xi^-$ fraction is small (at most 8\%), which implies that $g_{\sigma^*\Xi}$'s uncertainty may have a limited impact on
global stellar properties such as the NS mass and radius. Second, for $g_{\sigma^*\Xi}\gtrsim11.5$, the gap becomes comparable to the kinetic Fermi energy, and the weak-coupling relation of Eq.~\eqref{eq:Tc} is less reliable. Nevertheless, this problem would be irrelevant to any situation in practice: Already at $g_{\sigma^*\Xi}=11.5$, the calculated critical temperature lies well above typical NS core temperatures ($T\sim10^8$--$10^9$ K) over most of the $\Xi^-$-containing region. The $\Xi^-$ component is then in a deeply SF state, and weak interactions involving $\Xi^-$ are completely suppressed (e.g., \cite{2001PhR...354....1Y}). Further increases of $g_{\sigma^*\Xi}$ would therefore have little additional effect on astrophysical phenomena such as NS cooling.


\subsection{Suppression of hyperon superfluidity by kaon condensation}
\label{sec:hyperonKC}

Unlike nucleon SF, hyperon SF overlaps in density with the KC phase and is weakened by KC. As shown in FIG.~\ref{fig:gaps}(c), the peak of the $\Lambda$ gap, located at $n_B\simeq0.48\fm^{-3}$, is unchanged because it lies below the onset of KC. For $\Sigma_{Kn}=400$ MeV, the gap is suppressed above the onset at $k_{F,\Lambda}=1.20\fm^{-1}$, and $\Tcb{\Lambda}$ falls below $10^8$~K at $k_{F,\Lambda}=1.66\fm^{-1}$ ($n_B=0.61\fm^{-3}$) instead of $1.77\fm^{-1}$ ($0.63\fm^{-3}$) without KC. This suppression is due to the decrease of $M_\Lambda^*$ in the KC phase (FIG.~\ref{fig:background}(k)). For $\Sigma_{Kn}=300$ MeV, KC sets in at $k_{F,\Lambda}=1.85\fm^{-1}$, where the gap has almost vanished, so that the $\Lambda$ gap is the same as that without KC.

Compared to $\Lambda$ SF, the effect of KC is more visible for $\Xi^-$ SF (FIG.~\ref{fig:ximap}) once $g_{\sigma^*\Xi}$ is taken to be large. For $g_{\sigma^*\Xi}=10$, the peak $\Tcb{\Xi^-}$ decreases from $4.0\times10^9$~K without KC to $2.2\times10^9$ and $1.3\times10^9$~K for $\Sigma_{Kn}=300$ and 400 MeV, respectively. For $g_{\sigma^*\Xi}=9$--11, the reduction factor is 1.4--1.8 and 2.2--3.2 for $\Sigma_{Kn}=300$ MeV and 400 MeV, respectively. As seen in the lower panels of FIG.~\ref{fig:ximap}, $\Tcb{\Xi^-}$ at a given $k_{F,\Xi}$ is lower in the KC phase, reflecting the smaller $M_\Xi^*$ (FIG.~\ref{fig:background}(l)). For $\Sigma_{Kn}=400$ MeV, $\Xi^-$ SF is further limited to $n_B\geq0.89\fm^{-3}$, since the onset of $\Xi^-$ is shifted to a higher density by KC.

\begin{figure}[tp]
\includegraphics[width=\linewidth]{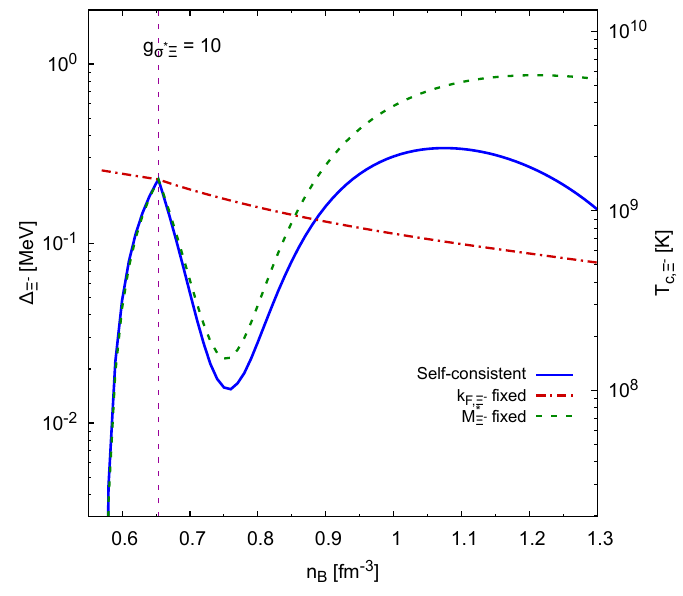}
\caption{Gap (left axis) and critical temperature (right axis) of $\Xi^-$ for $g_{\sigma^*\Xi}=10$ obtained with $k_{F,\Xi}$ and $M_\Xi^*$ of the EOS (blue solid curve), with $k_{F,\Xi}$ fixed to its value at the onset of KC (red dash-dotted curve), and with $M_\Xi^*$ fixed to its value at the onset (green dashed curve). The vertical magenta dashed lines indicate the onset of KC.
}
\label{fig:twopeak}
\end{figure}

For $\Sigma_{Kn}=300$ MeV, the $\Xi^-$ gap has two peaks as a function of $n_B$ (FIG.~\ref{fig:ximap}). FIG.~\ref{fig:twopeak} shows that this structure is caused by the density dependence of the composition. In this case, $\Xi^-$ hyperons appear at $n_B=0.57\fm^{-3}$, before the onset of KC at $0.65\fm^{-3}$. Above the onset, the $K^-$ condensate takes over the negative charge from $\Xi^-$~\cite{2025PhRvC.111d5802M}, and $k_{F,\Xi}$ decreases from 0.65 to $0.39\fm^{-1}$ at $n_B=0.75\fm^{-3}$ (FIG.~\ref{fig:background}(d)), i.e., the $\Xi^-$ number density decreases by 79\%. At higher densities, the baryon chemical potential keeps rising and $\Xi^-$ hyperons increase again. The gap follows this behavior: for $g_{\sigma^*\Xi}=10$, $\Tcb{\Xi^-}$ drops from $1.5\times10^9$~K at the onset of KC to $1.0\times10^8$~K at $n_B=0.76\fm^{-3}$, and recovers to $2.2\times10^9$~K at $1.07\fm^{-3}$.

To separate the roles of the composition and the effective mass, we also solve the gap equation with either $k_{F,\Xi}$ or $M_\Xi^*$ fixed to its value at the onset of KC, whose results are shown in FIG.~\ref{fig:twopeak}. With $k_{F,\Xi}$ fixed, the gap decreases monotonically with $n_B$ owing to the decrease of $M_\Xi^*$, and the second peak does not appear. With $M_\Xi^*$ fixed, in contrast, the valley-like structure remains, and the second peak is even higher than that with the EOS. This behavior appears regardless of $g_{\sigma^*\Xi}$ values, confirming that the two peaks originate from the non-monotonic density dependence of the $\Xi^-$ fraction, and the decrease of $M_\Xi^*$ only lowers the second peak. For $\Sigma_{Kn}=400$ MeV, KC precedes the appearance of $\Xi^-$, and the gap has a single peak.

These results, together with the absence of the proton enhancement, show that the density dependence of the particle fractions is essential for describing baryon SF in $Y$+$K$ matter. The onset density of KC relative to the SF region of each baryon determines whether KC affects the gap, and the competition between KC and $\Xi^-$ hyperons produces the two peaks of $\Tcb{\Xi^-}$. Gap calculations at fixed particle fractions, or as functions of $k_{F,b}$ alone, would miss these features, although this has often been assumed.

\section{Discussion}
\label{sec:discussion}
\subsection{Implications for neutron star cooling}
\label{sec:cooling}

In $Y$+$K$ matter, $np$DU, $\Lambda p$DU, and KU of each baryon act as fast neutrino cooling processes~\cite{2026PhRvC.114d5805B}, as summarized in Table~\ref{tab:cooling}. All of their emissivities are proportional to $T^6$, with prefactors of $4.0\times10^{27}$, $1.6\times10^{26}$, and $\approx10^{25}$~erg~cm$^{-3}$~s$^{-1}$ for $np$DU, $\Lambda p$DU, and $pp$KU ($nn$KU), respectively (but see also \cite{2027Muto} for accurate calculation). Thus, KU is hidden behind DU unless both DU processes are suppressed. The SF of a baryon involved in a process reduces its emissivity by  $\sim\exp(-1.76T_{c,b}/T)$ for $T\ll T_{c,b}$~\cite{1998PhR...292....1T}.

\begin{table}[t]
\caption{Fast neutrino processes in $Y$+$K$ matter~\cite{2026PhRvC.114d5805B} and the baryons whose SF suppresses them. Inverse reactions are implicit, $l=e,\mu$, and $\langle K^-\rangle$ denotes the condensate. $\Xi^-\Lambda$DU is kinematically forbidden in the present EOSs.}
\label{tab:cooling}
\begin{ruledtabular}
\begin{tabular}{lll}
Process & Reaction & Suppressed by SF of\\
$np$DU & $n\to p+l+\bar\nu_l$ & $n$ or $p$\\
$\Lambda p$DU & $\Lambda\to p+l+\bar\nu_l$ & $\Lambda$ or $p$\\
$\Xi^-\Lambda$DU & $\Xi^-\to\Lambda+l+\bar\nu_l$ & $\Xi^-$ or $\Lambda$\\
$bb$KU & $b+\langle K^-\rangle\to b+l+\bar\nu_l$ & $b$ ($=n,p,\Lambda,\Xi^-$)\\
\end{tabular}
\end{ruledtabular}
\end{table}

\begin{figure*}[tp]
\includegraphics[width=\textwidth]{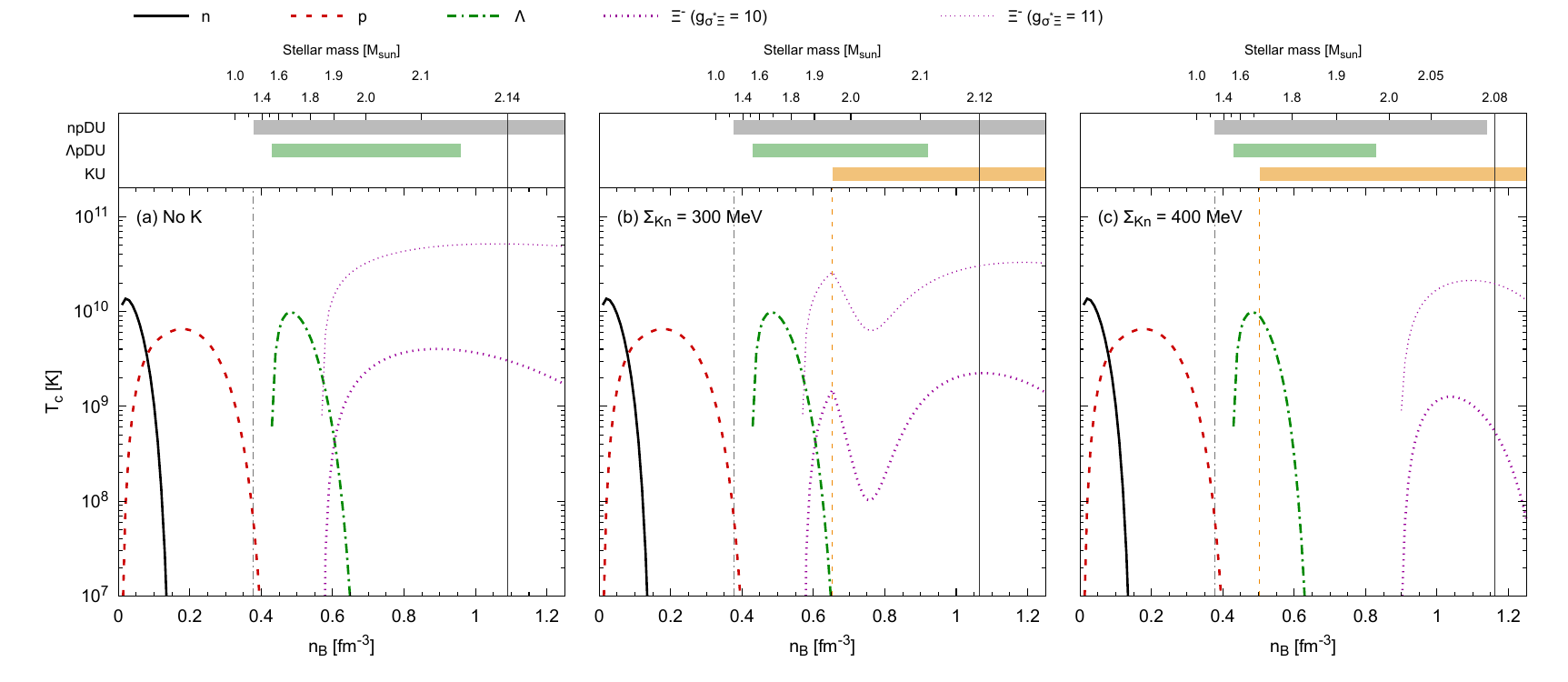}
\caption{Critical temperatures of $^1S_0$ SF of neutrons (black solid), protons (red dashed), $\Lambda$ (green dash-dotted), and $\Xi^-$ hyperons for $g_{\sigma^*\Xi}=10$ and 11 (thick and thin purple dotted) as functions of $n_B$ for (a) no K, (b) $\Sigma_{Kn}=300$ MeV, and (c) 400 MeV. The horizontal bars above each panel show the density ranges where $np$DU, $\Lambda p$DU, and KU are allowed. The upper axes give the mass of the star whose central density is $n_B$, in units of the solar mass, with ticks at every $0.1M_\odot$ from $1.0M_\odot$; the rightmost value is the maximum mass. Gray dash-dotted and orange dashed vertical lines indicate the threshold of $np$DU and the onset of KC, respectively, and thin solid lines the center of the maximum-mass star.}
\label{fig:summary}
\end{figure*}

FIG.~\ref{fig:summary} summarizes the present results from the viewpoint of rapid cooling. The critical temperatures are plotted against $n_B$, together with the density ranges where the fast processes are allowed. We determine the ranges of $np$DU and $\Lambda p$DU from the triangle condition among $k_{F,i}$ of the two baryons and electrons, and regard KU as allowed above the onset of KC. At $n_B>0.83$--$0.96\fm^{-3}$, $\Lambda p$DU is forbidden again, since $Y_e$ is too small to satisfy this condition. $np$DU is also forbidden again in very high-density regions with $\Sigma_{Kn}=400~{\rm MeV}$.
The stellar masses on the upper axes are obtained by solving the Tolman--Oppenheimer--Volkoff(TOV) equation with the same EOSs, and reproduce those in Table~I of Ref.~\cite{2026PhRvC.114d5805B}.

With the $^1S_0$ gaps alone, fast cooling is governed by $np$DU, irrespective of hyperons and KC. The threshold density of $np$DU is $n_B=0.38\fm^{-3}$, which is the central density of a star with $M\simeq1.3M_\odot$. At this density, the proton critical temperature has already decreased to about $10^8$~K, and neutron $^1S_0$ SF has disappeared at $n_B\simeq0.13\fm^{-3}$. The proton SF region obtained here is narrower than that of the ``shallow'' model assumed in Ref.~\cite{2026PhRvC.114d5805B}. It is quite different from the ``deep'' model, in which $\Tcb{p}\sim10^{10}$~K is kept beyond $5n_0$ with $n_0=0.16\fm^{-3}$, and KU dominates the neutrino emission of massive stars. Massive NSs with $M\gtrsim1.3M_\odot$ are therefore expected to cool as rapidly as in the case without SF of Ref.~\cite{2026PhRvC.114d5805B}, where no signature of hyperons or KC is seen in the cooling curves.

This conclusion is not changed by $\Lambda$ SF. The $\Lambda$ hyperons are superfluid with $\Tcb{\Lambda}>10^9$~K from their onset up to $n_B=0.59\fm^{-3}$, i.e., in the whole $\Lambda$-mixed core of stars with $1.5\lesssim M\lesssim1.9M_\odot$ ($1.8M_\odot$ for $\Sigma_{Kn}=400$ MeV). In such stars, $\Lambda p$DU and $\Lambda\Lambda$KU are suppressed, while they operate in the inner core of more massive stars, where $\Lambda$ hyperons are not in SF state. Since $np$DU is stronger than $\Lambda p$DU by more than an order of magnitude, the cooling curves are hardly affected by $\Lambda$ SF.

The situation may change if neutrons make $^3P_2$ pairs in the core. This pairing is not calculated in this work, and the $^3P_2$ baryon gap at high densities is highly uncertain even compared to $^1S_0$ baryons. The critical temperatures of the available models differ by more than an order of magnitude~\cite{Page2004,2015PhRvC..91a5806H}, the cooling of the NS in Cassiopeia~A suggests a peak value of (5--9)$\times10^8$~K~\cite{2011PhRvL.106h1101P,2011MNRAS.412L.108S}, and medium polarization and short-range correlations can strongly reduce the gap~\cite{Schwenk2004,Dong2013,Ding2016}. If $^3P_2$ neutron SF is weak, the above conclusion holds. If it is strong over the whole core, $np$DU and $nn$KU are suppressed, and fast cooling is controlled by the processes without neutrons, i.e., $\Lambda p$DU, $pp$KU, and hyperon KU.

Whether KU cooling is visible from cooling curves highly depends on $\Sigma_{Kn}$. For $\Sigma_{Kn}=300$ MeV, KC sets in at $n_B=0.65\fm^{-3}$, where $\Lambda$ hyperons have already exists. Since $\Lambda p$DU, whose emissivity is much higher than that of $pp$KU, operates in the same region, the signature of $\Lambda$ hyperons rather than KC appears, as in the shallow and medium models of Ref.~\cite{2026PhRvC.114d5805B}. For $\Sigma_{Kn}=400$ MeV, KC sets in at $0.50\fm^{-3}$, inside the $\Lambda$ SF region. In stars with central densities of 0.50--$0.59\fm^{-3}$ ($M\simeq1.7$--$1.8M_\odot$), both DU processes are then suppressed by neutron and $\Lambda$ SF, and $pp$KU with non-SF protons is expected to dominate. Thus, $^3P_2$ neutron SF and $^1S_0$ $\Lambda$ SF may play the role of strong proton SF, although only in a narrow mass range.

The role of $\Xi^-$ SF is to suppress $\Xi^-\Xi^-$KU, which is the strongest KU process of hyperons because of the large $M_\Xi^*$~\cite{2026PhRvC.114d5805B} (see also \cite{2027Muto}). With the original coupling constants from the Y+K EOS, $\Xi^-$ hyperons are in normal states, and hence $\Xi^-\Xi^-$KU is not suppressed. For $g_{\sigma^*\Xi}\gtrsim10$, they become superfluid with $\Tcb{\Xi^-}\gtrsim10^9$~K around the center of massive stars, and $\Xi^-\Xi^-$KU could be suppressed; for $\Sigma_{Kn}=300$ MeV, the suppression becomes weak around $n_B=0.76\fm^{-3}$, where $\Tcb{\Xi^-}$ has the minimum. Such effects are important only when DU and nucleon KU are suppressed, e.g., by $^3P_2$ SF of both neutrons and protons in the KC phase~\cite{1995PThPh..94..457T}. Whether such pairing is realized with the small effective masses of the present EOS is an open question.

The above discussion is based only on the density ranges of SF and of the neutrino processes. To clarify whether KC can be probed with the temperature observations of cold NSs~\cite{2024NatAs...8.1020M}, self-consistent cooling calculations with the present gaps are necessary. For this purpose, we give fitting formulae for $T_{c,b}$ in Appendix~\ref{app:fits}. A consistent treatment of the EOS for a larger $g_{\sigma^*\Xi}$ is also required, since it changes the $\Xi^-$ fraction and the stellar structure. Such calculations, including the uncertainty of $^3P_2$ pairing, are left for our future work.

\subsection{$\Xi^-$ superfluidity and hyperon-hyperon interaction}
\label{sec:lattice}

The absence of $\Xi^-$ SF with $g_{\sigma^*\Xi}=4$ means that the $\Xi\Xi$ interaction of the present RMF model is repulsive in the $^1S_0$ channel. Although this is in line with the experimental ground-state binding energy of $^{ \ 15}_{\ \ \Xi}$C (see Appendix \ref{app:sigma-ast-Y}), Lattice QCD calculations by the HAL QCD Collaboration give a different picture: The $\Xi\Xi(^1S_0)$ potential has a repulsive core surrounded by an attractive pocket, and the net interaction at low energies is attractive without a bound state, both at $m_\pi=0.51$~GeV~ and near the physical point~\cite{Doi2018} (see also Ref.~\cite{Aoki:2020}). In the RMF interaction, $V_\Xi(k_F,k_F)$ in the low-density limit is $+9.8\times10^2\MeV\fm^3$ for $g_{\sigma^*\Xi}=4$, and becomes negative only for $g_{\sigma^*\Xi}>8.8$. The lattice QCD results thus suggest a $\sigma^*$--$\Xi$ coupling much stronger than the original one, in the range where $\Xi^-$ SF appears in our calculation. For a quantitative constraint, the scattering parameters of the RMF interaction need to be compared with those of lattice QCD, taking account of medium effects.

The $\Lambda$ gap also depends on the $\sigma^*$ coupling. In the $Y$+$K$ EOS, $g_{\sigma^*\Lambda}=7.2$ was determined to reproduce the binding energy of $^{11}_{\Lambda\Lambda}$Be (Hida event)~\cite{Ahn_2013,2022PTEP.2022i3D03M,2025PhRvC.111d5802M} (See FIG.~\ref{fig:ap2} in Appendix~A.). The resulting peak gap of $1.49\MeV$ is larger than the gaps of a few tenths of MeV obtained with the Nijmegen $\Lambda\Lambda$ interactions~\cite{Wang2010}, and the critical temperature and density range of $\Lambda$ SF are known to depend considerably on the hyperon--hyperon interaction~\cite{2006PThPh.115..355T,Wang2010}. Polarization effects and meson--baryon form factors, which are not included in the present pairing interaction, are further sources of uncertainty in such comparisons. 

Several double-Lambda hypernuclei have been accumulated, such as the NAGARA,  DEMACHIYANAGI, HIDA, MIKAGE, and MINO events~\cite{Ahn_2013,ekawa2019}. Nevertheless, further experimental information on double-strangeness systems is necessary to determine the strength of hyperon SF, i.e., $ g_{\sigma^*\Lambda}$, according to hypernuclear measurements.


\section{Conclusion}
\label{sec:conclusions}
We have investigated $^1S_0$ baryon SF in $Y$+$K$ matter by solving the gap equation with the meson-exchange interaction, focusing on the effects of KC. Our main conclusions are as follows:
\begin{itemize}
\item Neutron and proton SF are not affected by KC. The proton gap vanishes at $n_B\simeq0.43\fm^{-3}$, below the onset of KC at $n_B\geq0.50\fm^{-3}$. The $Y_p$-enhancement mechanism due to the increase of the proton fraction, which was reported in kaon-condensed matter without hyperons, is thus not seen, and the strong proton SF conjecture for the signature of seeing KU cooling from cold NSs does not hold for $^1S_0$ protons.
\item The density dependence of the effective masses reduces the peaks of the neutron, proton, and $\Lambda$ gaps as compared with the case of free baryon masses by factors of 2.2 and 4.0, respectively. The couplings refitted with three-body forces reduce all the gaps by factors of $\approx 4$. The inclusion of effective masses and three-body forces is plausible in that our $n,p$'s SF gap is comparable with the previous one.
\item No $\Xi^-$ SF appears with the original coupling $g_{\sigma^*\Xi}=4$, because of the strong repulsion due to the $\phi$ meson. However, it appears for $g_{\sigma^*\Xi}\gtrsim9$, and $\Tcb{\Xi^-}$ exceeds $10^9$~K for $g_{\sigma^*\Xi}\gtrsim10$. Experimental information on the $\Xi\Xi$ interaction is valuable to constrain $g_{\sigma^*\Xi}$ that cannot be constrained by the nuclear saturation properties, which may reveal the efficiency of hyperon-induced rapid cooling.
\item Hyperon SF is weakened by KC. The $\Lambda$ gap is suppressed at high densities for $\Sigma_{Kn}=400$ MeV. As for the $\Xi^-$ gap, the peak $\Tcb{\Xi^-}$ decreases by a factor of 1.4--3.2, depending on the values of the $\Sigma_{Kn}$ and $g_{\sigma^\ast \Xi^-}$. For $\Sigma_{Kn}=300$ MeV, $\Tcb{\Xi^-}$ has two peaks, reflecting the non-monotonic density dependence of the $\Xi^-$ fraction.
\end{itemize}

These results show that the density dependence of the particle fractions needs to be taken into account properly to evaluate baryon SF in dense matter with KC. Regarding NS cooling, the $^1S_0$ gaps alone do not suppress $np$DU, and the signature of KC is hidden unless other pairing, such as $^3P_2$ neutron SF, is strong at high densities. We are going to perform cooling calculations with the present gaps to examine whether KC can be probed with the temperature observations of cold NSs.


In our calculation, no $Y_p$-enhancement mechanism was observed because proton SFs vanish before the onset density of KC. However, if the onset density of KC is taken to be lower, this mechanism may still be possible. In the case of $s$-wave KC, a larger $\Sigma_{Kn}$ lowers the onset density, but it also softens the EOS: the maximum mass decreases from $2.12M_\odot$ to $2.08M_\odot$ for $\Sigma_{Kn}=300$ MeV and 400 MeV, respectively~\cite{2025PhRvC.111d5802M}, so that a much larger $\Sigma_{Kn}$ is difficult to reconcile with the $2M_\odot$ observations. 


A promising candidate to make $Y_p$-enhancement mechanism visible is the incorporation of $p$-wave KC. In hyperonic matter, there is a possibility that the $p$-wave kaon--baryon interaction can induce KC at densities lower than the onset of $s$-wave KC~\cite{Muto2002pwave,Muto2004meson}. In the presence of the $p$-wave KC, a baryonic state may become a quasi-baryonic state which is a superposition of, e.g., the proton and $\Lambda$ hyperon, $|\tilde p \rangle = \alpha |p\rangle + \beta | \Lambda\rangle$, and one should consider the pairing interactions between the quasi-baryons. It has also been suggested that a first-order transition to proton-rich matter with a $p$-wave condensate at $n_B\lesssim2n_0$~\cite{Kolomeitsev2003}. If the proton fraction increases at such densities, proton SF may be enhanced and extend to higher densities, as assumed in the strong proton SF conjecture. Proton gap calculations with $p$-wave KC are therefore worth performing in the future.

How the $Y_p$-enhancement mechanism is realized might be an interesting issue, depending on the properties of high-density matter. For example, \(p\)-wave pion condensation is another candidate where this mechanism is likely to be realized~\cite{Takatsuka:1984ptp_proton}, potentially leading to the suppression of the \(np\)DU process and pion Urca process (see \cite{Tsuruta:2002apjl} for relevant discussion). In this case, cooling curves with a large-symmetry-energy EOS, which generally results in rapid cooling even in very low-mass NSs~\cite{Dohi2022}, may shift toward a slower cooling scenario. However, the net cooling behavior also depends on whether the \({}^{3}P_{2}\) neutron pairing survives or is strongly suppressed in the presence of pion softening~\cite{2005A&A...444..913G} and pion condensation~\cite{1994ApJ...431..309U}. Takatsuka and Tamagaki (1981)~\cite{TT81} suggested that proton SF can survive under neutral pion condensation, although their calculation employed phenomenological two-body potentials and treated \(M_{p}^{*}\) and \(Y_{p}\) as free parameters. A self-consistent calculation of the proton SF gap to confirm this quantitatively is left for future work.


\begin{acknowledgments}
We are grateful to M. Matsuzaki for fruitful discussions on baryon superfluidity on the relativistic formulation, and B. Bhat and T. Noda on the cooling scenario. This work is supported by JSPS KAKENHI (25K17403).
\end{acknowledgments}

\appendix
\section{Estimation of the $\sigma^\ast$-$Y$ coupling constants}
\label{app:sigma-ast-Y}

\subsection{$\sigma^\ast$-$\Xi^-$ coupling constant}
\label{subsec:sigma-ast-Xi}

\begin{figure}[tp]
\includegraphics[width=0.6\textwidth]{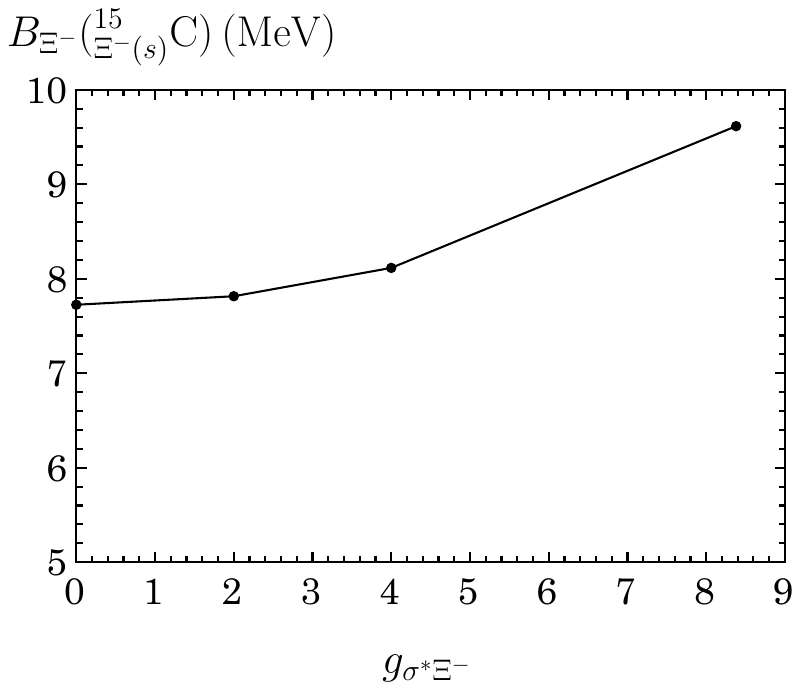}~\vspace{-8.0cm}~
\caption{The calculated values of the separation energy of the ground state of $^{15}_{\Xi^-}{¥\rm C}$, $B_{\Xi}(^{ 15}_{\ \Xi}{\rm C})$, for $g_{\sigma \Xi^-}$ =1.94 
at several values of $g_{\sigma^\ast \Xi^-}$ are shown by the dots, which are connected with solid lines. The allowable ranges by the experiments are shown by the dashed lines~\cite{yoshimoto2021}.}
\label{fig:ap1}
\end{figure}

In connection with the ``KISO''  and ``IBUKI'' events, the separation energy of the ground state of the  $^{ \ 15}_{\ \ \Xi}$C is estimated from 
\begin{equation}
B_{\Xi}(^{ 15}_{\ \Xi}{\rm C}) \equiv B^{\rm th} (^{ 15}_{\ \Xi}{\rm C}) - B^{\rm th} (^{ 14}_{\ 7} {\rm N}) \ , 
\label{eq:BXi}
\end{equation}
where the binding energies $B^{\rm th}(^{ 15}_{\ \Xi}{\rm C})$ and $B^{\rm th} (^{ 14}_{\ 7} {\rm N})$ are calculated at given $g_{\sigma \Xi^-}$ and $g_{\sigma^\ast \Xi^-}$
by the use of  our $B$-$B$ interaction model extended to finite nuclei in the local density approximation~\cite{Muto2009}.
For $g_{\sigma \Xi^-}$ =1.94, the calculated values of the $B_{\Xi}(^{ 15}_{\ \Xi}{\rm C})$
at several values of $g_{\sigma^\ast \Xi^-}$ are shown by the dots in FIG.~\ref{fig:ap1}. 
The dots are connected by the solid lines for guidance.

\subsection{$\sigma^\ast$-$\Lambda$ coupling constant}
\label{subsec:sigma-ast-Lambda}

Referring to the ``Hida event'' in the KEK-E373 experiment, one estimates the bond energy of the 
$\Delta B_{\rm \Lambda\Lambda}(^{\ 11}_{\Lambda\Lambda}{\rm Be})$ as
\begin{equation}
\Delta B_{\rm \Lambda\Lambda}(^{\ 11}_{\Lambda\Lambda}{\rm Be})\equiv B_{\Lambda\Lambda}(^{\ 11}_{\Lambda\Lambda}{\rm Be})-2\bar B_\Lambda (^{10}_\Lambda {\rm Be}) 
\label{eq:bondBe}
\end{equation}
with 
\begin{equation}
B_{\Lambda\Lambda}(^{\ 11}_{\Lambda\Lambda}{\rm Be}) \equiv 
B^{\rm th}(^{\ 11}_{\Lambda\Lambda}{\rm Be}) - 
B^{\rm exp}(^9{\rm Be}) \ , 
\label{eq:BLL}
\end{equation}
where $B^{\rm th}(^{\ 11}_{\Lambda\Lambda}{\rm Be})$ is the theoretical value of the binding energy of the 
$^{\ 11}_{\Lambda\Lambda}{\rm Be}$, obtained by the use of  our $B$-$B$ interaction model~\cite{Muto2009}. $B^{\rm exp}(^9{\rm Be})$ is the experimental value of the binding energy of 
$^9{\rm Be}$ being fixed to 58.16~MeV. In Eq.~(\ref{eq:bondBe}), $\bar B_\Lambda (^{10}_\Lambda {\rm Be}) $ is the (2$J$+1) average of the empirical separation energy of the $^{10}_\Lambda {\rm Be}$ (=8.86$\pm$ 0.11MeV taken from Ref.~\cite{ghm2016}).

\begin{figure}[tp]
\includegraphics[width=0.6\textwidth]{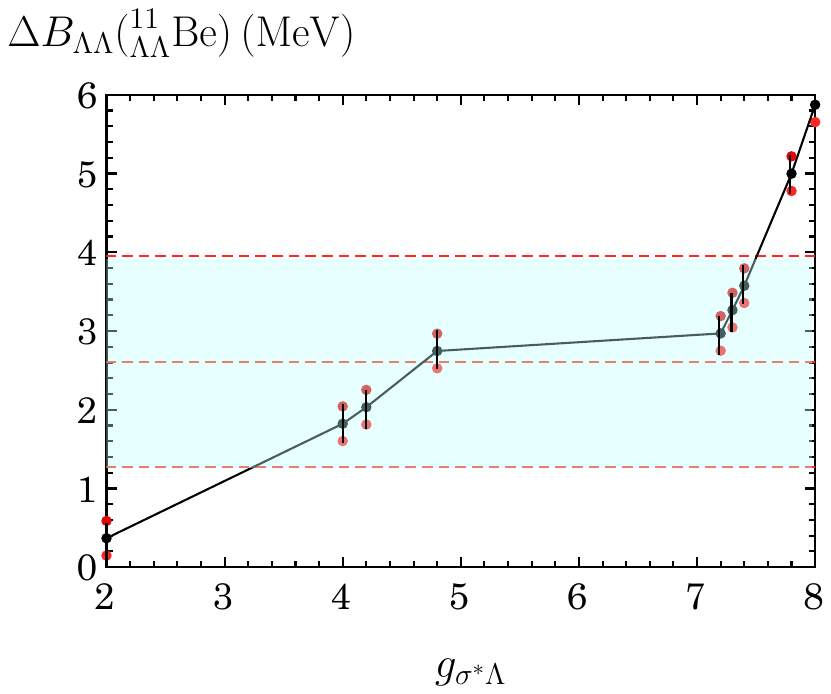}~\vspace{-8.0cm}~
\caption{The calculated values of the bond energy of $^{\ 11}_{\Lambda\Lambda}{\rm Be}$, $\Delta B_{\rm \Lambda\Lambda}(^{\ 11}_{\Lambda\Lambda}{\rm Be})$, for $g_{\sigma\Lambda}$ = 3.84 at several values of $g_{\sigma^\ast \Lambda}$ are shown by the dots. The dots for the central values are connected by the solid lines for guideline. The allowable range by the experiment~\cite{Ahn_2013} is shown by the dashed lines.}
\label{fig:ap2}
\end{figure}

In FIG.~\ref{fig:ap2}, the calculated values of the $\Delta B_{\rm \Lambda\Lambda}(^{\ 11}_{\Lambda\Lambda}{\rm Be})$ for $g_{\sigma\Lambda}$ = 3.84 
at several values of $g_{\sigma^\ast \Lambda}$ are shown by the dots with allowance for the uncertainties of the $\bar B_\Lambda (^{10}_\Lambda {\rm Be}) $. The dots for the central values are connected by the solid lines for guideline. The experimentally allowable range is shown by the dashed lines. The optimal value of $g_{\sigma^\ast \Lambda}$ is read as 7.2, which is near to the central value of the experimental result, $\Delta B_{\Lambda\Lambda}^{\rm exp} (^{11}_{\Lambda\Lambda}{\rm Be})$=2.61$\pm$1.34~MeV~\cite{Ahn_2013}.

\section{Khodel method and numerical convergence}
\label{app:convergence}

Here, we first review the Khodel method and examine the numerical convergence in our gap code. For this section only, we omit the subscript $b$ for simplicity.

\subsection{Equations and convergence criteria}
In the Khodel method~\cite{1996NuPhA.598..390K}, the gap and the pairing interaction are decomposed as:
\begin{align}
 \Delta(k)&=\Delta_F\chi(k),\quad\chi(k_F)=1,\\
 V(k,k')&=V_F\phi(k)\phi(k')+W(k,k'),\\
 \phi(k)&=V(k,k_F)/V_F,
\end{align}
where $V_F\equiv V(k_F,k_F)$ is assumed to be nonzero. The remainder $W(k,k')$ vanishes when either argument is $k_F$. Equation~\eqref{eq:gap} is then separated into
\begin{align}
 \chi(k)+C\int dk'\,k'^2\frac{W(k,k')\chi(k')}{E_\Delta(k')}&=\phi(k),\label{eq:shape}\\
 1+C V_F\int dk'\,k'^2\frac{\phi(k')\chi(k')}{E_\Delta(k')}&=0,\label{eq:amplitude}
\end{align}
where $E_\Delta=\sqrt{\xi^2+\Delta_F^2\chi^2}$ and $C=1/(8\pi^2)$.

For a trial value of $\Delta_F$, Eq.~\eqref{eq:shape} is solved for $\chi(k)$ as a linear equation, and $\Delta_F$ is then updated by solving Eq.~\eqref{eq:amplitude} with this $\chi(k)$. This procedure is iterated from $\chi(k)=1$ until both $\chi(k)$ and $\Delta_F$ converge. The two unknowns converge rapidly. For the gaps of $n$, $p$, $\Lambda$, and $\Xi^-$ listed in Table~\ref{tab:conv}, $\Delta_F$ agrees with its converged value within about 1\% after the first step and within $2\times10^{-6}$ after three steps, and the change of $\chi(k)$ per step decreases at a similar rate. The solution does not depend on the initial value. When the iteration is started from $\Delta_F=10^{-6}\MeV$ instead of $0.1\MeV$, the gaps of $n$, $p$, $\Lambda$, and $\Xi^-$ ($g_{\sigma^*\Xi}=9$--11) at all the densities of the three EOSs are reproduced within $2\times10^{-10}$ in relative value, and the $\Xi^-$ gap for $g_{\sigma^*\Xi}=4$ remains zero.


Near $V_F=0$, the normalization $\phi=V/V_F$ is ill-conditioned. In such a case, we take a reference point $k_r$ away from $k_F$ in the decomposition, so that the amplitude is $\Delta(k_r)$ and the gap at the Fermi surface is $\Delta(k_r)\chi(k_F)$. This prescription is necessary for the neutron gap with M22 near $k_{F,n}=1.35\fm^{-1}$, where the root is otherwise lost; the solution at the neighboring $k_{F,n}$ is employed there as the initial value.

The accuracy of a solution is measured by the residual of the discretized gap equation,
\begin{equation}
 R=\frac{\max_i|\Delta_i+C\sum_jw_j k_j^2V_{ij}\Delta_j/E_{\Delta,j}|}{\max_i|\Delta_i|},
 \label{eq:residual}
\end{equation}
where $w_j$ are the quadrature weights. We require $R<10^{-7}$ for finite gaps, in addition to the convergence of $\Delta_F$ and $\chi(k)$. Since $\Delta=0$ always satisfies the gap equation, this criterion cannot exclude an exponentially small gap.

The gap is continuous at the onset of KC. For $\Sigma_{Kn}=300$ MeV and $g_{\sigma^*\Xi}=9$, the $\Xi^-$ gap at the onset is $1.86\times10^{-4}\MeV$, and its relative change is less than $3.5\times10^{-6}$ when the density is shifted by $\pm10^{-7}\fm^{-3}$ with interpolated EOS quantities.

\subsection{Momentum mesh and cutoff}
The momentum integration is performed with the Gauss--Legendre quadrature. Since the integrand of Eq.~\eqref{eq:gap} has a sharp peak at $k_F$ when the gap is small, the mesh is refined toward $k_F$: the momentum range around $k_F$ is divided into segments whose widths decrease geometrically toward $k_F$, and the same number of points is assigned to each segment. All the results of this paper are obtained with about 400 mesh points and $k_{\max}=50\fm^{-1}$.

\begin{figure*}[tp]
\includegraphics[width=\textwidth]{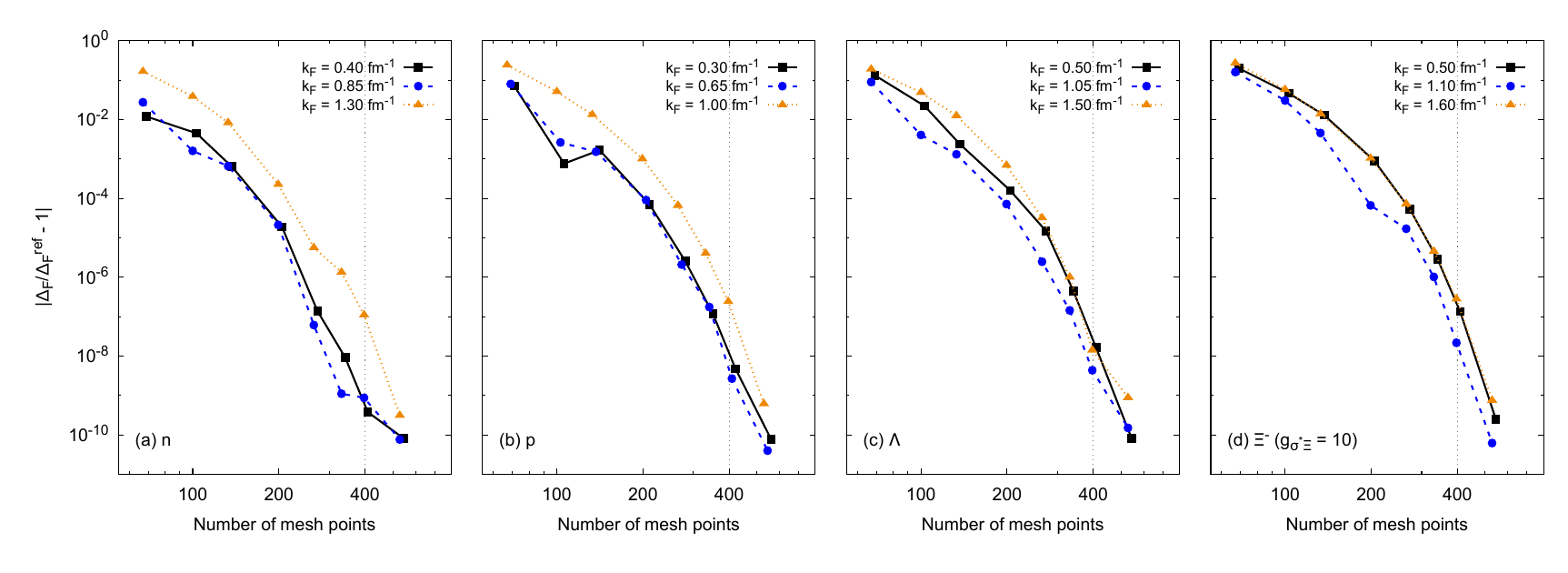}
\caption{Relative deviations of the gaps from those obtained with $N\simeq670$ as functions of the number of momentum mesh points $N$ for (a) neutrons, (b) protons, (c) $\Lambda$, and (d) $\Xi^-$ hyperons with $g_{\sigma^*\Xi}=10$, in hyperonic matter without KC. Black solid, blue dashed, and orange dotted curves correspond to the three values of $k_{F,b}$ given in each panel. The vertical dotted lines indicate $N\simeq400$, which is employed for the results of this paper.}
\label{fig:conv}
\end{figure*}

FIG.~\ref{fig:conv} shows the dependence of the gaps on the number of mesh points $N$ for the four baryons at three values of $k_{F}$, which are chosen on the low-density side, near the peak, and on the high-density side of each SF region. The deviation from the result with $N\simeq670$ decreases almost exponentially with $N$ and is less than $3\times10^{-7}$ at $N\simeq400$ in all the cases. Table~\ref{tab:conv} lists the gaps near the peaks. For the peak gaps with M22 and with $M^*=M$, and for the two peaks and the minimum of the $\Xi^-$ gap for $\Sigma_{Kn}=300$ MeV, the change is less than $3\times10^{-6}$ when $N$ is increased from about 400 to 530. The refinement toward $k_F$ is necessary for small gaps: with a trapezoidal mesh of 4096 points, the $\Xi^-$ gap for $g_{\sigma^*\Xi}=9$ at $k_{F,\Xi}=0.95\fm^{-1}$ is overestimated by a factor of 3.4.

\begin{table}[t]
\caption{Gaps in MeV at typical $k_{F,b}$ for different numbers of momentum mesh points $N$ at $k_{\max}=50\,\mathrm{fm}^{-1}$ (upper rows) and for different cutoffs $k_{\max}$ at $N\simeq400$ (lower rows). The gaps are calculated in hyperonic matter without KC, and that of $\Xi^-$ with $g_{\sigma^*\Xi}=10$.}
\label{tab:conv}
\begin{ruledtabular}
\begin{tabular}{lrrrr}
 & $n$ & $p$ & $\Lambda$ & $\Xi^-$\\
$k_{F,b}$ [$\mathrm{fm}^{-1}$] & 0.85 & 0.65 & 1.05 & 1.10\\
\hline
$N\simeq135$ & 2.072860 & 0.990458 & 1.493130 & 0.605625\\
$N\simeq270$ & 2.074236 & 0.988935 & 1.491151 & 0.608423\\
$N\simeq400$ & 2.074236 & 0.988937 & 1.491155 & 0.608413\\
$N\simeq670$ & 2.074236 & 0.988937 & 1.491155 & 0.608413\\
\hline
$k_{\max}=20\,\mathrm{fm}^{-1}$ & 2.069643 & 0.986774 & 1.473407 & 0.589908\\
$k_{\max}=50\,\mathrm{fm}^{-1}$ & 2.074236 & 0.988937 & 1.491155 & 0.608413\\
$k_{\max}=100\,\mathrm{fm}^{-1}$ & 2.074528 & 0.989068 & 1.492474 & 0.609833\\
\end{tabular}
\end{ruledtabular}
\end{table}

The dependence on the cutoff is weak above $50\fm^{-1}$ (Table~\ref{tab:conv}). When $k_{\max}$ is raised from 50 to $100\fm^{-1}$, the gaps change by less than 0.4\% in all the cases of FIG.~\ref{fig:conv}, while they decrease by up to 5\% for $k_{\max}=20\fm^{-1}$. Meson--baryon form factors, which are not included in the present interaction, would change the contribution from high momenta.

\section{Fits of the critical temperatures}
\label{app:fits}
\subsection{Neutrons, protons, and \texorpdfstring{$\Lambda$}{Lambda} hyperons}
For use in cooling calculations, we fit the critical temperatures as functions of $k\equiv k_{F,b}$. Two functions are examined. One is the function widely employed for nucleon gaps~\cite{2005NuPhA.763..212A,2015PhRvC..91a5806H},
\begin{equation}
 T_{c,b9}(k)=T_{0,9}\frac{(k-k_0)^2}{(k-k_0)^2+k_1}\,\frac{(k-k_2)^2}{(k-k_2)^2+k_3},
 \label{eq:hofit}
\end{equation}
and the other is that proposed recently by Nam and Sekizawa~\cite{NamSekizawa2026},
\begin{equation}
 T_{c,b9}(k)=T_{\max,9}\frac{P(k)}{P(k)+w^{-1}Q(k)},
 \label{eq:namfit}
\end{equation}
with
\begin{align*}
 P(k)&=(k-k_0)^2(k-k_2)^2,\\
 Q(k)&=(k-k_m)^2[1+\alpha(k-k_m)],
\end{align*}
where $T_{c,b9}=\Tcb{b}/(10^9\,\mathrm K)$. Both functions are defined for $k_0<k<k_2$ and vanish elsewhere. Equation~\eqref{eq:namfit} takes its peak value $T_{\max,9}$ at $k=k_m$, and its denominator is positive for $w>0$ and
\begin{equation}
 -\frac{1}{k_2-k_m}<\alpha<\frac{1}{k_m-k_0}.
 \label{eq:fitpositive}
\end{equation}
The parameters are determined by fitting $\ln T_{c,b}$ at the points with $T_{c,b}\geq10^8$~K. To test the fits, the gaps are also calculated at the midpoints of the fitted values of $k_{F,b}$.

\begin{table*}[hp]
\caption{Parameters of the fits of $T_{\mathrm{c},b}$ for neutrons, protons, and $\Lambda$ hyperons with the functions of Nam and Sekizawa [Eq.~\eqref{eq:namfit}] and of Ho et al. [Eq.~\eqref{eq:hofit}]. $T_{\max,9}$ and $T_{0,9}$ are in units of $10^9$~K, $k_0$, $k_2$, and $k_m$ in $\mathrm{fm}^{-1}$, $w$ in $\mathrm{fm}^{2}$, $k_1$ and $k_3$ in $\mathrm{fm}^{-2}$, and $\alpha$ in fm. The last column is the maximum relative error for $T_{\mathrm c}\geq10^8$~K.}
\label{tab:fitcoeff}
\begin{ruledtabular}
\begin{tabular}{lrrrrrrr}
Eq.~\eqref{eq:namfit} & $T_{\max,9}$ & $k_0$ & $k_2$ & $k_m$ & $w$ & $\alpha$ & Error (\%)\\
$n$ & 13.644 & 0.0724 & 1.5556 & 0.8679 & 0.8343 & 0.1584 & 4.4\\
$p$ & 6.541 & 0.0711 & 1.1810 & 0.6727 & 1.3826 & 0.0824 & 2.9\\
$\Lambda$ (no K, 300 MeV) & 9.862 & 0.1632 & 1.8219 & 1.0447 & 0.5647 & 0.0034 & 5.1\\
$\Lambda$ (400 MeV) & 10.041 & 0.1675 & 1.7124 & 1.0369 & 0.5847 & 0.1895 & 5.7\\
\hline
Eq.~\eqref{eq:hofit} & $T_{0,9}$ & $k_0$ & $k_1$ & $k_2$ & $k_3$ & & Error (\%)\\
$n$ & 151.691 & 0.0809 & 1.6501 & 1.5401 & 0.9506 & & 16.5\\
$p$ & 81.188 & 0.0816 & 1.1329 & 1.1651 & 0.4912 & & 12.6\\
$\Lambda$ (no K, 300 MeV) & 115.562 & 0.1871 & 2.1824 & 1.7990 & 1.2242 & & 20.8\\
$\Lambda$ (400 MeV) & 118.185 & 0.1873 & 2.3834 & 1.6880 & 0.8589 & & 25.2\\
\end{tabular}
\end{ruledtabular}
\end{table*}

\begin{table}[t]
\caption{Coefficients of the fit of $T_{\mathrm{c},\Xi}$ [Eqs.~\eqref{eq:namfit}, \eqref{eq:xitmax}, and \eqref{eq:xishape}], which is valid for $9.5\leq g_{\sigma^*\Xi}\leq11$ and $T_{\mathrm c}\geq10^8$~K in the three EOSs.}
\label{tab:xifits}
\begin{ruledtabular}
\begin{tabular}{lrrrrr}
$X$ & $X_0$ & $X_g$ & $X_m$ & $X_{gm}$ & $X_{gg}$\\
$k_0$ [fm$^{-1}$] & 0.2734 & -0.1360 & -0.2230 & -0.5352 & -0.0228\\
$k_2$ [fm$^{-1}$] & 2.0736 & 0.8175 & 2.2272 & 1.8973 & 0.0531\\
$k_m$ [fm$^{-1}$] & 1.2039 & 0.3870 & 1.2900 & 1.1026 & 0.0347\\
$\ln(w/\mathrm{fm}^{2})$ & -0.8567 & -0.7482 & -1.3896 & -2.3165 & 0.0385\\
$\alpha$ [fm] & -0.0550 & 0.2841 & -0.9360 & 0.6740 & 0.0026\\
\hline
 & $a_0$ & $a_1$ & $a_2$ & $a_3$ & \\
$\ln T_{\max,9}$ & 9.230 & 5.308 & -320.242 & 131.064 & \\
 & $g_c$ & $g_c'$ & & & \\
 & 7.7850 & 0.3084 & & & \\
\end{tabular}
\end{ruledtabular}
\end{table}

\begin{figure*}[tp]
\includegraphics[width=\textwidth]{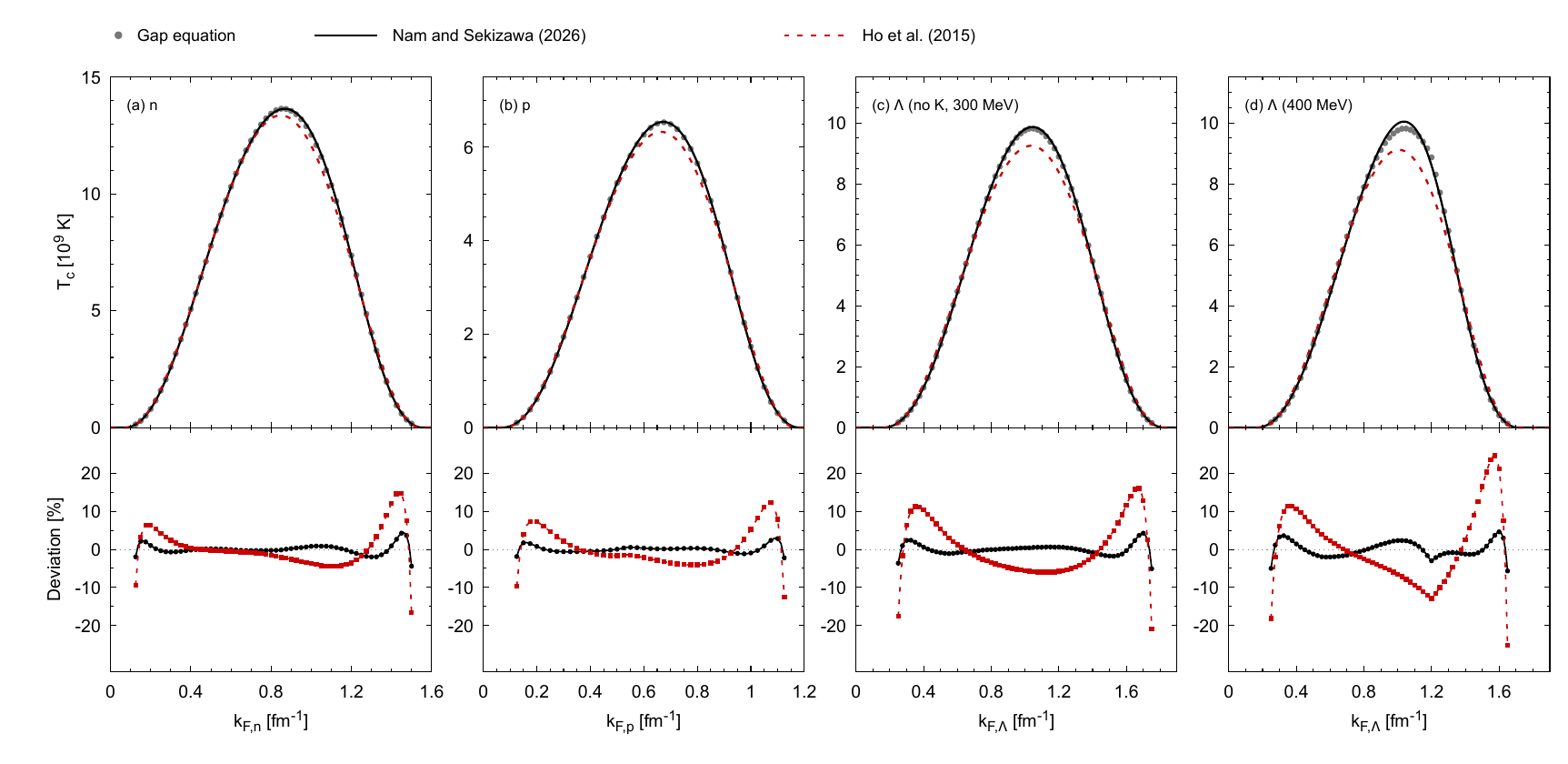}
\caption{Fits of the critical temperatures of (a) neutrons, (b) protons, and $\Lambda$ hyperons (c) without KC and for $\Sigma_{Kn}=300$ MeV and (d) for $\Sigma_{Kn}=400$ MeV. Upper panels: Critical temperature obtained from the gap equation (gray circles) and the fits with Eq.~\eqref{eq:namfit} (black solid curves) and Eq.~\eqref{eq:hofit} (red dashed curves). Lower panels: relative deviations of the two fits from the calculated values, including those at the midpoints.}
\label{fig:fits}
\end{figure*}

Table~\ref{tab:fitcoeff} lists the parameters and the maximum errors, and FIG.~\ref{fig:fits} compares the two fits with the calculated values. Equation~\eqref{eq:namfit} reproduces the calculated $T_{c,b}$ within 3--6\%. The errors of Eq.~\eqref{eq:hofit} amount to 13--25\% near the edges of the SF region, and the peak is underestimated by 2--8\%. We therefore recommend Eq.~\eqref{eq:namfit}. The neutron and proton fits are common to the three EOSs. The $\Lambda$ fit without KC is also valid for $\Sigma_{Kn}=300$ MeV, since the $\Lambda$ gap vanishes below the onset of KC in this case.

\subsection{\texorpdfstring{$\Xi^-$}{Xi-} hyperons}
The critical temperature of $\Xi^-$ depends on $g\equiv g_{\sigma^*\Xi}$. Unlike those of the other baryons, it cannot be expressed as a function of $k_{F,\Xi}$ alone, because $k_{F,\Xi}$ is not a monotonic function of $n_B$ for $\Sigma_{Kn}=300$ MeV and $M_\Xi^*$ at a given $k_{F,\Xi}$ depends on the EOS. Since the EOS profiles we use for solving the gap equation are only $k_{F,\Xi}$ and $M_\Xi^*$, we extend Eq.~\eqref{eq:namfit} with $k=k_{F,\Xi}$ by letting its parameters depend on $g$ and $m^*\equiv M_\Xi^*/M_\Xi$ as
\begin{equation}
 \ln T_{\max,9}=a_0+a_1\,\delta m^*+\frac{a_2+a_3\,\delta m^*}{g^2-(g_c+g_c'\,\delta m^*)^2},
 \label{eq:xitmax}
\end{equation}
\begin{equation}
 X=X_0+X_g\,\delta g+X_m\,\delta m^*+X_{gm}\,\delta g\,\delta m^*+X_{gg}\,\delta g^2,
 \label{eq:xishape}
\end{equation}
where $X$ stands for $k_0$, $k_2$, $k_m$, $\ln w$, and $\alpha$, with $\delta g=g-10$ and $\delta m^*=m^*-0.7$. The Eq.~\eqref{eq:xitmax} is motivated by the weak-coupling relation $\Delta\propto\exp[-1/(N|V|)]$, where $N$ is the density of states and the attraction $|V|$ is proportional to $g^2-g_c^2$.

\begin{figure*}[t]
\includegraphics[width=\textwidth]{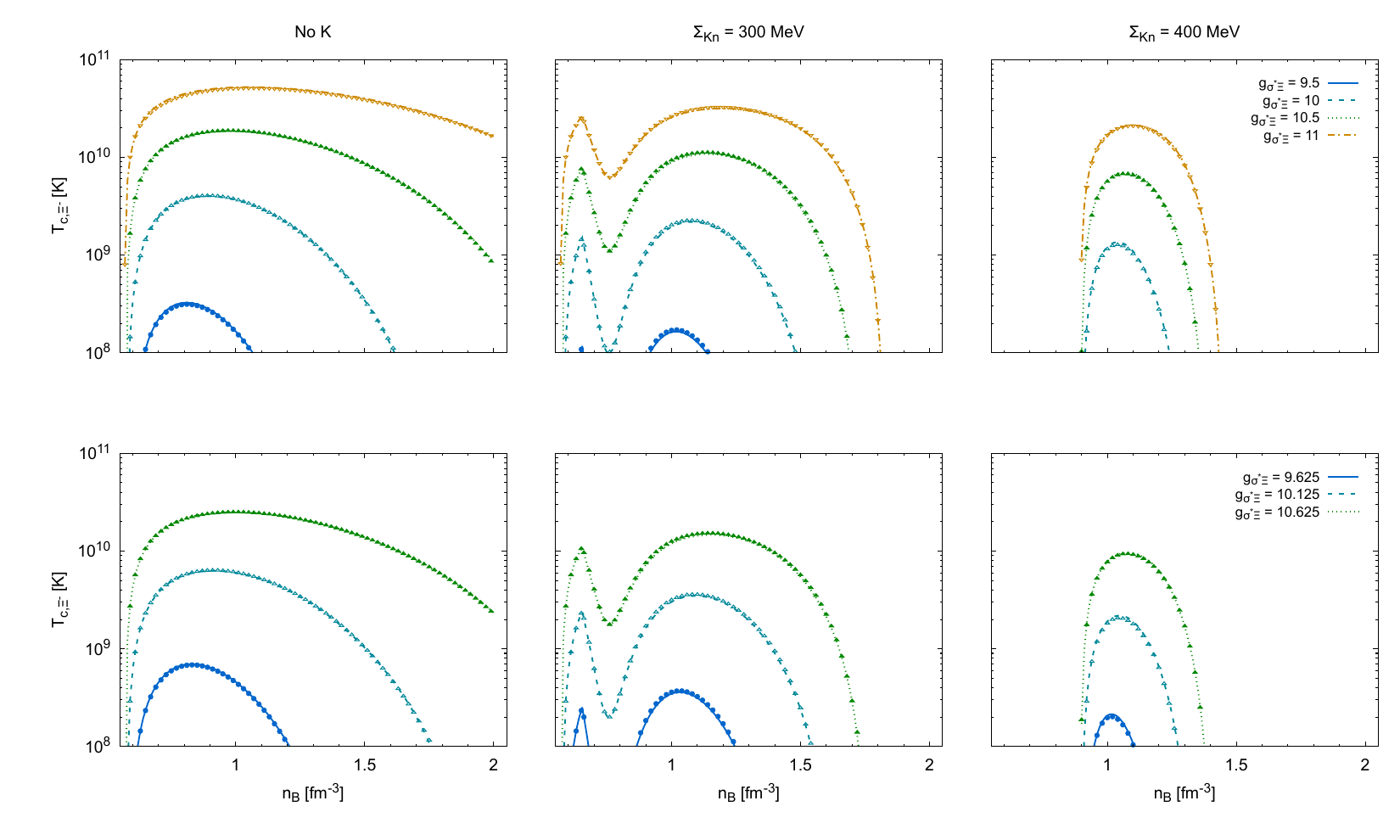}
\caption{Critical temperatures of $\Xi^-$ hyperons obtained from the gap equation (symbols) and from the fit of Eqs.~\eqref{eq:namfit}, \eqref{eq:xitmax}, and \eqref{eq:xishape} (curves) as functions of $n_B$ for no K (left), $\Sigma_{Kn}=300$ MeV (middle), and 400 MeV (right). Upper panels: $g_{\sigma^*\Xi}=9.5$, 10, 10.5, and 11, which are used in the fit. Lower panels: $g_{\sigma^*\Xi}=9.625$, 10.125, and 10.625, which are not used in the fit. Only the results with $\Tcb{\Xi^-}\geq10^8$~K are shown.}
\label{fig:xifits}
\end{figure*}

All coefficients in Table~\ref{tab:xifits} are determined by fitting $\ln\Tcb{\Xi^-}$ at the points with $\Tcb{\Xi^-}\geq10^8$~K for $g=9.5$, 9.75, \ldots, 11 in the three EOSs simultaneously. FIG.~\ref{fig:xifits} compares the fit with the calculated values. The median and maximum errors are 1.8\% and 17\%, respectively. For the intermediate couplings $g=9.625$, 9.875, \ldots, 10.875, which are not used in the fit, the errors are 1.7\% and 20\%. The errors exceed 10\% only just above the onset of $\Xi^-$ and at the high-density edge of the SF region. Where the calculated $\Tcb{\Xi^-}$ is below $10^8$~K, the fit does not exceed $1.1\times10^8$~K. In a cooling calculation, $\Tcb{\Xi^-}$ at each density is obtained by substituting $k_{F,\Xi}$ and $M_\Xi^*$ of the EOS into these equations. The two peaks for $\Sigma_{Kn}=300$ MeV are then reproduced through the density dependence of the two quantities (FIG.~\ref{fig:twopeak}). The fit should be used for $9.5\leq g\leq11$; for $g<9.5$, $\Tcb{\Xi^-}$ is below $3.2\times10^8$~K in all the EOSs.

\clearpage
\bibliographystyle{apsrev4-2}
\bibliography{ref}

\begin{thebibliography}{88}%
\makeatletter
\providecommand \@ifxundefined [1]{%
 \@ifx{#1\undefined}
}%
\providecommand \@ifnum [1]{%
 \ifnum #1\expandafter \@firstoftwo
 \else \expandafter \@secondoftwo
 \fi
}%
\providecommand \@ifx [1]{%
 \ifx #1\expandafter \@firstoftwo
 \else \expandafter \@secondoftwo
 \fi
}%
\providecommand \natexlab [1]{#1}%
\providecommand \enquote  [1]{``#1''}%
\providecommand \bibnamefont  [1]{#1}%
\providecommand \bibfnamefont [1]{#1}%
\providecommand \citenamefont [1]{#1}%
\providecommand \href@noop [0]{\@secondoftwo}%
\providecommand \href [0]{\begingroup \@sanitize@url \@href}%
\providecommand \@href[1]{\@@startlink{#1}\@@href}%
\providecommand \@@href[1]{\endgroup#1\@@endlink}%
\providecommand \@sanitize@url [0]{\catcode `\\12\catcode `\$12\catcode
  `\&12\catcode `\#12\catcode `\^12\catcode `\_12\catcode `\%12\relax}%
\providecommand \@@startlink[1]{}%
\providecommand \@@endlink[0]{}%
\providecommand \url  [0]{\begingroup\@sanitize@url \@url }%
\providecommand \@url [1]{\endgroup\@href {#1}{\urlprefix }}%
\providecommand \urlprefix  [0]{URL }%
\providecommand \Eprint [0]{\href }%
\providecommand \doibase [0]{https://doi.org/}%
\providecommand \selectlanguage [0]{\@gobble}%
\providecommand \bibinfo  [0]{\@secondoftwo}%
\providecommand \bibfield  [0]{\@secondoftwo}%
\providecommand \translation [1]{[#1]}%
\providecommand \BibitemOpen [0]{}%
\providecommand \bibitemStop [0]{}%
\providecommand \bibitemNoStop [0]{.\EOS\space}%
\providecommand \EOS [0]{\spacefactor3000\relax}%
\providecommand \BibitemShut  [1]{\csname bibitem#1\endcsname}%
\let\auto@bib@innerbib\@empty
\bibitem [{\citenamefont {{Demorest}}\ \emph {et~al.}(2010)\citenamefont
  {{Demorest}}, \citenamefont {{Pennucci}}, \citenamefont {{Ransom}},
  \citenamefont {{Roberts}},\ and\ \citenamefont
  {{Hessels}}}]{2010Natur.467.1081D}%
  \BibitemOpen
  \bibfield  {author} {\bibinfo {author} {\bibfnamefont {P.~B.}\ \bibnamefont
  {{Demorest}}}, \bibinfo {author} {\bibfnamefont {T.}~\bibnamefont
  {{Pennucci}}}, \bibinfo {author} {\bibfnamefont {S.~M.}\ \bibnamefont
  {{Ransom}}}, \bibinfo {author} {\bibfnamefont {M.~S.~E.}\ \bibnamefont
  {{Roberts}}},\ and\ \bibinfo {author} {\bibfnamefont {J.~W.~T.}\ \bibnamefont
  {{Hessels}}},\ }\href {https://doi.org/10.1038/nature09466} {\bibfield
  {journal} {\bibinfo  {journal} {\nat}\ }\textbf {\bibinfo {volume} {467}},\
  \bibinfo {pages} {1081} (\bibinfo {year} {2010})},\ \Eprint
  {https://arxiv.org/abs/1010.5788} {arXiv:1010.5788 [astro-ph.HE]}
  \BibitemShut {NoStop}%
\bibitem [{\citenamefont {{Antoniadis}}\ \emph {et~al.}(2013)\citenamefont
  {{Antoniadis}}, \citenamefont {{Freire}}, \citenamefont {{Wex}},
  \citenamefont {{Tauris}},\ and\ \citenamefont {{Lynch {\it et
  al.}}}}]{Antoniadis2013}%
  \BibitemOpen
  \bibfield  {author} {\bibinfo {author} {\bibfnamefont {J.}~\bibnamefont
  {{Antoniadis}}}, \bibinfo {author} {\bibfnamefont {P.~C.~C.}\ \bibnamefont
  {{Freire}}}, \bibinfo {author} {\bibfnamefont {N.}~\bibnamefont {{Wex}}},
  \bibinfo {author} {\bibfnamefont {T.~M.}\ \bibnamefont {{Tauris}}},\ and\
  \bibinfo {author} {\bibfnamefont {R.~S.}\ \bibnamefont {{Lynch {\it et
  al.}}}},\ }\href {https://doi.org/10.1126/science.1233232} {\bibfield
  {journal} {\bibinfo  {journal} {Science}\ }\textbf {\bibinfo {volume}
  {340}},\ \bibinfo {pages} {448} (\bibinfo {year} {2013})},\ \Eprint
  {https://arxiv.org/abs/1304.6875} {arXiv:1304.6875 [astro-ph.HE]}
  \BibitemShut {NoStop}%
\bibitem [{\citenamefont {{Abbott}}\ \emph {et~al.}(2018)\citenamefont
  {{Abbott}}, \citenamefont {{Abbott}}, \citenamefont {{Abbott}}, \citenamefont
  {{Acernese}}, \citenamefont {{Ackley}},\ and\ \citenamefont {{Virgo
  Collaboration}}}]{Abbott2018}%
  \BibitemOpen
  \bibfield  {author} {\bibinfo {author} {\bibfnamefont {B.~P.}\ \bibnamefont
  {{Abbott}}}, \bibinfo {author} {\bibfnamefont {R.}~\bibnamefont {{Abbott}}},
  \bibinfo {author} {\bibfnamefont {T.~D.}\ \bibnamefont {{Abbott}}}, \bibinfo
  {author} {\bibfnamefont {F.}~\bibnamefont {{Acernese}}}, \bibinfo {author}
  {\bibfnamefont {L.}~\bibnamefont {{Ackley}}, \bibfnamefont {K.~{\it et
  al.}}},\ and\ \bibinfo {author} {\bibnamefont {{Virgo Collaboration}}},\
  }\href {https://doi.org/10.1103/PhysRevLett.121.161101} {\bibfield  {journal}
  {\bibinfo  {journal} {\prl}\ }\textbf {\bibinfo {volume} {121}},\ \bibinfo
  {eid} {161101} (\bibinfo {year} {2018})},\ \Eprint
  {https://arxiv.org/abs/1805.11581} {arXiv:1805.11581 [gr-qc]} \BibitemShut
  {NoStop}%
\bibitem [{\citenamefont {{Tamagaki}}(1970)}]{1970PThPh..44..905T}%
  \BibitemOpen
  \bibfield  {author} {\bibinfo {author} {\bibfnamefont {R.}~\bibnamefont
  {{Tamagaki}}},\ }\href {https://doi.org/10.1143/PTP.44.905} {\bibfield
  {journal} {\bibinfo  {journal} {\ptp}\ }\textbf {\bibinfo {volume} {44}},\
  \bibinfo {pages} {905} (\bibinfo {year} {1970})}\BibitemShut {NoStop}%
\bibitem [{\citenamefont {{Takatsuka}}(1972)}]{Takatsuka1972}%
  \BibitemOpen
  \bibfield  {author} {\bibinfo {author} {\bibfnamefont {T.}~\bibnamefont
  {{Takatsuka}}},\ }\href {https://doi.org/10.1143/PTP.48.1517} {\bibfield
  {journal} {\bibinfo  {journal} {\ptp}\ }\textbf {\bibinfo {volume} {48}},\
  \bibinfo {pages} {1517} (\bibinfo {year} {1972})}\BibitemShut {NoStop}%
\bibitem [{\citenamefont {{Takatsuka}}\ and\ \citenamefont
  {{Tamagaki}}(2004)}]{2004PThPh.112...37T}%
  \BibitemOpen
  \bibfield  {author} {\bibinfo {author} {\bibfnamefont {T.}~\bibnamefont
  {{Takatsuka}}}\ and\ \bibinfo {author} {\bibfnamefont {R.}~\bibnamefont
  {{Tamagaki}}},\ }\href {https://doi.org/10.1143/PTP.112.37} {\bibfield
  {journal} {\bibinfo  {journal} {\ptp}\ }\textbf {\bibinfo {volume} {112}},\
  \bibinfo {pages} {37} (\bibinfo {year} {2004})},\ \Eprint
  {https://arxiv.org/abs/nucl-th/0402011} {arXiv:nucl-th/0402011 [nucl-th]}
  \BibitemShut {NoStop}%
\bibitem [{\citenamefont {{Takatsuka}}\ \emph {et~al.}(2006)\citenamefont
  {{Takatsuka}}, \citenamefont {{Nishizaki}}, \citenamefont {{Yamamoto}},\ and\
  \citenamefont {{Tamagaki}}}]{2006PThPh.115..355T}%
  \BibitemOpen
  \bibfield  {author} {\bibinfo {author} {\bibfnamefont {T.}~\bibnamefont
  {{Takatsuka}}}, \bibinfo {author} {\bibfnamefont {S.}~\bibnamefont
  {{Nishizaki}}}, \bibinfo {author} {\bibfnamefont {Y.}~\bibnamefont
  {{Yamamoto}}},\ and\ \bibinfo {author} {\bibfnamefont {R.}~\bibnamefont
  {{Tamagaki}}},\ }\href {https://doi.org/10.1143/PTP.115.355} {\bibfield
  {journal} {\bibinfo  {journal} {\ptp}\ }\textbf {\bibinfo {volume} {115}},\
  \bibinfo {pages} {355} (\bibinfo {year} {2006})},\ \Eprint
  {https://arxiv.org/abs/nucl-th/0601043} {arXiv:nucl-th/0601043 [nucl-th]}
  \BibitemShut {NoStop}%
\bibitem [{\citenamefont {Lombardo}\ and\ \citenamefont
  {Schulze}(2001)}]{Lombardo2001}%
  \BibitemOpen
  \bibfield  {author} {\bibinfo {author} {\bibfnamefont {U.}~\bibnamefont
  {Lombardo}}\ and\ \bibinfo {author} {\bibfnamefont {H.-J.}\ \bibnamefont
  {Schulze}},\ }in\ \href {https://doi.org/10.1007/3-540-44578-1_2} {\emph
  {\bibinfo {booktitle} {Physics of Neutron Star Interiors}}},\ \bibinfo
  {series} {Lecture Notes in Physics}, Vol.\ \bibinfo {volume} {578},\ \bibinfo
  {editor} {edited by\ \bibinfo {editor} {\bibfnamefont {D.}~\bibnamefont
  {Blaschke}}, \bibinfo {editor} {\bibfnamefont {N.~K.}\ \bibnamefont
  {Glendenning}},\ and\ \bibinfo {editor} {\bibfnamefont {A.}~\bibnamefont
  {Sedrakian}}}\ (\bibinfo  {publisher} {Springer},\ \bibinfo {address}
  {Berlin, Heidelberg},\ \bibinfo {year} {2001})\ pp.\ \bibinfo {pages}
  {30--53},\ \Eprint {https://arxiv.org/abs/astro-ph/0012209}
  {arXiv:astro-ph/0012209} \BibitemShut {NoStop}%
\bibitem [{\citenamefont {Sedrakian}\ and\ \citenamefont
  {Clark}(2019)}]{Sedrakian2019}%
  \BibitemOpen
  \bibfield  {author} {\bibinfo {author} {\bibfnamefont {A.}~\bibnamefont
  {Sedrakian}}\ and\ \bibinfo {author} {\bibfnamefont {J.~W.}\ \bibnamefont
  {Clark}},\ }\href {https://doi.org/10.1140/epja/i2019-12863-6} {\bibfield
  {journal} {\bibinfo  {journal} {Eur. Phys. J. A}\ }\textbf {\bibinfo {volume}
  {55}},\ \bibinfo {pages} {167} (\bibinfo {year} {2019})},\ \Eprint
  {https://arxiv.org/abs/1802.00017} {arXiv:1802.00017 [nucl-th]} \BibitemShut
  {NoStop}%
\bibitem [{\citenamefont {Link}\ and\ \citenamefont
  {Sedrakian}(2026)}]{Link2026}%
  \BibitemOpen
  \bibfield  {author} {\bibinfo {author} {\bibfnamefont {B.}~\bibnamefont
  {Link}}\ and\ \bibinfo {author} {\bibfnamefont {A.}~\bibnamefont
  {Sedrakian}},\ }\href {https://arxiv.org/abs/2609.01022} {\bibinfo {title}
  {Superfluidity and vortex dynamics in neutron stars}} (\bibinfo {year}
  {2026}),\ \bibinfo {note} {invited review for Encyclopedia of Nuclear
  Physics},\ \Eprint {https://arxiv.org/abs/2609.01022} {arXiv:2609.01022
  [nucl-th]} \BibitemShut {NoStop}%
\bibitem [{\citenamefont {{Page}}\ \emph {et~al.}(2004)\citenamefont {{Page}},
  \citenamefont {{Lattimer}}, \citenamefont {{Prakash}},\ and\ \citenamefont
  {{Steiner}}}]{Page2004}%
  \BibitemOpen
  \bibfield  {author} {\bibinfo {author} {\bibfnamefont {D.}~\bibnamefont
  {{Page}}}, \bibinfo {author} {\bibfnamefont {J.~M.}\ \bibnamefont
  {{Lattimer}}}, \bibinfo {author} {\bibfnamefont {M.}~\bibnamefont
  {{Prakash}}},\ and\ \bibinfo {author} {\bibfnamefont {A.~W.}\ \bibnamefont
  {{Steiner}}},\ }\href {https://doi.org/10.1086/424844} {\bibfield  {journal}
  {\bibinfo  {journal} {\apjs}\ }\textbf {\bibinfo {volume} {155}},\ \bibinfo
  {pages} {623} (\bibinfo {year} {2004})},\ \Eprint
  {https://arxiv.org/abs/astro-ph/0403657} {arXiv:astro-ph/0403657 [astro-ph]}
  \BibitemShut {NoStop}%
\bibitem [{\citenamefont {{Yakovlev}}\ and\ \citenamefont
  {{Pethick}}(2004)}]{2004ARA&A..42..169Y}%
  \BibitemOpen
  \bibfield  {author} {\bibinfo {author} {\bibfnamefont {D.~G.}\ \bibnamefont
  {{Yakovlev}}}\ and\ \bibinfo {author} {\bibfnamefont {C.~J.}\ \bibnamefont
  {{Pethick}}},\ }\href
  {https://doi.org/10.1146/annurev.astro.42.053102.134013} {\bibfield
  {journal} {\bibinfo  {journal} {\araa}\ }\textbf {\bibinfo {volume} {42}},\
  \bibinfo {pages} {169} (\bibinfo {year} {2004})},\ \Eprint
  {https://arxiv.org/abs/astro-ph/0402143} {arXiv:astro-ph/0402143 [astro-ph]}
  \BibitemShut {NoStop}%
\bibitem [{\citenamefont {{Marino}}\ \emph {et~al.}(2024)\citenamefont
  {{Marino}}, \citenamefont {{Dehman}}, \citenamefont {{Kovlakas}},
  \citenamefont {{Rea}}, \citenamefont {{Pons}},\ and\ \citenamefont
  {{Vigan{\`o}}}}]{2024NatAs...8.1020M}%
  \BibitemOpen
  \bibfield  {author} {\bibinfo {author} {\bibfnamefont {A.}~\bibnamefont
  {{Marino}}}, \bibinfo {author} {\bibfnamefont {C.}~\bibnamefont {{Dehman}}},
  \bibinfo {author} {\bibfnamefont {K.}~\bibnamefont {{Kovlakas}}}, \bibinfo
  {author} {\bibfnamefont {N.}~\bibnamefont {{Rea}}}, \bibinfo {author}
  {\bibfnamefont {J.~A.}\ \bibnamefont {{Pons}}},\ and\ \bibinfo {author}
  {\bibfnamefont {D.}~\bibnamefont {{Vigan{\`o}}}},\ }\href
  {https://doi.org/10.1038/s41550-024-02291-y} {\bibfield  {journal} {\bibinfo
  {journal} {Nature Astronomy}\ }\textbf {\bibinfo {volume} {8}},\ \bibinfo
  {pages} {1020} (\bibinfo {year} {2024})},\ \Eprint
  {https://arxiv.org/abs/2404.05371} {arXiv:2404.05371 [astro-ph.HE]}
  \BibitemShut {NoStop}%
\bibitem [{\citenamefont {{Kaplan}}\ and\ \citenamefont
  {{Nelson}}(1986)}]{1986PhLB..175...57K}%
  \BibitemOpen
  \bibfield  {author} {\bibinfo {author} {\bibfnamefont {D.~B.}\ \bibnamefont
  {{Kaplan}}}\ and\ \bibinfo {author} {\bibfnamefont {A.~E.}\ \bibnamefont
  {{Nelson}}},\ }\href {https://doi.org/10.1016/0370-2693(86)90331-X}
  {\bibfield  {journal} {\bibinfo  {journal} {Physics Letters B}\ }\textbf
  {\bibinfo {volume} {175}},\ \bibinfo {pages} {57} (\bibinfo {year}
  {1986})}\BibitemShut {NoStop}%
\bibitem [{\citenamefont {{T.~Muto}}\ \emph {et~al.}(1993)\citenamefont
  {{T.~Muto}}, \citenamefont {{R.~Tamagaki}},\ and\ \citenamefont
  {Tatsumi}}]{mtt1993}%
  \BibitemOpen
  \bibfield  {author} {\bibinfo {author} {\bibnamefont {{T.~Muto}}}, \bibinfo
  {author} {\bibnamefont {{R.~Tamagaki}}},\ and\ \bibinfo {author}
  {\bibfnamefont {T.}~\bibnamefont {Tatsumi}},\ }\href
  {https://doi.org/10.1143/PTP.112.159} {\bibfield  {journal} {\bibinfo
  {journal} {Prog.~Theor.~Phys.~{\it Supplement}}\ }\textbf {\bibinfo {volume}
  {112}},\ \bibinfo {pages} {159} (\bibinfo {year} {1993})}\BibitemShut
  {NoStop}%
\bibitem [{\citenamefont {Muto}\ \emph {et~al.}(1993)\citenamefont {Muto},
  \citenamefont {Takatsuka}, \citenamefont {Tamagaki},\ and\ \citenamefont
  {Tatsumi}}]{mttt1993}%
  \BibitemOpen
  \bibfield  {author} {\bibinfo {author} {\bibfnamefont {T.}~\bibnamefont
  {Muto}}, \bibinfo {author} {\bibfnamefont {T.}~\bibnamefont {Takatsuka}},
  \bibinfo {author} {\bibfnamefont {R.}~\bibnamefont {Tamagaki}},\ and\
  \bibinfo {author} {\bibfnamefont {T.}~\bibnamefont {Tatsumi}},\ }\href
  {https://doi.org/10.1143/PTP.112.221} {\bibfield  {journal} {\bibinfo
  {journal} {Prog.~Theor.~Phys. {\it Supplement}}\ }\textbf {\bibinfo {volume}
  {112}},\ \bibinfo {pages} {221} (\bibinfo {year} {1993})}\BibitemShut
  {NoStop}%
\bibitem [{\citenamefont {Lee}(1996)}]{chlee1996}%
  \BibitemOpen
  \bibfield  {author} {\bibinfo {author} {\bibfnamefont {C.~H.}\ \bibnamefont
  {Lee}},\ }\href {https://doi.org/10.1016/0370-1573(96)00005-1} {\bibfield
  {journal} {\bibinfo  {journal} {Phys.~Rep.}\ }\textbf {\bibinfo {volume}
  {275}},\ \bibinfo {pages} {255} (\bibinfo {year} {1996})}\BibitemShut
  {NoStop}%
\bibitem [{\citenamefont {Prakash}\ \emph {et~al.}(1997)\citenamefont
  {Prakash}, \citenamefont {Bombaci}, \citenamefont {Prakash}, \citenamefont
  {Ellis}, \citenamefont {Lattimer},\ and\ \citenamefont
  {Knorren}}]{Prakash1997}%
  \BibitemOpen
  \bibfield  {author} {\bibinfo {author} {\bibfnamefont {M.}~\bibnamefont
  {Prakash}}, \bibinfo {author} {\bibfnamefont {I.}~\bibnamefont {Bombaci}},
  \bibinfo {author} {\bibfnamefont {M.}~\bibnamefont {Prakash}}, \bibinfo
  {author} {\bibfnamefont {P.}~\bibnamefont {Ellis}}, \bibinfo {author}
  {\bibfnamefont {J.}~\bibnamefont {Lattimer}},\ and\ \bibinfo {author}
  {\bibfnamefont {R.}~\bibnamefont {Knorren}},\ }\href
  {https://doi.org/10.1016/S0370-1573%2896%2900023-3} {\bibfield  {journal}
  {\bibinfo  {journal} {Phys.Rep.}\ }\textbf {\bibinfo {volume} {280}},\
  \bibinfo {pages} {1} (\bibinfo {year} {1997})}\BibitemShut {NoStop}%
\bibitem [{\citenamefont {Glendenning}()}]{Glendenning2000}%
  \BibitemOpen
  \bibfield  {author} {\bibinfo {author} {\bibfnamefont {N.~K.}\ \bibnamefont
  {Glendenning}},\ }\href@noop {} {\bibinfo  {journal} {{\it Compact Stars},
  2nd ed. (Springer New York, 2000)}\ }\BibitemShut {NoStop}%
\bibitem [{\citenamefont {Mishra}\ \emph {et~al.}(2010)\citenamefont {Mishra},
  \citenamefont {Kumar}, \citenamefont {Sanyal}, \citenamefont {Dexheimer},\
  and\ \citenamefont {Schramm}}]{Mishra2010}%
  \BibitemOpen
\bibfield  {journal} {  }\bibfield  {author} {\bibinfo {author} {\bibfnamefont
  {A.}~\bibnamefont {Mishra}}, \bibinfo {author} {\bibfnamefont
  {A.}~\bibnamefont {Kumar}}, \bibinfo {author} {\bibfnamefont
  {S.}~\bibnamefont {Sanyal}}, \bibinfo {author} {\bibfnamefont
  {V.}~\bibnamefont {Dexheimer}},\ and\ \bibinfo {author} {\bibfnamefont
  {S.}~\bibnamefont {Schramm}},\ }\href
  {https://doi.org/10.1140/epja/i2010-10986-x} {\bibfield  {journal} {\bibinfo
  {journal} {Eur. Phys. J. A}\ }\textbf {\bibinfo {volume} {45}},\ \bibinfo
  {pages} {169} (\bibinfo {year} {2010})}\BibitemShut {NoStop}%
\bibitem [{\citenamefont {Tolos}\ and\ \citenamefont
  {Fabbietti}(2020)}]{Tolos2020}%
  \BibitemOpen
  \bibfield  {author} {\bibinfo {author} {\bibfnamefont {L.}~\bibnamefont
  {Tolos}}\ and\ \bibinfo {author} {\bibfnamefont {L.}~\bibnamefont
  {Fabbietti}},\ }\href {https://doi.org/10.1016/j.ppnp.2020.103770} {\bibfield
   {journal} {\bibinfo  {journal} {Prog.Part.Nucl.Phys.}\ }\textbf {\bibinfo
  {volume} {112}},\ \bibinfo {pages} {103770} (\bibinfo {year}
  {2020})}\BibitemShut {NoStop}%
\bibitem [{\citenamefont {Thapa}\ and\ \citenamefont
  {Sinha}(2020)}]{Thapa2020}%
  \BibitemOpen
  \bibfield  {author} {\bibinfo {author} {\bibfnamefont {V.}~\bibnamefont
  {Thapa}}\ and\ \bibinfo {author} {\bibfnamefont {M.}~\bibnamefont {Sinha}},\
  }\href {https://doi.org/10.1103/PhysRevD.102.123007} {\bibfield  {journal}
  {\bibinfo  {journal} {Phys.Rev.D}\ }\textbf {\bibinfo {volume} {102}},\
  \bibinfo {pages} {123007} (\bibinfo {year} {2020})}\BibitemShut {NoStop}%
\bibitem [{\citenamefont {Malik}\ \emph {et~al.}(2021)\citenamefont {Malik},
  \citenamefont {Banik},\ and\ \citenamefont {Bandyopadhyay}}]{Malik2021}%
  \BibitemOpen
  \bibfield  {author} {\bibinfo {author} {\bibfnamefont {T.}~\bibnamefont
  {Malik}}, \bibinfo {author} {\bibfnamefont {S.}~\bibnamefont {Banik}},\ and\
  \bibinfo {author} {\bibfnamefont {D.}~\bibnamefont {Bandyopadhyay}},\ }\href
  {https://doi.org/10.3847/1538-4357/abe860} {\bibfield  {journal} {\bibinfo
  {journal} {Astrophys. J.}\ }\textbf {\bibinfo {volume} {910}},\ \bibinfo
  {pages} {96} (\bibinfo {year} {2021})}\BibitemShut {NoStop}%
\bibitem [{\citenamefont {{Muto}}\ \emph {et~al.}(2021)\citenamefont {{Muto}},
  \citenamefont {{Maruyama}},\ and\ \citenamefont
  {{Tatsumi}}}]{2021PhLB..82036587M}%
  \BibitemOpen
  \bibfield  {author} {\bibinfo {author} {\bibfnamefont {T.}~\bibnamefont
  {{Muto}}}, \bibinfo {author} {\bibfnamefont {T.}~\bibnamefont {{Maruyama}}},\
  and\ \bibinfo {author} {\bibfnamefont {T.}~\bibnamefont {{Tatsumi}}},\ }\href
  {https://doi.org/10.1016/j.physletb.2021.136587} {\bibfield  {journal}
  {\bibinfo  {journal} {Phys. Lett. B}\ }\textbf {\bibinfo {volume} {820}},\
  \bibinfo {eid} {136587} (\bibinfo {year} {2021})},\ \Eprint
  {https://arxiv.org/abs/2106.03449} {arXiv:2106.03449 [nucl-th]} \BibitemShut
  {NoStop}%
\bibitem [{\citenamefont {{Muto}}(2025)}]{2025PhRvC.111d5802M}%
  \BibitemOpen
  \bibfield  {author} {\bibinfo {author} {\bibfnamefont {T.}~\bibnamefont
  {{Muto}}},\ }\href {https://doi.org/10.1103/PhysRevC.111.045802} {\bibfield
  {journal} {\bibinfo  {journal} {\prc}\ }\textbf {\bibinfo {volume} {111}},\
  \bibinfo {eid} {045802} (\bibinfo {year} {2025})},\ \Eprint
  {https://arxiv.org/abs/2411.09967} {arXiv:2411.09967 [nucl-th]} \BibitemShut
  {NoStop}%
\bibitem [{\citenamefont {{Bhat}}\ \emph {et~al.}(2026)\citenamefont {{Bhat}},
  \citenamefont {{Dohi}}, \citenamefont {{Muto}},\ and\ \citenamefont
  {{Noda}}}]{2026PhRvC.114d5805B}%
  \BibitemOpen
  \bibfield  {author} {\bibinfo {author} {\bibfnamefont {B.}~\bibnamefont
  {{Bhat}}}, \bibinfo {author} {\bibfnamefont {A.}~\bibnamefont {{Dohi}}},
  \bibinfo {author} {\bibfnamefont {T.}~\bibnamefont {{Muto}}},\ and\ \bibinfo
  {author} {\bibfnamefont {T.}~\bibnamefont {{Noda}}},\ }\href
  {https://doi.org/10.1103/hvzk-g929} {\bibfield  {journal} {\bibinfo
  {journal} {\prc}\ }\textbf {\bibinfo {volume} {114}},\ \bibinfo {eid}
  {045805} (\bibinfo {year} {2026})},\ \Eprint
  {https://arxiv.org/abs/2605.09723} {arXiv:2605.09723 [astro-ph.HE]}
  \BibitemShut {NoStop}%
\bibitem [{\citenamefont {Zhou}\ \emph {et~al.}(2004)\citenamefont {Zhou},
  \citenamefont {Schulze}, \citenamefont {Zhao}, \citenamefont {Pan},\ and\
  \citenamefont {Draayer}}]{Zhou2004}%
  \BibitemOpen
  \bibfield  {author} {\bibinfo {author} {\bibfnamefont {X.-R.}\ \bibnamefont
  {Zhou}}, \bibinfo {author} {\bibfnamefont {H.-J.}\ \bibnamefont {Schulze}},
  \bibinfo {author} {\bibfnamefont {E.-G.}\ \bibnamefont {Zhao}}, \bibinfo
  {author} {\bibfnamefont {F.}~\bibnamefont {Pan}},\ and\ \bibinfo {author}
  {\bibfnamefont {J.~P.}\ \bibnamefont {Draayer}},\ }\href
  {https://doi.org/10.1103/PhysRevC.70.048802} {\bibfield  {journal} {\bibinfo
  {journal} {Phys. Rev. C}\ }\textbf {\bibinfo {volume} {70}},\ \bibinfo
  {pages} {048802} (\bibinfo {year} {2004})}\BibitemShut {NoStop}%
\bibitem [{\citenamefont {{Matsuzaki}}\ and\ \citenamefont
  {{Tanigawa}}(2001)}]{2001NuPhA.683..406M}%
  \BibitemOpen
  \bibfield  {author} {\bibinfo {author} {\bibfnamefont {M.}~\bibnamefont
  {{Matsuzaki}}}\ and\ \bibinfo {author} {\bibfnamefont {T.}~\bibnamefont
  {{Tanigawa}}},\ }\href {https://doi.org/10.1016/S0375-9474(00)00466-8}
  {\bibfield  {journal} {\bibinfo  {journal} {\nphysa}\ }\textbf {\bibinfo
  {volume} {683}},\ \bibinfo {pages} {406} (\bibinfo {year} {2001})},\ \Eprint
  {https://arxiv.org/abs/nucl-th/9911042} {arXiv:nucl-th/9911042 [nucl-th]}
  \BibitemShut {NoStop}%
\bibitem [{\citenamefont {Tanigawa}\ \emph {et~al.}(2003)\citenamefont
  {Tanigawa}, \citenamefont {Matsuzaki},\ and\ \citenamefont
  {Chiba}}]{Tanigawa2003}%
  \BibitemOpen
  \bibfield  {author} {\bibinfo {author} {\bibfnamefont {T.}~\bibnamefont
  {Tanigawa}}, \bibinfo {author} {\bibfnamefont {M.}~\bibnamefont
  {Matsuzaki}},\ and\ \bibinfo {author} {\bibfnamefont {S.}~\bibnamefont
  {Chiba}},\ }\href {https://doi.org/10.1103/PhysRevC.68.015801} {\bibfield
  {journal} {\bibinfo  {journal} {Phys. Rev. C}\ }\textbf {\bibinfo {volume}
  {68}},\ \bibinfo {pages} {015801} (\bibinfo {year} {2003})}\BibitemShut
  {NoStop}%
\bibitem [{\citenamefont {{Tanigawa}}\ \emph {et~al.}(2004)\citenamefont
  {{Tanigawa}}, \citenamefont {{Matsuzaki}},\ and\ \citenamefont
  {{Chiba}}}]{2004PhRvC..70f5801T}%
  \BibitemOpen
  \bibfield  {author} {\bibinfo {author} {\bibfnamefont {T.}~\bibnamefont
  {{Tanigawa}}}, \bibinfo {author} {\bibfnamefont {M.}~\bibnamefont
  {{Matsuzaki}}},\ and\ \bibinfo {author} {\bibfnamefont {S.}~\bibnamefont
  {{Chiba}}},\ }\href {https://doi.org/10.1103/PhysRevC.70.065801} {\bibfield
  {journal} {\bibinfo  {journal} {\prc}\ }\textbf {\bibinfo {volume} {70}},\
  \bibinfo {eid} {065801} (\bibinfo {year} {2004})},\ \Eprint
  {https://arxiv.org/abs/nucl-th/0412011} {arXiv:nucl-th/0412011 [nucl-th]}
  \BibitemShut {NoStop}%
\bibitem [{\citenamefont {{Raduta}}\ \emph {et~al.}(2018)\citenamefont
  {{Raduta}}, \citenamefont {{Sedrakian}},\ and\ \citenamefont
  {{Weber}}}]{2018MNRAS.475.4347R}%
  \BibitemOpen
  \bibfield  {author} {\bibinfo {author} {\bibfnamefont {A.~R.}\ \bibnamefont
  {{Raduta}}}, \bibinfo {author} {\bibfnamefont {A.}~\bibnamefont
  {{Sedrakian}}},\ and\ \bibinfo {author} {\bibfnamefont {F.}~\bibnamefont
  {{Weber}}},\ }\href {https://doi.org/10.1093/mnras/stx3318} {\bibfield
  {journal} {\bibinfo  {journal} {\mnras}\ }\textbf {\bibinfo {volume} {475}},\
  \bibinfo {pages} {4347} (\bibinfo {year} {2018})},\ \Eprint
  {https://arxiv.org/abs/1712.00584} {arXiv:1712.00584 [astro-ph.HE]}
  \BibitemShut {NoStop}%
\bibitem [{\citenamefont {{Tu}}(2022)}]{2022PhRvC.106b5806T}%
  \BibitemOpen
  \bibfield  {author} {\bibinfo {author} {\bibfnamefont {Z.-H.}\ \bibnamefont
  {{Tu}}},\ }\href {https://doi.org/10.1103/PhysRevC.106.025806} {\bibfield
  {journal} {\bibinfo  {journal} {\prc}\ }\textbf {\bibinfo {volume} {106}},\
  \bibinfo {eid} {025806} (\bibinfo {year} {2022})}\BibitemShut {NoStop}%
\bibitem [{\citenamefont {{Takatsuka}}\ and\ \citenamefont
  {{Tamagaki}}(1995)}]{1995PThPh..94..457T}%
  \BibitemOpen
  \bibfield  {author} {\bibinfo {author} {\bibfnamefont {T.}~\bibnamefont
  {{Takatsuka}}}\ and\ \bibinfo {author} {\bibfnamefont {R.}~\bibnamefont
  {{Tamagaki}}},\ }\href {https://doi.org/10.1143/PTP.94.457} {\bibfield
  {journal} {\bibinfo  {journal} {\ptp}\ }\textbf {\bibinfo {volume} {94}},\
  \bibinfo {pages} {457} (\bibinfo {year} {1995})}\BibitemShut {NoStop}%
\bibitem [{\citenamefont {{Xu}}\ \emph {et~al.}(2018)\citenamefont {{Xu}},
  \citenamefont {{Huang}}, \citenamefont {{Zhang}}, \citenamefont {{Yu}},
  \citenamefont {{Fan}}, \citenamefont {{Ding}},\ and\ \citenamefont
  {{Liu}}}]{2018MNRAS.474.3576X}%
  \BibitemOpen
  \bibfield  {author} {\bibinfo {author} {\bibfnamefont {Y.}~\bibnamefont
  {{Xu}}}, \bibinfo {author} {\bibfnamefont {X.~L.}\ \bibnamefont {{Huang}}},
  \bibinfo {author} {\bibfnamefont {X.~J.}\ \bibnamefont {{Zhang}}}, \bibinfo
  {author} {\bibfnamefont {Z.}~\bibnamefont {{Yu}}}, \bibinfo {author}
  {\bibfnamefont {C.~B.}\ \bibnamefont {{Fan}}}, \bibinfo {author}
  {\bibfnamefont {W.~B.}\ \bibnamefont {{Ding}}},\ and\ \bibinfo {author}
  {\bibfnamefont {C.~Z.}\ \bibnamefont {{Liu}}},\ }\href
  {https://doi.org/10.1093/mnras/stx2999} {\bibfield  {journal} {\bibinfo
  {journal} {\mnras}\ }\textbf {\bibinfo {volume} {474}},\ \bibinfo {pages}
  {3576} (\bibinfo {year} {2018})}\BibitemShut {NoStop}%
\bibitem [{\citenamefont {Dohi}\ \emph {et~al.}(2026)\citenamefont {Dohi},
  \citenamefont {Bhat}, \citenamefont {Muto},\ and\ \citenamefont
  {Noda}}]{Dohi2026_JSPC}%
  \BibitemOpen
  \bibfield  {author} {\bibinfo {author} {\bibfnamefont {A.}~\bibnamefont
  {Dohi}}, \bibinfo {author} {\bibfnamefont {B.}~\bibnamefont {Bhat}}, \bibinfo
  {author} {\bibfnamefont {T.}~\bibnamefont {Muto}},\ and\ \bibinfo {author}
  {\bibfnamefont {T.}~\bibnamefont {Noda}},\ }\href
  {https://doi.org/10.1016/j.jspc.2026.100606} {\bibfield  {journal} {\bibinfo
  {journal} {Journal of Subatomic Particles and Cosmology}\ ,\ \bibinfo {pages}
  {100606}} (\bibinfo {year} {2026})}\BibitemShut {NoStop}%
\bibitem [{\citenamefont {Noumi}\ \emph {et~al.}(2002)\citenamefont {Noumi},
  \citenamefont {Saha}, \citenamefont {Abe}, \citenamefont {Ajimura},
  \citenamefont {Aoki}, \citenamefont {Bhang}, \citenamefont {Endo},
  \citenamefont {Fujii}, \citenamefont {Fukuda}, \citenamefont {Guo},
  \citenamefont {Imai}, \citenamefont {Hashimoto}, \citenamefont {Hotchi},
  \citenamefont {Kim}, \citenamefont {Kim}, \citenamefont {Kishimoto},
  \citenamefont {Krutenkova}, \citenamefont {Maeda}, \citenamefont {Nagae},
  \citenamefont {Nakamura}, \citenamefont {Outa}, \citenamefont {Sekimoto},
  \citenamefont {Saito}, \citenamefont {Sakaguchi}, \citenamefont {Sato},
  \citenamefont {Sawafta}, \citenamefont {Shimizu}, \citenamefont {Takahashi},
  \citenamefont {Tang}, \citenamefont {Tamura}, \citenamefont {Tanida},
  \citenamefont {Watanabe}, \citenamefont {Xia}, \citenamefont {Zhou},
  \citenamefont {Zhu},\ and\ \citenamefont {Zhu}}]{Noumi2002}%
  \BibitemOpen
  \bibfield  {author} {\bibinfo {author} {\bibfnamefont {H.}~\bibnamefont
  {Noumi}}, \bibinfo {author} {\bibfnamefont {P.~K.}\ \bibnamefont {Saha}},
  \bibinfo {author} {\bibfnamefont {D.}~\bibnamefont {Abe}}, \bibinfo {author}
  {\bibfnamefont {S.}~\bibnamefont {Ajimura}}, \bibinfo {author} {\bibfnamefont
  {K.}~\bibnamefont {Aoki}}, \bibinfo {author} {\bibfnamefont {H.~C.}\
  \bibnamefont {Bhang}}, \bibinfo {author} {\bibfnamefont {T.}~\bibnamefont
  {Endo}}, \bibinfo {author} {\bibfnamefont {Y.}~\bibnamefont {Fujii}},
  \bibinfo {author} {\bibfnamefont {T.}~\bibnamefont {Fukuda}}, \bibinfo
  {author} {\bibfnamefont {H.~C.}\ \bibnamefont {Guo}}, \bibinfo {author}
  {\bibfnamefont {K.}~\bibnamefont {Imai}}, \bibinfo {author} {\bibfnamefont
  {O.}~\bibnamefont {Hashimoto}}, \bibinfo {author} {\bibfnamefont
  {H.}~\bibnamefont {Hotchi}}, \bibinfo {author} {\bibfnamefont {E.~H.}\
  \bibnamefont {Kim}}, \bibinfo {author} {\bibfnamefont {J.~H.}\ \bibnamefont
  {Kim}}, \bibinfo {author} {\bibfnamefont {T.}~\bibnamefont {Kishimoto}},
  \bibinfo {author} {\bibfnamefont {A.}~\bibnamefont {Krutenkova}}, \bibinfo
  {author} {\bibfnamefont {K.}~\bibnamefont {Maeda}}, \bibinfo {author}
  {\bibfnamefont {T.}~\bibnamefont {Nagae}}, \bibinfo {author} {\bibfnamefont
  {M.}~\bibnamefont {Nakamura}}, \bibinfo {author} {\bibfnamefont
  {H.}~\bibnamefont {Outa}}, \bibinfo {author} {\bibfnamefont {M.}~\bibnamefont
  {Sekimoto}}, \bibinfo {author} {\bibfnamefont {T.}~\bibnamefont {Saito}},
  \bibinfo {author} {\bibfnamefont {A.}~\bibnamefont {Sakaguchi}}, \bibinfo
  {author} {\bibfnamefont {Y.}~\bibnamefont {Sato}}, \bibinfo {author}
  {\bibfnamefont {R.}~\bibnamefont {Sawafta}}, \bibinfo {author} {\bibfnamefont
  {Y.}~\bibnamefont {Shimizu}}, \bibinfo {author} {\bibfnamefont
  {T.}~\bibnamefont {Takahashi}}, \bibinfo {author} {\bibfnamefont
  {L.}~\bibnamefont {Tang}}, \bibinfo {author} {\bibfnamefont {H.}~\bibnamefont
  {Tamura}}, \bibinfo {author} {\bibfnamefont {K.}~\bibnamefont {Tanida}},
  \bibinfo {author} {\bibfnamefont {T.}~\bibnamefont {Watanabe}}, \bibinfo
  {author} {\bibfnamefont {H.~H.}\ \bibnamefont {Xia}}, \bibinfo {author}
  {\bibfnamefont {S.~H.}\ \bibnamefont {Zhou}}, \bibinfo {author}
  {\bibfnamefont {L.~H.}\ \bibnamefont {Zhu}},\ and\ \bibinfo {author}
  {\bibfnamefont {X.~F.}\ \bibnamefont {Zhu}},\ }\href
  {https://doi.org/10.1103/PhysRevLett.89.072301} {\bibfield  {journal}
  {\bibinfo  {journal} {Phys. Rev. Lett.}\ }\textbf {\bibinfo {volume} {89}},\
  \bibinfo {pages} {072301} (\bibinfo {year} {2002})},\ \bibinfo {note}
  {erratum: Phys. Rev. Lett. 90, 049902 (2003)}\BibitemShut {NoStop}%
\bibitem [{\citenamefont {Saha}\ \emph {et~al.}(2004)\citenamefont {Saha},
  \citenamefont {Noumi}, \citenamefont {Abe}, \citenamefont {Ajimura},
  \citenamefont {Aoki}, \citenamefont {Bhang}, \citenamefont {Dobashi},
  \citenamefont {Endo}, \citenamefont {Fujii}, \citenamefont {Fukuda},
  \citenamefont {Guo}, \citenamefont {Hashimoto}, \citenamefont {Hotchi},
  \citenamefont {Imai}, \citenamefont {Kim}, \citenamefont {Kim}, \citenamefont
  {Kishimoto}, \citenamefont {Krutenkova}, \citenamefont {Maeda}, \citenamefont
  {Nagae}, \citenamefont {Nakamura}, \citenamefont {Outa}, \citenamefont
  {Saito}, \citenamefont {Sakaguchi}, \citenamefont {Sato}, \citenamefont
  {Sawafta}, \citenamefont {Sekimoto}, \citenamefont {Shimizu}, \citenamefont
  {Takahashi}, \citenamefont {Tamura}, \citenamefont {Tang}, \citenamefont
  {Tanida}, \citenamefont {Watanabe}, \citenamefont {Xia}, \citenamefont
  {Zhou}, \citenamefont {Zhu},\ and\ \citenamefont {Zhu}}]{Saha2004}%
  \BibitemOpen
  \bibfield  {author} {\bibinfo {author} {\bibfnamefont {P.~K.}\ \bibnamefont
  {Saha}}, \bibinfo {author} {\bibfnamefont {H.}~\bibnamefont {Noumi}},
  \bibinfo {author} {\bibfnamefont {D.}~\bibnamefont {Abe}}, \bibinfo {author}
  {\bibfnamefont {S.}~\bibnamefont {Ajimura}}, \bibinfo {author} {\bibfnamefont
  {K.}~\bibnamefont {Aoki}}, \bibinfo {author} {\bibfnamefont {H.~C.}\
  \bibnamefont {Bhang}}, \bibinfo {author} {\bibfnamefont {K.}~\bibnamefont
  {Dobashi}}, \bibinfo {author} {\bibfnamefont {T.}~\bibnamefont {Endo}},
  \bibinfo {author} {\bibfnamefont {Y.}~\bibnamefont {Fujii}}, \bibinfo
  {author} {\bibfnamefont {T.}~\bibnamefont {Fukuda}}, \bibinfo {author}
  {\bibfnamefont {H.~C.}\ \bibnamefont {Guo}}, \bibinfo {author} {\bibfnamefont
  {O.}~\bibnamefont {Hashimoto}}, \bibinfo {author} {\bibfnamefont
  {H.}~\bibnamefont {Hotchi}}, \bibinfo {author} {\bibfnamefont
  {K.}~\bibnamefont {Imai}}, \bibinfo {author} {\bibfnamefont {E.~H.}\
  \bibnamefont {Kim}}, \bibinfo {author} {\bibfnamefont {J.~H.}\ \bibnamefont
  {Kim}}, \bibinfo {author} {\bibfnamefont {T.}~\bibnamefont {Kishimoto}},
  \bibinfo {author} {\bibfnamefont {A.}~\bibnamefont {Krutenkova}}, \bibinfo
  {author} {\bibfnamefont {K.}~\bibnamefont {Maeda}}, \bibinfo {author}
  {\bibfnamefont {T.}~\bibnamefont {Nagae}}, \bibinfo {author} {\bibfnamefont
  {M.}~\bibnamefont {Nakamura}}, \bibinfo {author} {\bibfnamefont
  {H.}~\bibnamefont {Outa}}, \bibinfo {author} {\bibfnamefont {T.}~\bibnamefont
  {Saito}}, \bibinfo {author} {\bibfnamefont {A.}~\bibnamefont {Sakaguchi}},
  \bibinfo {author} {\bibfnamefont {Y.}~\bibnamefont {Sato}}, \bibinfo {author}
  {\bibfnamefont {R.}~\bibnamefont {Sawafta}}, \bibinfo {author} {\bibfnamefont
  {M.}~\bibnamefont {Sekimoto}}, \bibinfo {author} {\bibfnamefont
  {Y.}~\bibnamefont {Shimizu}}, \bibinfo {author} {\bibfnamefont
  {T.}~\bibnamefont {Takahashi}}, \bibinfo {author} {\bibfnamefont
  {H.}~\bibnamefont {Tamura}}, \bibinfo {author} {\bibfnamefont
  {L.}~\bibnamefont {Tang}}, \bibinfo {author} {\bibfnamefont {K.}~\bibnamefont
  {Tanida}}, \bibinfo {author} {\bibfnamefont {T.}~\bibnamefont {Watanabe}},
  \bibinfo {author} {\bibfnamefont {H.~H.}\ \bibnamefont {Xia}}, \bibinfo
  {author} {\bibfnamefont {S.~H.}\ \bibnamefont {Zhou}}, \bibinfo {author}
  {\bibfnamefont {X.~F.}\ \bibnamefont {Zhu}},\ and\ \bibinfo {author}
  {\bibfnamefont {L.~H.}\ \bibnamefont {Zhu}},\ }\href
  {https://doi.org/10.1103/PhysRevC.70.044613} {\bibfield  {journal} {\bibinfo
  {journal} {Phys. Rev. C}\ }\textbf {\bibinfo {volume} {70}},\ \bibinfo
  {pages} {044613} (\bibinfo {year} {2004})},\ \Eprint
  {https://arxiv.org/abs/nucl-ex/0405031} {arXiv:nucl-ex/0405031} \BibitemShut
  {NoStop}%
\bibitem [{\citenamefont {Harada}\ and\ \citenamefont
  {Hirabayashi}(2005)}]{Harada2005}%
  \BibitemOpen
  \bibfield  {author} {\bibinfo {author} {\bibfnamefont {T.}~\bibnamefont
  {Harada}}\ and\ \bibinfo {author} {\bibfnamefont {Y.}~\bibnamefont
  {Hirabayashi}},\ }\href {https://doi.org/10.1016/j.nuclphysa.2005.04.025}
  {\bibfield  {journal} {\bibinfo  {journal} {Nucl. Phys. A}\ }\textbf
  {\bibinfo {volume} {759}},\ \bibinfo {pages} {143} (\bibinfo {year}
  {2005})}\BibitemShut {NoStop}%
\bibitem [{\citenamefont {{Muto}}\ \emph {et~al.}(2022)\citenamefont {{Muto}},
  \citenamefont {{Maruyama}},\ and\ \citenamefont
  {{Tatsumi}}}]{2022PTEP.2022i3D03M}%
  \BibitemOpen
  \bibfield  {author} {\bibinfo {author} {\bibfnamefont {T.}~\bibnamefont
  {{Muto}}}, \bibinfo {author} {\bibfnamefont {T.}~\bibnamefont {{Maruyama}}},\
  and\ \bibinfo {author} {\bibfnamefont {T.}~\bibnamefont {{Tatsumi}}},\ }\href
  {https://doi.org/10.1093/ptep/ptac115} {\bibfield  {journal} {\bibinfo
  {journal} {\ptep}\ }\textbf {\bibinfo {volume} {2022}},\ \bibinfo {eid}
  {093D03} (\bibinfo {year} {2022})},\ \Eprint
  {https://arxiv.org/abs/2207.00242} {arXiv:2207.00242 [nucl-th]} \BibitemShut
  {NoStop}%
\bibitem [{\citenamefont {Muto}\ \emph {et~al.}(2009)\citenamefont {Muto},
  \citenamefont {Maruyama},\ and\ \citenamefont {Tatsumi}}]{Muto2009}%
  \BibitemOpen
  \bibfield  {author} {\bibinfo {author} {\bibfnamefont {T.}~\bibnamefont
  {Muto}}, \bibinfo {author} {\bibfnamefont {T.}~\bibnamefont {Maruyama}},\
  and\ \bibinfo {author} {\bibfnamefont {T.}~\bibnamefont {Tatsumi}},\ }\href
  {https://doi.org/10.1103/PhysRevC.79.035207} {\bibfield  {journal} {\bibinfo
  {journal} {Physical Review C}\ }\textbf {\bibinfo {volume} {79}},\ \bibinfo
  {pages} {035207} (\bibinfo {year} {2009})}\BibitemShut {NoStop}%
\bibitem [{\citenamefont {Lagaris}\ and\ \citenamefont
  {Pandharipande}(1981)}]{lp1981}%
  \BibitemOpen
  \bibfield  {author} {\bibinfo {author} {\bibfnamefont {I.~E.}\ \bibnamefont
  {Lagaris}}\ and\ \bibinfo {author} {\bibfnamefont {V.~R.}\ \bibnamefont
  {Pandharipande}},\ }\href {https://doi.org/10.1016/0375-9474(81)90241-4}
  {\bibfield  {journal} {\bibinfo  {journal} {Nucl. Phys. A}\ }\textbf
  {\bibinfo {volume} {359}},\ \bibinfo {pages} {349} (\bibinfo {year}
  {1981})}\BibitemShut {NoStop}%
\bibitem [{\citenamefont {Schaffner}\ \emph {et~al.}(1994)\citenamefont
  {Schaffner}, \citenamefont {Dover}, \citenamefont {Gal}, \citenamefont
  {Greiner}, \citenamefont {Millener},\ and\ \citenamefont
  {St{\"o}cker}}]{sdg1994}%
  \BibitemOpen
  \bibfield  {author} {\bibinfo {author} {\bibfnamefont {J.}~\bibnamefont
  {Schaffner}}, \bibinfo {author} {\bibfnamefont {C.~B.}\ \bibnamefont
  {Dover}}, \bibinfo {author} {\bibfnamefont {A.}~\bibnamefont {Gal}}, \bibinfo
  {author} {\bibfnamefont {C.}~\bibnamefont {Greiner}}, \bibinfo {author}
  {\bibfnamefont {D.~J.}\ \bibnamefont {Millener}},\ and\ \bibinfo {author}
  {\bibfnamefont {H.}~\bibnamefont {St{\"o}cker}},\ }\href
  {https://doi.org/10.1006/aphy.1994.1090} {\bibfield  {journal} {\bibinfo
  {journal} {Ann.~Phys.}\ }\textbf {\bibinfo {volume} {235}},\ \bibinfo {pages}
  {35} (\bibinfo {year} {1994})}\BibitemShut {NoStop}%
\bibitem [{\citenamefont {Gal}\ \emph {et~al.}(2016)\citenamefont {Gal},
  \citenamefont {Hungerford},\ and\ \citenamefont {Millener}}]{ghm2016}%
  \BibitemOpen
  \bibfield  {author} {\bibinfo {author} {\bibfnamefont {A.}~\bibnamefont
  {Gal}}, \bibinfo {author} {\bibfnamefont {E.~V.}\ \bibnamefont
  {Hungerford}},\ and\ \bibinfo {author} {\bibfnamefont {D.~J.}\ \bibnamefont
  {Millener}},\ }\href {https://doi.org/doi.org/10.1103/RevModPhys.88.035004}
  {\bibfield  {journal} {\bibinfo  {journal} {Rev.~Mod.~Phys.}\ }\textbf
  {\bibinfo {volume} {88}},\ \bibinfo {pages} {035004} (\bibinfo {year}
  {2016})}\BibitemShut {NoStop}%
\bibitem [{\citenamefont {Kucharek}\ and\ \citenamefont
  {Ring}(1991)}]{Kucharek1991}%
  \BibitemOpen
  \bibfield  {author} {\bibinfo {author} {\bibfnamefont {H.}~\bibnamefont
  {Kucharek}}\ and\ \bibinfo {author} {\bibfnamefont {P.}~\bibnamefont
  {Ring}},\ }\href {https://doi.org/10.1007/BF01282930} {\bibfield  {journal}
  {\bibinfo  {journal} {Z. Phys. A}\ }\textbf {\bibinfo {volume} {339}},\
  \bibinfo {pages} {23} (\bibinfo {year} {1991})}\BibitemShut {NoStop}%
\bibitem [{\citenamefont {{Khodel}}\ \emph {et~al.}(1996)\citenamefont
  {{Khodel}}, \citenamefont {{Khodel}},\ and\ \citenamefont
  {{Clark}}}]{1996NuPhA.598..390K}%
  \BibitemOpen
  \bibfield  {author} {\bibinfo {author} {\bibfnamefont {V.~A.}\ \bibnamefont
  {{Khodel}}}, \bibinfo {author} {\bibfnamefont {V.~V.}\ \bibnamefont
  {{Khodel}}},\ and\ \bibinfo {author} {\bibfnamefont {J.~W.}\ \bibnamefont
  {{Clark}}},\ }\href {https://doi.org/10.1016/0375-9474(95)00477-7} {\bibfield
   {journal} {\bibinfo  {journal} {\nphysa}\ }\textbf {\bibinfo {volume}
  {598}},\ \bibinfo {pages} {390} (\bibinfo {year} {1996})}\BibitemShut
  {NoStop}%
\bibitem [{\citenamefont {Bardeen}\ \emph {et~al.}(1957)\citenamefont
  {Bardeen}, \citenamefont {Cooper},\ and\ \citenamefont
  {Schrieffer}}]{Bardeen1957}%
  \BibitemOpen
  \bibfield  {author} {\bibinfo {author} {\bibfnamefont {J.}~\bibnamefont
  {Bardeen}}, \bibinfo {author} {\bibfnamefont {L.~N.}\ \bibnamefont
  {Cooper}},\ and\ \bibinfo {author} {\bibfnamefont {J.~R.}\ \bibnamefont
  {Schrieffer}},\ }\href {https://doi.org/10.1103/PhysRev.108.1175} {\bibfield
  {journal} {\bibinfo  {journal} {Physical Review}\ }\textbf {\bibinfo {volume}
  {108}},\ \bibinfo {pages} {1175} (\bibinfo {year} {1957})}\BibitemShut
  {NoStop}%
\bibitem [{\citenamefont {Dean}\ and\ \citenamefont
  {Hjorth-Jensen}(2003)}]{Dean2003}%
  \BibitemOpen
  \bibfield  {author} {\bibinfo {author} {\bibfnamefont {D.~J.}\ \bibnamefont
  {Dean}}\ and\ \bibinfo {author} {\bibfnamefont {M.}~\bibnamefont
  {Hjorth-Jensen}},\ }\href {https://doi.org/10.1103/RevModPhys.75.607}
  {\bibfield  {journal} {\bibinfo  {journal} {Reviews of Modern Physics}\
  }\textbf {\bibinfo {volume} {75}},\ \bibinfo {pages} {607} (\bibinfo {year}
  {2003})}\BibitemShut {NoStop}%
\bibitem [{\citenamefont {Ohsaku}(2002)}]{Ohsaku2002}%
  \BibitemOpen
  \bibfield  {author} {\bibinfo {author} {\bibfnamefont {T.}~\bibnamefont
  {Ohsaku}},\ }\href {https://doi.org/10.1103/PhysRevB.66.054518} {\bibfield
  {journal} {\bibinfo  {journal} {Phys. Rev. B}\ }\textbf {\bibinfo {volume}
  {66}},\ \bibinfo {pages} {054518} (\bibinfo {year} {2002})}\BibitemShut
  {NoStop}%
\bibitem [{\citenamefont {{Ho}}\ \emph {et~al.}(2015)\citenamefont {{Ho}},
  \citenamefont {{Elshamouty}}, \citenamefont {{Heinke}},\ and\ \citenamefont
  {{Potekhin}}}]{2015PhRvC..91a5806H}%
  \BibitemOpen
  \bibfield  {author} {\bibinfo {author} {\bibfnamefont {W.~C.~G.}\
  \bibnamefont {{Ho}}}, \bibinfo {author} {\bibfnamefont {K.~G.}\ \bibnamefont
  {{Elshamouty}}}, \bibinfo {author} {\bibfnamefont {C.~O.}\ \bibnamefont
  {{Heinke}}},\ and\ \bibinfo {author} {\bibfnamefont {A.~Y.}\ \bibnamefont
  {{Potekhin}}},\ }\href {https://doi.org/10.1103/PhysRevC.91.015806}
  {\bibfield  {journal} {\bibinfo  {journal} {\prc}\ }\textbf {\bibinfo
  {volume} {91}},\ \bibinfo {eid} {015806} (\bibinfo {year} {2015})},\ \Eprint
  {https://arxiv.org/abs/1412.7759} {arXiv:1412.7759 [astro-ph.HE]}
  \BibitemShut {NoStop}%
\bibitem [{\citenamefont {Glendenning}\ and\ \citenamefont
  {Moszkowski}(1991)}]{Glendenning1991}%
  \BibitemOpen
  \bibfield  {author} {\bibinfo {author} {\bibfnamefont {N.~K.}\ \bibnamefont
  {Glendenning}}\ and\ \bibinfo {author} {\bibfnamefont {S.~A.}\ \bibnamefont
  {Moszkowski}},\ }\href {https://doi.org/10.1103/PhysRevLett.67.2414}
  {\bibfield  {journal} {\bibinfo  {journal} {Phys. Rev. Lett.}\ }\textbf
  {\bibinfo {volume} {67}},\ \bibinfo {pages} {2414} (\bibinfo {year}
  {1991})}\BibitemShut {NoStop}%
\bibitem [{\citenamefont {Reid}(1968)}]{Reid1968}%
  \BibitemOpen
  \bibfield  {author} {\bibinfo {author} {\bibfnamefont {R.~V.}\ \bibnamefont
  {Reid}},\ }\href {https://doi.org/10.1016/0003-4916(68)90126-7} {\bibfield
  {journal} {\bibinfo  {journal} {Annals of Physics}\ }\textbf {\bibinfo
  {volume} {50}},\ \bibinfo {pages} {411} (\bibinfo {year} {1968})}\BibitemShut
  {NoStop}%
\bibitem [{\citenamefont {Sprung}\ and\ \citenamefont
  {Banerjee}(1971)}]{Sprung1971}%
  \BibitemOpen
  \bibfield  {author} {\bibinfo {author} {\bibfnamefont {D.~W.~L.}\
  \bibnamefont {Sprung}}\ and\ \bibinfo {author} {\bibfnamefont {P.~K.}\
  \bibnamefont {Banerjee}},\ }\href
  {https://doi.org/10.1016/0375-9474(71)90794-9} {\bibfield  {journal}
  {\bibinfo  {journal} {Nucl. Phys. A}\ }\textbf {\bibinfo {volume} {168}},\
  \bibinfo {pages} {273} (\bibinfo {year} {1971})}\BibitemShut {NoStop}%
\bibitem [{\citenamefont {Zuo}\ \emph {et~al.}(2004)\citenamefont {Zuo},
  \citenamefont {Li}, \citenamefont {Lu}, \citenamefont {Li}, \citenamefont
  {Scheid}, \citenamefont {Lombardo}, \citenamefont {Schulze},\ and\
  \citenamefont {Shen}}]{Zuo2004}%
  \BibitemOpen
  \bibfield  {author} {\bibinfo {author} {\bibfnamefont {W.}~\bibnamefont
  {Zuo}}, \bibinfo {author} {\bibfnamefont {Z.~H.}\ \bibnamefont {Li}},
  \bibinfo {author} {\bibfnamefont {G.~C.}\ \bibnamefont {Lu}}, \bibinfo
  {author} {\bibfnamefont {J.~Q.}\ \bibnamefont {Li}}, \bibinfo {author}
  {\bibfnamefont {W.}~\bibnamefont {Scheid}}, \bibinfo {author} {\bibfnamefont
  {U.}~\bibnamefont {Lombardo}}, \bibinfo {author} {\bibfnamefont {H.-J.}\
  \bibnamefont {Schulze}},\ and\ \bibinfo {author} {\bibfnamefont {C.~W.}\
  \bibnamefont {Shen}},\ }\href
  {https://doi.org/10.1016/j.physletb.2004.05.061} {\bibfield  {journal}
  {\bibinfo  {journal} {Physics Letters B}\ }\textbf {\bibinfo {volume}
  {595}},\ \bibinfo {pages} {44} (\bibinfo {year} {2004})}\BibitemShut
  {NoStop}%
\bibitem [{\citenamefont {Lim}\ and\ \citenamefont {Holt}(2021)}]{Lim2021}%
  \BibitemOpen
  \bibfield  {author} {\bibinfo {author} {\bibfnamefont {Y.}~\bibnamefont
  {Lim}}\ and\ \bibinfo {author} {\bibfnamefont {J.~W.}\ \bibnamefont {Holt}},\
  }\href {https://doi.org/10.1103/PhysRevC.103.025807} {\bibfield  {journal}
  {\bibinfo  {journal} {Physical Review C}\ }\textbf {\bibinfo {volume}
  {103}},\ \bibinfo {pages} {025807} (\bibinfo {year} {2021})}\BibitemShut
  {NoStop}%
\bibitem [{\citenamefont {Drischler}\ \emph {et~al.}(2017)\citenamefont
  {Drischler}, \citenamefont {Kr\"uger}, \citenamefont {Hebeler},\ and\
  \citenamefont {Schwenk}}]{Drischler2017}%
  \BibitemOpen
  \bibfield  {author} {\bibinfo {author} {\bibfnamefont {C.}~\bibnamefont
  {Drischler}}, \bibinfo {author} {\bibfnamefont {T.}~\bibnamefont {Kr\"uger}},
  \bibinfo {author} {\bibfnamefont {K.}~\bibnamefont {Hebeler}},\ and\ \bibinfo
  {author} {\bibfnamefont {A.}~\bibnamefont {Schwenk}},\ }\href
  {https://doi.org/10.1103/PhysRevC.95.024302} {\bibfield  {journal} {\bibinfo
  {journal} {Physical Review C}\ }\textbf {\bibinfo {volume} {95}},\ \bibinfo
  {pages} {024302} (\bibinfo {year} {2017})}\BibitemShut {NoStop}%
\bibitem [{\citenamefont {{Tu}}\ and\ \citenamefont
  {{Zhou}}(2022)}]{2022ApJ...925...16T}%
  \BibitemOpen
  \bibfield  {author} {\bibinfo {author} {\bibfnamefont {Z.-H.}\ \bibnamefont
  {{Tu}}}\ and\ \bibinfo {author} {\bibfnamefont {S.-G.}\ \bibnamefont
  {{Zhou}}},\ }\href {https://doi.org/10.3847/1538-4357/ac3996} {\bibfield
  {journal} {\bibinfo  {journal} {\apj}\ }\textbf {\bibinfo {volume} {925}},\
  \bibinfo {eid} {16} (\bibinfo {year} {2022})},\ \Eprint
  {https://arxiv.org/abs/2109.07678} {arXiv:2109.07678 [nucl-th]} \BibitemShut
  {NoStop}%
\bibitem [{\citenamefont {{Tu}}\ and\ \citenamefont
  {{Zhou}}(2023)}]{2023arXiv231001922T}%
  \BibitemOpen
  \bibfield  {author} {\bibinfo {author} {\bibfnamefont {Z.-H.}\ \bibnamefont
  {{Tu}}}\ and\ \bibinfo {author} {\bibfnamefont {S.-G.}\ \bibnamefont
  {{Zhou}}},\ }\href {https://doi.org/10.48550/arXiv.2310.01922} {\bibfield
  {journal} {\bibinfo  {journal} {arXiv e-prints}\ ,\ \bibinfo {eid}
  {arXiv:2310.01922}} (\bibinfo {year} {2023})},\ \Eprint
  {https://arxiv.org/abs/2310.01922} {arXiv:2310.01922 [nucl-th]} \BibitemShut
  {NoStop}%
\bibitem [{\citenamefont {Sun}\ \emph {et~al.}(2016)\citenamefont {Sun},
  \citenamefont {Hiyama}, \citenamefont {Sagawa}, \citenamefont {Schulze},\
  and\ \citenamefont {Meng}}]{sh2016}%
  \BibitemOpen
  \bibfield  {author} {\bibinfo {author} {\bibfnamefont {T.}~\bibnamefont
  {Sun}}, \bibinfo {author} {\bibfnamefont {E.}~\bibnamefont {Hiyama}},
  \bibinfo {author} {\bibfnamefont {H.}~\bibnamefont {Sagawa}}, \bibinfo
  {author} {\bibfnamefont {H.-J.}\ \bibnamefont {Schulze}},\ and\ \bibinfo
  {author} {\bibfnamefont {J.}~\bibnamefont {Meng}},\ }\href
  {https://doi.org/10.1103/PhysRevC.94.064319} {\bibfield  {journal} {\bibinfo
  {journal} {Phys.Rev.C}\ }\textbf {\bibinfo {volume} {94}},\ \bibinfo {pages}
  {064319} (\bibinfo {year} {2016})}\BibitemShut {NoStop}%
\bibitem [{\citenamefont {Nakazawa}(2015)}]{nakazawa2015}%
  \BibitemOpen
  \bibfield  {author} {\bibinfo {author} {\bibfnamefont {K.}~\bibnamefont
  {Nakazawa}},\ }\href {https://doi.org/10.1093/ptep/ptv008} {\bibfield
  {journal} {\bibinfo  {journal} {Prog.~Theor.~Exp.~Phys.}\ }\textbf {\bibinfo
  {volume} {2015}},\ \bibinfo {pages} {033D02} (\bibinfo {year}
  {2015})}\BibitemShut {NoStop}%
\bibitem [{\citenamefont {Hayakawa~et al.}(2021)}]{hayakawa2021}%
  \BibitemOpen
  \bibfield  {author} {\bibinfo {author} {\bibfnamefont {S.~H.}\ \bibnamefont
  {Hayakawa~et al.}},\ }\href {https://doi.org/10.1103/PhysRevLett.126.062501}
  {\bibfield  {journal} {\bibinfo  {journal} {Phys.~Rev.~Lett.}\ }\textbf
  {\bibinfo {volume} {126}},\ \bibinfo {pages} {062501} (\bibinfo {year}
  {2021})}\BibitemShut {NoStop}%
\bibitem [{\citenamefont {Yoshimoto~et al.}(2021)}]{yoshimoto2021}%
  \BibitemOpen
  \bibfield  {author} {\bibinfo {author} {\bibfnamefont {M.}~\bibnamefont
  {Yoshimoto~et al.}},\ }\href {https://doi.org/10.1093/ptep/ptab073}
  {\bibfield  {journal} {\bibinfo  {journal} {Prog.~Theor.~Exp.~Phys.}\
  }\textbf {\bibinfo {volume} {2021}},\ \bibinfo {pages} {073D02} (\bibinfo
  {year} {2021})}\BibitemShut {NoStop}%
\bibitem [{\citenamefont {Schaffner}\ and\ \citenamefont
  {Mishustin}(1996)}]{Schaffner1996}%
  \BibitemOpen
  \bibfield  {author} {\bibinfo {author} {\bibfnamefont {J.}~\bibnamefont
  {Schaffner}}\ and\ \bibinfo {author} {\bibfnamefont {I.~N.}\ \bibnamefont
  {Mishustin}},\ }\href {https://doi.org/10.1103/PhysRevC.53.1416} {\bibfield
  {journal} {\bibinfo  {journal} {Phys. Rev. C}\ }\textbf {\bibinfo {volume}
  {53}},\ \bibinfo {pages} {1416} (\bibinfo {year} {1996})},\ \Eprint
  {https://arxiv.org/abs/nucl-th/9506011} {arXiv:nucl-th/9506011} \BibitemShut
  {NoStop}%
\bibitem [{\citenamefont {Miyatsu}\ \emph {et~al.}(2013)\citenamefont
  {Miyatsu}, \citenamefont {Cheoun},\ and\ \citenamefont
  {Saito}}]{Miyatsu2013}%
  \BibitemOpen
  \bibfield  {author} {\bibinfo {author} {\bibfnamefont {T.}~\bibnamefont
  {Miyatsu}}, \bibinfo {author} {\bibfnamefont {M.-K.}\ \bibnamefont
  {Cheoun}},\ and\ \bibinfo {author} {\bibfnamefont {K.}~\bibnamefont
  {Saito}},\ }\href {https://doi.org/10.1103/PhysRevC.88.015802} {\bibfield
  {journal} {\bibinfo  {journal} {Phys. Rev. C}\ }\textbf {\bibinfo {volume}
  {88}},\ \bibinfo {pages} {015802} (\bibinfo {year} {2013})},\ \Eprint
  {https://arxiv.org/abs/1304.2121} {arXiv:1304.2121 [nucl-th]} \BibitemShut
  {NoStop}%
\bibitem [{\citenamefont {Schaffner-Bielich}\ \emph {et~al.}(2002)\citenamefont
  {Schaffner-Bielich}, \citenamefont {Hanauske}, \citenamefont {St{\"o}cker},\
  and\ \citenamefont {Greiner}}]{SchaffnerBielich2002}%
  \BibitemOpen
  \bibfield  {author} {\bibinfo {author} {\bibfnamefont {J.}~\bibnamefont
  {Schaffner-Bielich}}, \bibinfo {author} {\bibfnamefont {M.}~\bibnamefont
  {Hanauske}}, \bibinfo {author} {\bibfnamefont {H.}~\bibnamefont
  {St{\"o}cker}},\ and\ \bibinfo {author} {\bibfnamefont {W.}~\bibnamefont
  {Greiner}},\ }\href {https://doi.org/10.1103/PhysRevLett.89.171101}
  {\bibfield  {journal} {\bibinfo  {journal} {Phys. Rev. Lett.}\ }\textbf
  {\bibinfo {volume} {89}},\ \bibinfo {pages} {171101} (\bibinfo {year}
  {2002})},\ \Eprint {https://arxiv.org/abs/astro-ph/0005490}
  {arXiv:astro-ph/0005490} \BibitemShut {NoStop}%
\bibitem [{\citenamefont {{Yakovlev}}\ \emph {et~al.}(2001)\citenamefont
  {{Yakovlev}}, \citenamefont {{Kaminker}}, \citenamefont {{Gnedin}},\ and\
  \citenamefont {{Haensel}}}]{2001PhR...354....1Y}%
  \BibitemOpen
  \bibfield  {author} {\bibinfo {author} {\bibfnamefont {D.~G.}\ \bibnamefont
  {{Yakovlev}}}, \bibinfo {author} {\bibfnamefont {A.~D.}\ \bibnamefont
  {{Kaminker}}}, \bibinfo {author} {\bibfnamefont {O.~Y.}\ \bibnamefont
  {{Gnedin}}},\ and\ \bibinfo {author} {\bibfnamefont {P.}~\bibnamefont
  {{Haensel}}},\ }\href {https://doi.org/10.1016/S0370-1573(00)00131-9}
  {\bibfield  {journal} {\bibinfo  {journal} {\physrep}\ }\textbf {\bibinfo
  {volume} {354}},\ \bibinfo {pages} {1} (\bibinfo {year} {2001})},\ \Eprint
  {https://arxiv.org/abs/astro-ph/0012122} {arXiv:astro-ph/0012122 [astro-ph]}
  \BibitemShut {NoStop}%
\bibitem [{\citenamefont {{Muto}}\ \emph {et~al.}()\citenamefont {{Muto}},
  \citenamefont {{Bhat}}, \citenamefont {{Dohi}}, \citenamefont {{Noda}},\ and\
  \citenamefont {{Sugiyama}}}]{2027Muto}%
  \BibitemOpen
  \bibfield  {author} {\bibinfo {author} {\bibfnamefont {T.}~\bibnamefont
  {{Muto}}}, \bibinfo {author} {\bibfnamefont {B.}~\bibnamefont {{Bhat}}},
  \bibinfo {author} {\bibfnamefont {A.}~\bibnamefont {{Dohi}}}, \bibinfo
  {author} {\bibfnamefont {T.}~\bibnamefont {{Noda}}},\ and\ \bibinfo {author}
  {\bibfnamefont {Y.}~\bibnamefont {{Sugiyama}}},\ }\href@noop {} {\bibinfo
  {journal} {in preparation}\ }\BibitemShut {NoStop}%
\bibitem [{\citenamefont {{Tsuruta}}(1998)}]{1998PhR...292....1T}%
  \BibitemOpen
\bibfield  {journal} {  }\bibfield  {author} {\bibinfo {author} {\bibfnamefont
  {S.}~\bibnamefont {{Tsuruta}}},\ }\href
  {https://doi.org/10.1016/S0370-1573(97)00041-0} {\bibfield  {journal}
  {\bibinfo  {journal} {\physrep}\ }\textbf {\bibinfo {volume} {292}},\
  \bibinfo {pages} {1} (\bibinfo {year} {1998})}\BibitemShut {NoStop}%
\bibitem [{\citenamefont {{Page}}\ \emph {et~al.}(2011)\citenamefont {{Page}},
  \citenamefont {{Prakash}}, \citenamefont {{Lattimer}},\ and\ \citenamefont
  {{Steiner}}}]{2011PhRvL.106h1101P}%
  \BibitemOpen
  \bibfield  {author} {\bibinfo {author} {\bibfnamefont {D.}~\bibnamefont
  {{Page}}}, \bibinfo {author} {\bibfnamefont {M.}~\bibnamefont {{Prakash}}},
  \bibinfo {author} {\bibfnamefont {J.~M.}\ \bibnamefont {{Lattimer}}},\ and\
  \bibinfo {author} {\bibfnamefont {A.~W.}\ \bibnamefont {{Steiner}}},\ }\href
  {https://doi.org/10.1103/PhysRevLett.106.081101} {\bibfield  {journal}
  {\bibinfo  {journal} {\prl}\ }\textbf {\bibinfo {volume} {106}},\ \bibinfo
  {eid} {081101} (\bibinfo {year} {2011})},\ \Eprint
  {https://arxiv.org/abs/1011.6142} {arXiv:1011.6142 [astro-ph.HE]}
  \BibitemShut {NoStop}%
\bibitem [{\citenamefont {{Shternin}}\ \emph {et~al.}(2011)\citenamefont
  {{Shternin}}, \citenamefont {{Yakovlev}}, \citenamefont {{Heinke}},
  \citenamefont {{Ho}},\ and\ \citenamefont
  {{Patnaude}}}]{2011MNRAS.412L.108S}%
  \BibitemOpen
  \bibfield  {author} {\bibinfo {author} {\bibfnamefont {P.~S.}\ \bibnamefont
  {{Shternin}}}, \bibinfo {author} {\bibfnamefont {D.~G.}\ \bibnamefont
  {{Yakovlev}}}, \bibinfo {author} {\bibfnamefont {C.~O.}\ \bibnamefont
  {{Heinke}}}, \bibinfo {author} {\bibfnamefont {W.~C.~G.}\ \bibnamefont
  {{Ho}}},\ and\ \bibinfo {author} {\bibfnamefont {D.~J.}\ \bibnamefont
  {{Patnaude}}},\ }\href {https://doi.org/10.1111/j.1745-3933.2011.01015.x}
  {\bibfield  {journal} {\bibinfo  {journal} {\mnras}\ }\textbf {\bibinfo
  {volume} {412}},\ \bibinfo {pages} {L108} (\bibinfo {year} {2011})},\ \Eprint
  {https://arxiv.org/abs/1012.0045} {arXiv:1012.0045 [astro-ph.SR]}
  \BibitemShut {NoStop}%
\bibitem [{\citenamefont {Schwenk}\ and\ \citenamefont
  {Friman}(2004)}]{Schwenk2004}%
  \BibitemOpen
  \bibfield  {author} {\bibinfo {author} {\bibfnamefont {A.}~\bibnamefont
  {Schwenk}}\ and\ \bibinfo {author} {\bibfnamefont {B.}~\bibnamefont
  {Friman}},\ }\href {https://doi.org/10.1103/PhysRevLett.92.082501} {\bibfield
   {journal} {\bibinfo  {journal} {Phys. Rev. Lett.}\ }\textbf {\bibinfo
  {volume} {92}},\ \bibinfo {pages} {082501} (\bibinfo {year} {2004})},\
  \Eprint {https://arxiv.org/abs/nucl-th/0307089} {arXiv:nucl-th/0307089}
  \BibitemShut {NoStop}%
\bibitem [{\citenamefont {Dong}\ \emph {et~al.}(2013)\citenamefont {Dong},
  \citenamefont {Lombardo},\ and\ \citenamefont {Zuo}}]{Dong2013}%
  \BibitemOpen
  \bibfield  {author} {\bibinfo {author} {\bibfnamefont {J.~M.}\ \bibnamefont
  {Dong}}, \bibinfo {author} {\bibfnamefont {U.}~\bibnamefont {Lombardo}},\
  and\ \bibinfo {author} {\bibfnamefont {W.}~\bibnamefont {Zuo}},\ }\href
  {https://doi.org/10.1103/PhysRevC.87.062801} {\bibfield  {journal} {\bibinfo
  {journal} {Phys. Rev. C}\ }\textbf {\bibinfo {volume} {87}},\ \bibinfo
  {pages} {062801(R)} (\bibinfo {year} {2013})},\ \Eprint
  {https://arxiv.org/abs/1304.0117} {arXiv:1304.0117 [nucl-th]} \BibitemShut
  {NoStop}%
\bibitem [{\citenamefont {Ding}\ \emph {et~al.}(2016)\citenamefont {Ding},
  \citenamefont {Rios}, \citenamefont {Dussan}, \citenamefont {Dickhoff},
  \citenamefont {Witte}, \citenamefont {Carbone},\ and\ \citenamefont
  {Polls}}]{Ding2016}%
  \BibitemOpen
  \bibfield  {author} {\bibinfo {author} {\bibfnamefont {D.}~\bibnamefont
  {Ding}}, \bibinfo {author} {\bibfnamefont {A.}~\bibnamefont {Rios}}, \bibinfo
  {author} {\bibfnamefont {H.}~\bibnamefont {Dussan}}, \bibinfo {author}
  {\bibfnamefont {W.~H.}\ \bibnamefont {Dickhoff}}, \bibinfo {author}
  {\bibfnamefont {S.~J.}\ \bibnamefont {Witte}}, \bibinfo {author}
  {\bibfnamefont {A.}~\bibnamefont {Carbone}},\ and\ \bibinfo {author}
  {\bibfnamefont {A.}~\bibnamefont {Polls}},\ }\href
  {https://doi.org/10.1103/PhysRevC.94.025802} {\bibfield  {journal} {\bibinfo
  {journal} {Phys. Rev. C}\ }\textbf {\bibinfo {volume} {94}},\ \bibinfo
  {pages} {025802} (\bibinfo {year} {2016})},\ \Eprint
  {https://arxiv.org/abs/1601.01600} {arXiv:1601.01600 [nucl-th]} \BibitemShut
  {NoStop}%
\bibitem [{\citenamefont {Doi}\ \emph {et~al.}(2018)\citenamefont {Doi},
  \citenamefont {Iritani}, \citenamefont {Aoki}, \citenamefont {Gongyo},
  \citenamefont {Hatsuda}, \citenamefont {Ikeda}, \citenamefont {Inoue},
  \citenamefont {Ishii}, \citenamefont {Miyamoto}, \citenamefont {Nemura},\
  and\ \citenamefont {Sasaki}}]{Doi2018}%
  \BibitemOpen
  \bibfield  {author} {\bibinfo {author} {\bibfnamefont {T.}~\bibnamefont
  {Doi}}, \bibinfo {author} {\bibfnamefont {T.}~\bibnamefont {Iritani}},
  \bibinfo {author} {\bibfnamefont {S.}~\bibnamefont {Aoki}}, \bibinfo {author}
  {\bibfnamefont {S.}~\bibnamefont {Gongyo}}, \bibinfo {author} {\bibfnamefont
  {T.}~\bibnamefont {Hatsuda}}, \bibinfo {author} {\bibfnamefont
  {Y.}~\bibnamefont {Ikeda}}, \bibinfo {author} {\bibfnamefont
  {T.}~\bibnamefont {Inoue}}, \bibinfo {author} {\bibfnamefont
  {N.}~\bibnamefont {Ishii}}, \bibinfo {author} {\bibfnamefont
  {T.}~\bibnamefont {Miyamoto}}, \bibinfo {author} {\bibfnamefont
  {H.}~\bibnamefont {Nemura}},\ and\ \bibinfo {author} {\bibfnamefont
  {K.}~\bibnamefont {Sasaki}},\ }\href
  {https://doi.org/10.1051/epjconf/201817505009} {\bibfield  {journal}
  {\bibinfo  {journal} {EPJ Web Conf.}\ }\textbf {\bibinfo {volume} {175}},\
  \bibinfo {pages} {05009} (\bibinfo {year} {2018})},\ \Eprint
  {https://arxiv.org/abs/1711.01952} {arXiv:1711.01952 [hep-lat]} \BibitemShut
  {NoStop}%
\bibitem [{\citenamefont {Aoki}\ and\ \citenamefont {Doi}(2020)}]{Aoki:2020}%
  \BibitemOpen
  \bibfield  {author} {\bibinfo {author} {\bibfnamefont {S.}~\bibnamefont
  {Aoki}}\ and\ \bibinfo {author} {\bibfnamefont {T.}~\bibnamefont {Doi}},\
  }\href {https://doi.org/10.3389/fphy.2020.00307} {\bibfield  {journal}
  {\bibinfo  {journal} {Frontiers in Physics}\ }\textbf {\bibinfo {volume}
  {8}},\ \bibinfo {pages} {307} (\bibinfo {year} {2020})},\ \Eprint
  {https://arxiv.org/abs/2003.10730} {arXiv:2003.10730 [hep-lat]} \BibitemShut
  {NoStop}%
\bibitem [{\citenamefont {{J.~K.~Ahn et al.}}(2013)}]{Ahn_2013}%
  \BibitemOpen
  \bibfield  {author} {\bibinfo {author} {\bibnamefont {{J.~K.~Ahn et al.}}},\
  }\href {https://doi.org/10.1103/PhysRevC.88.014003} {\bibfield  {journal}
  {\bibinfo  {journal} {Phys. Rev. C}\ }\textbf {\bibinfo {volume} {88}},\
  \bibinfo {pages} {014003} (\bibinfo {year} {2013})}\BibitemShut {NoStop}%
\bibitem [{\citenamefont {Wang}\ and\ \citenamefont {Shen}(2010)}]{Wang2010}%
  \BibitemOpen
  \bibfield  {author} {\bibinfo {author} {\bibfnamefont {Y.~N.}\ \bibnamefont
  {Wang}}\ and\ \bibinfo {author} {\bibfnamefont {H.}~\bibnamefont {Shen}},\
  }\href {https://doi.org/10.1103/PhysRevC.81.025801} {\bibfield  {journal}
  {\bibinfo  {journal} {Phys. Rev. C}\ }\textbf {\bibinfo {volume} {81}},\
  \bibinfo {pages} {025801} (\bibinfo {year} {2010})}\BibitemShut {NoStop}%
\bibitem [{\citenamefont {Ekawa~et al.}(2019)}]{ekawa2019}%
  \BibitemOpen
  \bibfield  {author} {\bibinfo {author} {\bibfnamefont {H.}~\bibnamefont
  {Ekawa~et al.}},\ }\href {https://doi.org/10.1093/ptep/pty149} {\bibfield
  {journal} {\bibinfo  {journal} {Prog.~Theor.~Exp.~Phys.}\ }\textbf {\bibinfo
  {volume} {2019}},\ \bibinfo {pages} {021D02} (\bibinfo {year}
  {2019})}\BibitemShut {NoStop}%
\bibitem [{\citenamefont {Muto}(2002)}]{Muto2002pwave}%
  \BibitemOpen
  \bibfield  {author} {\bibinfo {author} {\bibfnamefont {T.}~\bibnamefont
  {Muto}},\ }\href {https://doi.org/10.1016/S0375-9474(01)01226-X} {\bibfield
  {journal} {\bibinfo  {journal} {Nucl. Phys. A}\ }\textbf {\bibinfo {volume}
  {697}},\ \bibinfo {pages} {225} (\bibinfo {year} {2002})},\ \Eprint
  {https://arxiv.org/abs/nucl-th/0103055} {arXiv:nucl-th/0103055} \BibitemShut
  {NoStop}%
\bibitem [{\citenamefont {Muto}(2004)}]{Muto2004meson}%
  \BibitemOpen
  \bibfield  {author} {\bibinfo {author} {\bibfnamefont {T.}~\bibnamefont
  {Muto}},\ }\href {https://doi.org/10.1143/PTPS.153.174} {\bibfield  {journal}
  {\bibinfo  {journal} {Prog. Theor. Phys. Suppl.}\ }\textbf {\bibinfo {volume}
  {153}},\ \bibinfo {pages} {174} (\bibinfo {year} {2004})},\ \Eprint
  {https://arxiv.org/abs/nucl-th/0312115} {arXiv:nucl-th/0312115} \BibitemShut
  {NoStop}%
\bibitem [{\citenamefont {Kolomeitsev}\ and\ \citenamefont
  {Voskresensky}(2003)}]{Kolomeitsev2003}%
  \BibitemOpen
  \bibfield  {author} {\bibinfo {author} {\bibfnamefont {E.~E.}\ \bibnamefont
  {Kolomeitsev}}\ and\ \bibinfo {author} {\bibfnamefont {D.~N.}\ \bibnamefont
  {Voskresensky}},\ }\href {https://doi.org/10.1103/PhysRevC.68.015803}
  {\bibfield  {journal} {\bibinfo  {journal} {Phys. Rev. C}\ }\textbf {\bibinfo
  {volume} {68}},\ \bibinfo {pages} {015803} (\bibinfo {year} {2003})},\
  \Eprint {https://arxiv.org/abs/nucl-th/0211052} {arXiv:nucl-th/0211052}
  \BibitemShut {NoStop}%
\bibitem [{\citenamefont {Takatsuka}(1984)}]{Takatsuka:1984ptp_proton}%
  \BibitemOpen
  \bibfield  {author} {\bibinfo {author} {\bibfnamefont {T.}~\bibnamefont
  {Takatsuka}},\ }\href {https://doi.org/10.1143/PTP.72.252} {\bibfield
  {journal} {\bibinfo  {journal} {Progress of Theoretical Physics}\ }\textbf
  {\bibinfo {volume} {72}},\ \bibinfo {pages} {252} (\bibinfo {year}
  {1984})}\BibitemShut {NoStop}%
\bibitem [{\citenamefont {Tsuruta}\ \emph {et~al.}(2002)\citenamefont
  {Tsuruta}, \citenamefont {Teter}, \citenamefont {Takatsuka}, \citenamefont
  {Tatsumi},\ and\ \citenamefont {Tamagaki}}]{Tsuruta:2002apjl}%
  \BibitemOpen
  \bibfield  {author} {\bibinfo {author} {\bibfnamefont {S.}~\bibnamefont
  {Tsuruta}}, \bibinfo {author} {\bibfnamefont {M.~A.}\ \bibnamefont {Teter}},
  \bibinfo {author} {\bibfnamefont {T.}~\bibnamefont {Takatsuka}}, \bibinfo
  {author} {\bibfnamefont {T.}~\bibnamefont {Tatsumi}},\ and\ \bibinfo {author}
  {\bibfnamefont {R.}~\bibnamefont {Tamagaki}},\ }\href
  {https://doi.org/10.1086/341362} {\bibfield  {journal} {\bibinfo  {journal}
  {The Astrophysical Journal}\ }\textbf {\bibinfo {volume} {571}},\ \bibinfo
  {pages} {L143} (\bibinfo {year} {2002})}\BibitemShut {NoStop}%
\bibitem [{\citenamefont {Dohi}\ \emph {et~al.}(2022)\citenamefont {Dohi},
  \citenamefont {Liu}, \citenamefont {Noda},\ and\ \citenamefont
  {Hashimoto}}]{Dohi2022}%
  \BibitemOpen
  \bibfield  {author} {\bibinfo {author} {\bibfnamefont {A.}~\bibnamefont
  {Dohi}}, \bibinfo {author} {\bibfnamefont {H.}~\bibnamefont {Liu}}, \bibinfo
  {author} {\bibfnamefont {T.}~\bibnamefont {Noda}},\ and\ \bibinfo {author}
  {\bibfnamefont {M.-A.}\ \bibnamefont {Hashimoto}},\ }\href
  {https://doi.org/10.1142/S0218301322500069} {\bibfield  {journal} {\bibinfo
  {journal} {Int. J. Mod. Phys. E}\ }\textbf {\bibinfo {volume} {31}},\
  \bibinfo {pages} {2250006} (\bibinfo {year} {2022})},\ \Eprint
  {https://arxiv.org/abs/https://doi.org/10.1142/S0218301322500069}
  {https://doi.org/10.1142/S0218301322500069} \BibitemShut {NoStop}%
\bibitem [{\citenamefont {{Grigorian}}\ and\ \citenamefont
  {{Voskresensky}}(2005)}]{2005A&A...444..913G}%
  \BibitemOpen
  \bibfield  {author} {\bibinfo {author} {\bibfnamefont {H.}~\bibnamefont
  {{Grigorian}}}\ and\ \bibinfo {author} {\bibfnamefont {D.~N.}\ \bibnamefont
  {{Voskresensky}}},\ }\href {https://doi.org/10.1051/0004-6361:20052799}
  {\bibfield  {journal} {\bibinfo  {journal} {\aap}\ }\textbf {\bibinfo
  {volume} {444}},\ \bibinfo {pages} {913} (\bibinfo {year} {2005})},\ \Eprint
  {https://arxiv.org/abs/astro-ph/0507061} {arXiv:astro-ph/0507061 [astro-ph]}
  \BibitemShut {NoStop}%
\bibitem [{\citenamefont {{Umeda}}\ \emph {et~al.}(1994)\citenamefont
  {{Umeda}}, \citenamefont {{Nomoto}}, \citenamefont {{Tsuruta}}, \citenamefont
  {{Muto}},\ and\ \citenamefont {{Tatsumi}}}]{1994ApJ...431..309U}%
  \BibitemOpen
  \bibfield  {author} {\bibinfo {author} {\bibfnamefont {H.}~\bibnamefont
  {{Umeda}}}, \bibinfo {author} {\bibfnamefont {K.}~\bibnamefont {{Nomoto}}},
  \bibinfo {author} {\bibfnamefont {S.}~\bibnamefont {{Tsuruta}}}, \bibinfo
  {author} {\bibfnamefont {T.}~\bibnamefont {{Muto}}},\ and\ \bibinfo {author}
  {\bibfnamefont {T.}~\bibnamefont {{Tatsumi}}},\ }\href
  {https://doi.org/10.1086/174487} {\bibfield  {journal} {\bibinfo  {journal}
  {\apj}\ }\textbf {\bibinfo {volume} {431}},\ \bibinfo {pages} {309} (\bibinfo
  {year} {1994})}\BibitemShut {NoStop}%
\bibitem [{\citenamefont {Takatsuka}\ and\ \citenamefont
  {Tamagaki}(1981)}]{TT81}%
  \BibitemOpen
  \bibfield  {author} {\bibinfo {author} {\bibfnamefont {T.}~\bibnamefont
  {Takatsuka}}\ and\ \bibinfo {author} {\bibfnamefont {R.}~\bibnamefont
  {Tamagaki}},\ }\href {https://doi.org/10.1143/PTP.65.1333} {\bibfield
  {journal} {\bibinfo  {journal} {Progress of Theoretical Physics}\ }\textbf
  {\bibinfo {volume} {65}},\ \bibinfo {pages} {1333} (\bibinfo {year}
  {1981})},\ \Eprint
  {https://arxiv.org/abs/https://academic.oup.com/ptp/article-pdf/65/4/1333/5428614/65-4-1333.pdf}
  {https://academic.oup.com/ptp/article-pdf/65/4/1333/5428614/65-4-1333.pdf}
  \BibitemShut {NoStop}%
\bibitem [{\citenamefont {{Andersson}}\ \emph {et~al.}(2005)\citenamefont
  {{Andersson}}, \citenamefont {{Comer}},\ and\ \citenamefont
  {{Glampedakis}}}]{2005NuPhA.763..212A}%
  \BibitemOpen
  \bibfield  {author} {\bibinfo {author} {\bibfnamefont {N.}~\bibnamefont
  {{Andersson}}}, \bibinfo {author} {\bibfnamefont {G.~L.}\ \bibnamefont
  {{Comer}}},\ and\ \bibinfo {author} {\bibfnamefont {K.}~\bibnamefont
  {{Glampedakis}}},\ }\href {https://doi.org/10.1016/j.nuclphysa.2005.08.012}
  {\bibfield  {journal} {\bibinfo  {journal} {\nphysa}\ }\textbf {\bibinfo
  {volume} {763}},\ \bibinfo {pages} {212} (\bibinfo {year} {2005})},\ \Eprint
  {https://arxiv.org/abs/astro-ph/0411748} {arXiv:astro-ph/0411748 [astro-ph]}
  \BibitemShut {NoStop}%
\bibitem [{\citenamefont {Nam}\ and\ \citenamefont
  {Sekizawa}(2026)}]{NamSekizawa2026}%
  \BibitemOpen
  \bibfield  {author} {\bibinfo {author} {\bibfnamefont {Y.}~\bibnamefont
  {Nam}}\ and\ \bibinfo {author} {\bibfnamefont {K.}~\bibnamefont {Sekizawa}},\
  }\href {https://doi.org/10.1103/ssg9-xl98} {\bibfield  {journal} {\bibinfo
  {journal} {Phys. Rev. C}\ }\textbf {\bibinfo {volume} {113}},\ \bibinfo
  {pages} {045807} (\bibinfo {year} {2026})},\ \Eprint
  {https://arxiv.org/abs/2510.20353} {arXiv:2510.20353 [nucl-th]} \BibitemShut
  {NoStop}%
\end{thebibliography}%
\end{document}